\documentclass[preprint,12pt,authoryear]{elsarticle}

\usepackage[T1]{fontenc}
\usepackage[utf8]{inputenc}

\usepackage{amsmath,amssymb,amsfonts}

\usepackage{graphicx}
\usepackage{float}
\usepackage{enumitem}
\usepackage{booktabs}

\usepackage[dvipsnames,svgnames]{xcolor}
\usepackage{listings}

\usepackage{setspace}

\usepackage[
  colorlinks=true,
  linkcolor=blue,
  citecolor=blue,
  urlcolor=blue
]{hyperref}
\usepackage{makecell}

\usepackage{array}
\usepackage{booktabs}
\newcolumntype{L}[1]{>{\raggedright\arraybackslash}m{#1}}
\newcolumntype{C}[1]{>{\centering\arraybackslash}m{#1}}

\begin{document}

\begin{highlights}
    \item HydroGCN emulates distributed floodplain water depths on an irregular mesh.
    \item HydroGCN achieved an NSE above 0.99 against SW2D-DDP.
    \item HydroGCN and T-GCN showed no significant performance differences.
    \item HydroGCN matched SW2D-DDP in Sentinel-1-based inundation classification.
    \item HydroGCN inference was about 70 times faster than SW2D-DDP.
\end{highlights}

\begin{frontmatter}

\title{HydroGCN: A Graph Neural Network Surrogate of a Shallow-Water Model for Floodplain Water-Depth Prediction -- Application to the Lower Severn Floodplain, UK}

\author[1]{Fadil Boodoo\corref{cor1}}
\ead{fadil.boodoo@gmail.com}
\cortext[cor1]{Corresponding author}
\address[1]{HSM, Univ. Montpellier, CNRS, IRD, Montpellier, France}
\author[2]{Carole Delenne}
\address[2]{IUSTI, Aix Marseille Univ., CNRS, Marseille, France}
\author[3]{Franco Alberto Cardillo}
\address[3]{Institute for Computational Linguistics, CNR, Pisa, Italy}
\author[4]{Joris Guérin}
\author[4]{Renaud Hostache}
\address[4]{EspaceDev, UMR Espace-Dev, Univ. Montpellier, IRD, Univ. Réunion, Univ. Guyane, Univ. Nouvelle Calédonie, Univ. Antilles, UPVD, Montpellier, France}

\begin{abstract}
Physics-based hydraulic models provide spatially distributed flood simulations but remain computationally expensive, while distributed observations are often too sparse to train data-driven models directly. HydroGCN is a compact graph-based surrogate of the SW2D-DDP shallow-water model that reproduces floodplain water-depth dynamics on the irregular Lower Severn mesh (UK). Trained on 2019–2021 simulations, with 2022 used for model selection and 2023 as an evaluation period, HydroGCN achieved an NSE of 1.000, RMSE of 0.010~m, MAE of 0.002~m, and CSI of 0.995 against SW2D-DDP. Comparisons with recurrent T-GCN across four temporal training configurations showed no statistically significant performance differences. Against Mythe Bridge observations, HydroGCN and SW2D-DDP both achieved an NSE of 0.755 and RMSE of 0.723~m. HydroGCN reproduced the 2019–2023 simulation period in 3~min~26~s versus approximately 4~h for SW2D-DDP, providing an indicative 70-fold speed-up.
\end{abstract}


\end{frontmatter}

\doublespacing 

\section{Introduction}\label{sec:introduction}

Climate change is expected to increase the frequency and intensity of extreme hydrometeorological events, including floods, over the coming decades~\citep{IPCC2021}. Improving the ability to simulate flood dynamics is therefore essential for risk anticipation, mitigation, and impact assessment. Recent studies illustrate the increasing role of computational and data-driven modelling in this context, including the prediction of hydraulic responses of critical infrastructure during extreme flood events~\citep{Ahmadi2024} and the improvement of rainfall--runoff modelling for flood mitigation in data-poor catchments through remote-sensing and machine-learning approaches~\citep{Riazi2025}. Flood modelling has consequently become an important tool for both scientific analysis and operational decision-making.

Physics-based hydraulic models remain the reference for representing flood propagation through explicit formulations of fluid mechanics. In free-surface flow applications, they are generally based on depth-integrated forms of the Navier--Stokes equations, such as the two-dimensional Saint-Venant equations~\citep{Batchelor_2000,de1871théorie}. However, their numerical solution over large domains requires fine spatial and temporal discretisations and can be computationally demanding~\citep{Bates2022,Jafarzadegan2023}, limiting applications requiring rapid or repeated simulations, such as real-time forecasting, uncertainty quantification, data assimilation, or large ensembles~\citep{Fraehr2024}.

Several strategies have been developed to reduce this computational burden, including simplifications of the governing equations~\citep{Neal2012}, reductions in spatial dimensionality~\citep{Tayefi2007}, and sub-grid formulations that preserve fine-scale hydraulic information on coarser meshes~\citep{Guinot.etal2018_AWR}. Although these approaches can substantially improve runtime, they still involve compromises between computational efficiency, physical realism, and spatial resolution.

Surrogate and data-driven approaches provide an alternative means of reducing computational cost. Conceptual and empirical models approximate hydraulic processes through reduced physical representations or statistical relationships~\citep{Teng2017,Beven2001}, but may struggle to represent the full spatio-temporal complexity of floodplain dynamics and may exhibit limited robustness under changing conditions.

More recently, machine learning methods have emerged as promising tools for accelerating flood simulations once training is completed~\citep{Mosavi2018,Bentivoglio2022}. Artificial neural networks have been used to emulate hydraulic responses from simulated datasets. For example, \citet{Chu2020} employed a Generalized Regression Neural Network to reproduce flood dynamics at the cell level, while convolutional neural networks (CNNs) have been applied to spatial flood patterns represented on regular grids~\citep{Kabir2020}. Recent developments include hybrid CNN--Transformer architectures~\citep{songSwinFloodHybridCNNSwin2025a} and autoregressive U-Net variants~\citep{pangSkillfulSelfevolvingDeeplearning2026}. Beyond flood modelling specifically, recent surrogate-assisted numerical frameworks have also demonstrated the potential of machine-learning models to accelerate computationally demanding hydrodynamic simulations~\citep{Liu2026}. However, convolution-based approaches rely on regular gridded representations and are therefore not naturally suited to irregular or unstructured hydraulic discretisations without first transforming model outputs onto a regular grid, thereby altering the native spatial representation and introducing additional preprocessing.

Physics-informed neural networks (PINNs)~\citep{Raissi2019,Karniadakis2021,Donnelly2024} provide a complementary strategy by incorporating governing equations or physical constraints into the learning process. Recent applications to shallow-water and flood modelling aim to improve physical consistency and reduce dependence on labelled data~\citep{liuPINNFrameworkUrban2026a}, although training remains challenging in the presence of complex boundary conditions, wetting--drying fronts, and discontinuities. Gaussian-process (GP) models have also been explored as flood-model surrogates and can provide probabilistic predictions together with estimates of predictive uncertainty~\citep{Rasmussen2006,Donnelly2022}. However, their computational cost can limit direct application to high-dimensional spatial flood simulations; sparse or reduced-order formulations can alleviate this limitation at the cost of additional approximations. Neural operators have also recently been explored as hydraulic surrogates~\citep{taghizadehFloodForecasterDomainadaptiveGeometryinformed2026a}, although flood applications have so far often been evaluated under controlled or synthetically generated scenarios.

Graph neural networks (GNNs) are particularly relevant for flood applications because they naturally handle irregular spatial structures, representing the domain as nodes encoding local states and edges describing spatial connectivity~\citep{BronsteinBLSV16}. This makes them well suited to floodplain modelling on unstructured meshes or irregular computational domains.

Recent studies have explored GNN-based flood surrogates under different settings. \citet{roudbariDataActionFlood2024} focused on predictions at selected locations rather than spatially distributed floodplain dynamics. SWE-GNN~\citep{Bentivoglio2023} explicitly exploits mesh connectivity, but was evaluated mainly on synthetic dam-break scenarios over random topographies. FloodGNNGRU~\citep{kazadiFloodGNNGRUSpatiotemporalGraph2024} combined graph convolutions with recurrent units for the Hurricane Harvey case, but was trained and evaluated using hydrodynamic simulations associated with a single event. More recently, HydroGraphNet~\citep{taghizadehInterpretablePhysicsinformedGraph2025} incorporated physics-informed components, although its evaluation remained restricted to synthetic flood events.

These studies demonstrate the potential of GNNs as hydraulic surrogates, but also highlight a remaining evaluation gap. Comparatively little attention has been given to compact graph-based surrogates operating on fixed irregular hydraulic meshes under continuous multi-year hydrological forcing, including the influence of temporal training context. In real floodplain applications, sufficiently dense and spatially distributed observations of water depth are generally unavailable for directly training such surrogate models, particularly during flood events. Hydrodynamic simulations therefore provide a practical means of generating the spatially and temporally distributed target fields required for training. However, high agreement with the numerical model alone establishes surrogate fidelity rather than accuracy with respect to the real hydraulic system. Independent observational evaluation therefore remains important. In the present study, this is addressed using complementary observations of both temporal and spatial flood dynamics: measured water levels at Mythe Bridge and Sentinel satellite observations of inundation extent. This motivates the present study, which examines whether a compact T-GCN-derived architecture can provide an accurate and computationally efficient surrogate for spatially distributed floodplain dynamics under these conditions.

Flood propagation is inherently spatial and temporal: the hydraulic state at a given location depends on local topography and neighbouring states, as well as on the temporal evolution of hydraulic boundary conditions. Spatio-temporal graph architectures are therefore particularly appealing. The Temporal Graph Convolutional Network (T-GCN) proposed by \citet{Zhao2020} provides a relevant starting point by combining graph-based spatial representation with recurrent temporal modelling. Originally developed for traffic forecasting, it captures interactions over a network while accounting for temporal evolution, two characteristics also central to flood propagation.

In this study, we address this gap by adapting T-GCN to floodplain hydraulic simulation through a compact architecture referred to as \textit{HydroGCN}. The overall objective is to determine whether HydroGCN can reproduce the spatio-temporal dynamics of water depth over the Lower Severn floodplain using prescribed hydraulic boundary conditions while retaining the native irregular connectivity of the SW2D-DDP computational mesh. Specifically, we aim to (i) compare HydroGCN with the recurrent T-GCN baseline under matched experimental conditions, (ii) investigate the influence of temporal training context and training stochasticity on predictive performance, and (iii) evaluate the surrogate over an independent evaluation period against both SW2D-DDP simulations and observed water levels and flood extent, while quantifying its computational cost. Rather than introducing a fundamentally new GNN paradigm, the study provides a controlled evaluation of a compact graph-based surrogate for distributed floodplain modelling.

The remainder of this paper is organised as follows. Section~\ref{sec:materials and methods} presents the SW2D-DDP hydraulic model, the T-GCN and HydroGCN architectures, the Lower Severn case study and dataset, the experimental design, the evaluation framework, and the implementation and reproducibility procedures. Section~\ref{sec:result and discussion} presents and discusses the results, including the temporal-context comparison, surrogate performance, computational efficiency, and evaluation against observations. Finally, Section~\ref{sec:conclusion} summarises the main findings, limitations, and perspectives for future work.

\section{Materials and Methods}\label{sec:materials and methods}

The proposed graph-based surrogate models aim to reproduce the evolution of
the distributed hydraulic state generated by SW2D-DDP. At each transition,
the models use the current distributed water-depth state together with the
upstream discharge forcings and, in the standard configuration, downstream
hydraulic information at Deerhurst. Rather than directly predicting the
absolute water depth at the next time step, the models predict the change in
water depth between two consecutive time steps, from which the next
distributed water-depth field is reconstructed autoregressively.

Because continuous spatially distributed observations of water depth over the
entire domain are unavailable, SW2D-DDP was used to generate the reference
water-depth fields used for surrogate-model training and evaluation.

\subsection{The SW2D Hydraulic Model}
\label{SW2D}
The training data were generated using the physics-based \texttt{SW2D} model~\citep{Guinot.etal2018_AWR}, a two-dimensional free-surface hydrodynamic modelling suite developed at HydroSciences Montpellier and continuously improved since 2002. It is based on solving the 2D Saint-Venant equations (or shallow water equations) using a finite-volume scheme on structured or unstructured meshes.

The Saint-Venant equations form a system of hyperbolic partial differential equations, derived from the Navier–Stokes equations under the assumptions of negligible vertical acceleration (i.e., hydrostatic pressure distribution) and mild bed slope. They can be written in vector form as:

\begin{equation}
    \frac{\partial\mathbf{U}}{\partial t}+\frac{\partial\mathbf{F_{x}}}{\partial x}+\frac{\partial\mathbf{F_{y}}}{\partial y}=\mathbf{S}
\end{equation}
\begin{equation}
    \begin{aligned}
        \mathbf{U} &=
        \begin{bmatrix}
            w_{depth}\\
            w_{depth} u\\
            w_{depth} v
        \end{bmatrix},
        &
        \mathbf{F}_{x} &=
        \begin{bmatrix}
            w_{depth} u\\
            w_{depth} u^{2} + g w_{depth}^{2}/2\\
            w_{depth} u v
        \end{bmatrix},
        \\[1ex]
        \mathbf{F}_{y} &=
        \begin{bmatrix}
            w_{depth} v\\
            w_{depth} u v\\
            w_{depth} v^{2} + g w_{depth}^{2}/2
        \end{bmatrix},
        &
        \mathbf{S} &=
        \begin{bmatrix}
            0\\
            \left(S_{0,x}-S_{f,x}\right)g w_{depth}\\
            \left(S_{0,y}-S_{f,y}\right)g w_{depth}
        \end{bmatrix}.
    \end{aligned}
\end{equation}
where $g$ is the gravitational acceleration, $w_{depth}$ is the water depth, $u$ and $v$ are the flow velocity components along the $x$ and $y$ directions, $S_{0,x}$ and $S_{0,y}$ are the bed slopes in the $x$ and $y$ directions, and $S_{f,x}$ and $S_{f,y}$ are the friction slopes in the $x$ and $y$ directions.

The first equation expresses mass conservation, while the other two correspond to momentum conservation along $x$ and $y$.

\begin{figure}
    \centering
    \includegraphics[width=0.3\linewidth]{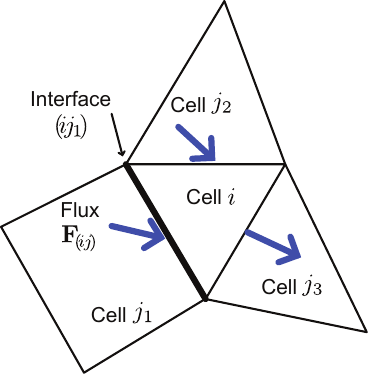}
    \caption{Example of discretization on an unstructured mesh.}
    \label{fig:SW2D-descretization}
\end{figure}

The numerical scheme implemented in \texttt{SW2D} for spatial discretization is based on a finite-volume approach, combined with a Riemann solver to compute the flux entering each cell $i$ through its interfaces with neighboring cells $j$ (see \figurename~\ref{fig:SW2D-descretization}).

The system is solved explicitly in time (the solution at time step $t+1$ is computed solely from the solution at time step $t$):

\begin{equation}
    \mathbf{U}{i}^{t+1}=\mathbf{U}{i}^{t}-\frac{\Delta t}{A_{i}}\sum_{j\in N(i)}\mathbf{P}_{ij}\mathbf{F}_{(ij)}^{t+\frac{1}{2}}w_{(ij)}+\Delta t\mathbf{S}_{i}^{t+\frac{1}{2}}
\end{equation}
where $\mathbf{P}_{ij}$ is the matrix for transforming to the interface (ij) coordinate system.

A practical consequence of the finite-volume method is that a single value
of each variable ($h$, $q$, $r$) is computed per cell. For explicit time
integration, a stability condition must be satisfied. In one spatial
dimension, a Courant--Friedrichs--Lewy-type condition can be expressed as
\begin{equation}
    \Delta t \leq C_{\mathrm{CFL}}
    \min_i \left(\frac{\Delta x_i}{\lambda_i}\right)
\end{equation}
where $\Delta x_i$ is a characteristic cell size, $\lambda_i$ is the
corresponding characteristic wave-propagation speed, and
$C_{\mathrm{CFL}}$ is the Courant number. The time step is recalculated
during the simulation to satisfy this stability constraint.

Accurate flood dynamics modeling requires reducing computational time while faithfully representing interactions between minor and major riverbeds. Sub-grid approaches provide an efficient compromise between accuracy and performance. They allow coarser computational grids while accounting for fine topographic variations within each cell. This ability to incorporate local heterogeneities without excessively increasing computational cost is particularly advantageous.

Among sub-grid approaches, porosity-based models are well suited for flows in complex geometries. By allowing larger cells, they retain information on the portion of each cell available for flow, reducing the need for explicit modeling of fine structures or obstacles.

Here, we adopted the \texttt{SW2D-DDP} (Depth-Dependent Porosity) model~\citep{Guinot.etal2018_AWR,Ayoub2022}, which relies on a water-depth-dependent porosity to capture small-scale obstacles macroscopically without requiring detailed mesh geometry. As shown in~\citep{Ayoub2022}, this approach yields results close to those of classical hydrodynamic models while significantly reducing computational time.

We therefore rely on this hydraulic model to generate the spatially
distributed reference data used for training, validation, and evaluation
of the graph-based surrogate models. In the next section, we present the
original T-GCN model.

\subsection{The T-GCN Model}
Within the broader family of neural networks, Graph Neural Networks (GNNs) have emerged as a class of deep-learning models specifically designed to handle graph-structured data. Unlike classical neural networks, which typically operate on regularly structured inputs such as images or text, GNNs are able to process irregular data in which entities (nodes) and their relationships (edges) play a central role. First introduced in the 1990s through recursive architectures on acyclic graphs~\citep{Sperduti1997,Frasconi1998}, and later extended to cyclic structures via recurrent formulations~\citep{Scarselli2009,Micheli2009}, GNNs have since evolved substantially. In particular, modern GNNs draw strong inspiration from Convolutional Neural Networks (CNNs)~\citep{lecun1998gradient,LeCun2015} by adopting neighbourhood-aggregation mechanisms. This convergence between graph processing and deep learning has contributed to the emergence of geometric deep learning~\citep{BronsteinBLSV16}. In parallel, advances in node representation learning, such as DeepWalk~\citep{Perozzi2014}, node2vec~\citep{Grover2016}, and LINE~\citep{Tang2015}, have further reduced the dependence on costly and rigid hand-crafted feature engineering~\citep{Hamilton2017,Cai2018}.

GNNs are commonly grouped into several major families~\citep{wu2020comprehensive}:
(i) recurrent GNNs, which are adapted to sequential graph-structured data;
(ii) convolutional GNNs, which extract local and global patterns through convolution-like operations on graphs;
(iii) graph autoencoders, used to learn compact latent representations in an unsupervised manner; and (iv) spatio-temporal GNNs, which are designed to model the evolution of graph signals over time. This last family is particularly relevant for dynamic processes defined on irregular structures, such as traffic flow, social interactions, or distributed hydrological systems.

Among spatio-temporal GNNs, the Temporal Graph Convolutional Network (T-GCN) proposed by~\citet{Zhao2020} appears particularly relevant to our objectives. Originally developed for real-time traffic forecasting, it presents several structural analogies with free-surface flow modelling. In the traffic context, the model considers variables such as flow, speed, and density, which may be related, in a hydraulic context, to quantities such as discharge, flow velocity, and water storage or volume. More generally, its objective is to capture the spatio-temporal dynamics of a distributed system defined over a network.

To jointly represent spatial and temporal dependencies, the T-GCN combines a Graph Convolutional Network (GCN)~\citep{kipf2016semi}, which learns topological and neighbourhood relationships, with a Gated Recurrent Unit (GRU)~\citep{Kyunghyun2014}, which models temporal variations in the graph signal. In the original application, spatial dependency arises from the structure of the road network, where traffic conditions at a given location are influenced by neighbouring upstream and downstream segments. Temporal dependency reflects the dynamic evolution of traffic over time, including recurrent patterns and short-term variations.

The T-GCN has shown strong predictive performance on real-world traffic datasets, largely owing to its ability to jointly capture spatial and temporal dependencies. Given the structural similarities between traffic networks and free-surface flow systems—namely constrained spatial interactions and continuous temporal evolution—this architecture provides a relevant basis for investigating ANN-based approaches to spatio-temporal floodplain modelling.

The T-GCN model represents the computational domain and therefore organise data as a graph, a mathematical structure well suited for modeling complex systems characterized by interconnections. Formally, a graph is defined as:
$G = (\mathbf{V}, \mathbf{E})$
where $\mathbf{V}$ is the set of nodes (e.g., individuals or mesh cells) and $\mathbf{E}$ is the set of edges, encoding relationships or interactions between nodes (e.g., physical distances between neighboring cells).

Each node $v \in \mathbf{V}$ is associated with a feature vector $\mathbf{X}_v$ at a given time $t$. These vectors form the temporal input matrix $\mathbf{X}_t \in \mathbb{R}^{N \times F}$, where $N$ is the number of nodes and $F$ the number of features per node (in other words, the dimension of \( \mathbf{X}_v \)).

\subsubsection{Learning spatial relations with Graph Convolutional Networks (GCN)}
\phantomsection
\label{subsubsec:apprentissage-relations-spatiales-gcn}
The GCN layer performs a graph convolution operation to aggregate information from each node’s neighbors. Formally~\citep{kipf2016semi}:

\begin{equation}
    \textbf{H}^{(l+1)} = \sigma \left(\tilde{\textbf{D}}^{-1/2} \tilde{\textbf{A}} \tilde{\textbf{D}}^{-1/2} \textbf{H}^{(l)} \textbf{W}^{(l)} +\textbf{b}^{(l)} \right)
\end{equation}
where:

\begin{itemize}[leftmargin=1.em]
    \item \(\tilde{\mathbf{A}} = \mathbf{A} + \mathbf{I}\).
    The adjacency matrix \( \mathbf{A} \in \mathbb{R}^{N \times N} \) encodes the connections between the \( N \) nodes of the graph, each entry \( a_{ij} \) representing the relationship between node \( i \) and node \( j \). 
    The values of \( a_{ij} \) can be binary (0 if no link exists, 1 if a link exists), or continuous, ranging from 0 to 1, in order to model weighted static relationships (such as elevation differences, distances or friction coefficients). 
    Adding the identity matrix \( \mathbf{I} \) to the adjacency matrix \( \mathbf{A} \), i.e., \( \tilde{\mathbf{A}} = \mathbf{A} + \mathbf{I} \), introduces self-loops. 
    This ensures that each node takes into account its own information during aggregation, not just that of its neighbors. This operation has a natural analogy with finite-volume numerical methods used in hydraulics, where the state of a cell at time \( t+\Delta t \) is determined from its own state at time \( t \), to which the incoming and outgoing fluxes from neighboring cells are added. Similarly, in a GCN, updating a node’s representation combines information from adjacent nodes and its own previous representation.
    
    \item \( \tilde{\textbf{D}} \in \mathbb{R}^{N \times N} \) is the diagonal degree matrix associated with \( \tilde{\mathbf{A}} \), defined as \( \tilde{\mathbf{D}}_{ii} = \sum_j \tilde{\mathbf{A}}_{ij} \).
    
    \item \( \mathbf{H}^{(l)} \in \mathbb{R}^{N \times F_l} \) denotes the feature matrix at layer \( l \) of the network, where \( F_l \) is the dimension of the input features for this layer. In particular, at the model input, we have \( \mathbf{H}^{(0)} = \mathbf{X}_t \), with \( F_0 = F \) corresponding to the number of features per node in the input data.
    
    \item \( \mathbf{W}^{(l)} \in \mathbb{R}^{F_l \times F_l'} \) denotes the weight matrix to be learned at layer \( l \), where \( F_l \) is the input dimension and \( F_l' \) the output dimension of that layer.
    
    \item \( \mathbf{b}^{(l)} \in \mathbb{R}^{1 \times F_l'} \) is the bias vector associated with layer \( l \), learned jointly with \( \mathbf{W}^{(l)} \). It is shared across all nodes and added to each row of the output via implicit broadcasting, avoiding the need to learn a separate bias for each node.
    
    \item \( \sigma \) is a nonlinear activation function.

    \item \( \mathbf{H}^{(l+1)} \in \mathbb{R}^{N \times F_l'} \) denotes the feature matrix at layer \( l+1 \), where \( F_l' \) is the output dimension of this layer.
\end{itemize}

This convolution operation allows each node to aggregate information from its direct neighbors according to the graph structure. Intuitively, it is akin to “listening” to what happens in its neighborhood in order to adjust its own representation. In this way, each node gradually builds a richer representation of its local environment. In the case of a road network or a meshed hydraulic domain, this aggregation enables, for example, a cell (or a measurement point) to take into account not only its own state (such as water level or flow rate) but also the states of neighboring connected cells, weighted by the mesh topology. This mechanism mimics the local propagation of information: a variation in one area influences its neighbors, which is consistent with the physical behavior of water flow. By maintaining a structured representation of spatial relationships (via the adjacency matrix), graph convolution thus facilitates the learning of coherent local dynamics while allowing the model to incorporate the spatial heterogeneity of the system being modeled.

\subsubsection{Learning temporal relations with an RNN}
To capture the temporal evolution of water levels, the T-GCN model combines the spatial aggregation capabilities of GCNs with the sequential modeling capabilities of recurrent neural networks (RNNs)~\citep{ELMAN1990179}.

The internal evolution of an RNN is governed by the following equation:
\begin{equation}
    \textbf{h}_{t} = \text{RNN}(\textbf{z}_{t}, \textbf{h}_{t-1})
\label{eq:gru_update}
\end{equation}
in which:
\begin{itemize}[leftmargin=1.em]
    \item $\mathbf{z}_t$ corresponds to the input vector at time $t$, that is, the new information available at that moment. In our study, this consists of the spatial representations extracted by the GCN layer, which summarize the state of the system while accounting for local interactions between graph nodes (for example, water exchanges between neighboring cells in a flow domain).
    
    \item $\mathbf{h}_{t-1}$ denotes the hidden state at time $t-1$. It encodes the history of previous observations, allowing the model to retain memory of the system’s temporal evolution. This history is essential for modeling dynamic phenomena such as flood propagation.
    
    \item $\mathbf{h}_t$ represents the updated hidden state at time $t$. It results from the combination of the stored state $\mathbf{h}_{t-1}$ and the new information $\mathbf{z}_t$, thus providing a dynamic update of the system’s internal representation. This fusion allows the model to capture temporal regularities while adapting to instantaneous local changes.
\end{itemize}

This combination enables the model to capture temporal dynamics continuously by updating its internal representation as the system evolves over time. A more detailed explanation of recurrent neural networks (RNNs), and in particular Long Short-Term Memory (LSTM) architectures, can be found in~\citep{Hochreiter1997}.

\subsubsection{GCN-GRU combination in T-GCN}
At each time step $t$:
\begin{enumerate}
    \item The GCN layer processes the feature matrix $\textbf{X}_t$ to generate a spatial representation $\textbf{z}_t$.
    \item This representation is then passed to the GRU unit, where the hidden state $\mathbf{h}_t$ is updated according to Eq.~\eqref{eq:gru_update}.
\end{enumerate}

\begin{figure}
    \centering
    \includegraphics[width=10cm]{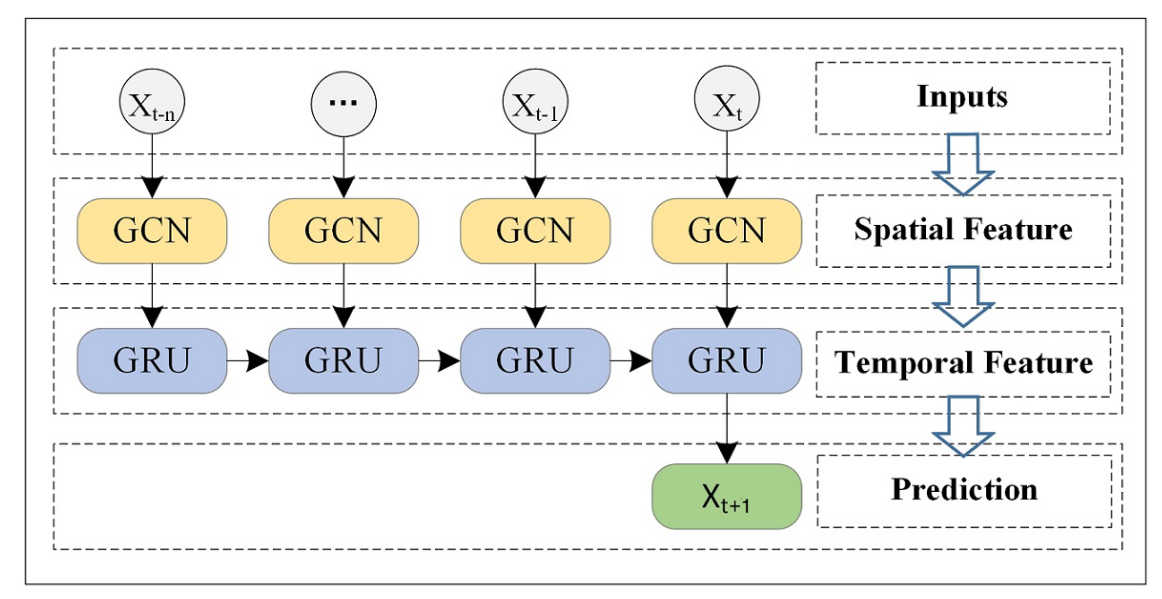}
    \caption{Unfolded representation of the T-GCN model architecture. At each time step $t$, GCNs extract spatial features, which are then processed by GRUs to model temporal dependencies. The resulting spatio-temporal representations are used to predict future states, here hydrological flow ($\mathbf{X}_{t+1}$)~\citep{Zhao2020}. \textit{Reproduced with permission from Zhao et al., 2020 © IEEE.}}
    \label{fig:TGCN model}
\end{figure}

This GCN-GRU hybrid approach allows the T-GCN model to learn spatio-temporal dependencies underlying the observed phenomena, here hydrological flow. By combining spatial interactions between graph nodes with the temporal evolution of the system, this architecture is particularly well suited to modelling dynamic graph-structured processes~\citep{Zhao2020}(see \figurename~\ref{fig:TGCN model}).

After being processed by the GCN and RNN components, the final hidden representation can either be fed into a linear layer to produce predictions or used directly as the model output.

During training, the model parameters are optimized to minimize the discrepancy between the predicted outputs and the corresponding reference values. This discrepancy can be quantified using the mean squared error (MSE) loss function:

\begin{equation}
    \mathcal{L}_{\mathrm{MSE}} = \frac{1}{P} \sum_{i=1}^{P} (y_i - \hat{y}_i)^2
    \label{eq:mse_loss}
\end{equation}
where $y_i$ denotes a reference target and $\hat{y}_i$ the corresponding model prediction. The set of predictions may span a spatio-temporal domain composed of $P = N \times T$ elements, where $N$ is the number of graph nodes and $T$ is the length of the temporal sequence used for BPTT.

The network weights are then iteratively updated using an optimization algorithm, such as Adam~\citep{kingma2014adam}, so as to minimize this loss. The training of the T-GCN model relies on the Backpropagation Through Time (BPTT) technique~\citep{Werbos1990}. This method enables the computation of gradients both through the GCN layers (for spatial learning) and the RNN layers (for temporal learning). The combined gradients are then used to jointly update the weights of the GCN and GRU components. One of the main strengths of the T-GCN lies in its end-to-end learning capability, meaning that it simultaneously integrates the extraction of spatial dependencies and the learning of temporal dynamics within a single optimization process. Unlike traditional approaches, which often handle spatial and temporal dimensions separately, T-GCN adjusts the parameters of the spatial GCN layer and the temporal RNN layer at the same time, directly minimizing the prediction error. This unified architecture promotes a more coherent and efficient modeling of spatiotemporal phenomena, such as hydraulic flows.

Thus, although the original T-GCN architecture provides a relevant basis for hydraulic flow modelling, several modifications were required to obtain a more parameter-efficient architecture and improve computational efficiency.

The following section details these adaptations and describes how the original T-GCN model was tailored to the specific requirements of the hydraulic flow-modelling application considered here.

\subsection{The HydroGCN Model}
HydroGCN is derived from the T-GCN architecture described in the previous
section and is designed as a compact graph-based surrogate of the SW2D-DDP
hydraulic model. Rather than introducing a recurrent GRU unit, HydroGCN combines
an encoder, a graph-convolutional spatial representation, a lightweight
state-fusion layer, and a decoder. The model operates directly on the graph
constructed from the SW2D-DDP computational mesh, such that each graph node
represents one hydraulic cell and graph edges represent the corresponding
spatial connectivity.

At each autoregressive transition, the model receives a node-feature matrix
\begin{equation}
    \mathbf{X}_t \in \mathbb{R}^{N \times F},
\end{equation}
where $N$ denotes the number of graph nodes and $F$ the number of dynamic
features per node. In the present study, $F=2$, corresponding to water depth
and discharge. No static node features are supplied to the network; spatial
information is represented through the graph connectivity.

The water-depth feature represents the current hydraulic state. At the
beginning of each validation or evaluation rollout, the distributed state is
initialized once from the corresponding SW2D-DDP water-depth field. At
subsequent time steps, HydroGCN recursively uses its own reconstructed
water-depth field as the input state for the next prediction. In the standard
configuration, the Deerhurst downstream node constitutes an exception: its
water-depth feature is prescribed at every time step from the corresponding
SW2D-DDP-derived water depth. The discharge feature represents the external
upstream forcing and is non-zero only at the graph nodes corresponding to the
upstream discharge boundaries. The detailed forcing, initialization, and
autoregressive evaluation procedures are described in
Section~\ref{sec:experimental_design}.

HydroGCN does not directly predict the water depth at the next time
step. Instead, its raw output is the node-wise water-depth increment
\begin{equation}
    \widehat{\Delta \mathbf{h}}_{t+1}
    \in \mathbb{R}^{N\times 1},
\end{equation}
corresponding to the predicted change in water depth between two
consecutive hydraulic states. The predicted increment is expressed in
normalized space and is added to the current normalized water-depth
state to reconstruct the next state. The reconstructed water-depth field
is then propagated autoregressively and converted back to physical units
for subsequent analysis. The precise target definition and reconstruction
procedure are given in Section~\ref{sec:experimental_design}.

The final HydroGCN architecture consists of four main components: an encoder,
a shared graph-convolutional module, a state-fusion layer, and a decoder.

\paragraph{Encoder}
The two input features are first projected into a higher-dimensional latent
space using a fully connected layer:
\begin{equation}
    \mathbf{H}_0 =
    \mathrm{ReLU}
    \left(
        \mathbf{X}_t \mathbf{W}_e + \mathbf{b}_e
    \right),
\end{equation}
where
$\mathbf{W}_e \in \mathbb{R}^{F \times h_d}$ and
$\mathbf{b}_e \in \mathbb{R}^{1 \times h_d}$ are trainable parameters and
$h_d$ is the hidden dimension. The resulting representation
$\mathbf{H}_0 \in \mathbb{R}^{N \times h_d}$ provides a higher-dimensional
latent representation of the hydraulic state and forcing before spatial
aggregation. In the configuration used in this study, $F=2$ and $h_d=50$,
resulting in 150 trainable encoder parameters.

\paragraph{Spatial graph convolution}
Spatial interactions are represented using a graph-convolutional module acting
on the connectivity of the hydraulic mesh. The same GCNConv module is applied
twice consecutively:
\begin{equation}
    \mathbf{Z}_1 =
    \mathrm{ReLU}
    \left(
        \mathrm{GCN}(\mathbf{H}_0,\mathbf{A})
    \right),
\end{equation}
\begin{equation}
    \mathbf{Z}_2 =
    \mathrm{GCN}(\mathbf{Z}_1,\mathbf{A}),
\end{equation}
where $\mathbf{A}$ represents the graph connectivity and
$\mathbf{Z}_1,\mathbf{Z}_2 \in \mathbb{R}^{N \times h_d}$. The two
applications share the same trainable weights. Consequently, the
$50\rightarrow50$ GCNConv module contains 2,550 unique trainable parameters,
which are counted only once in the model parameterization.

Applying the shared graph-convolutional module twice extends the spatial
aggregation beyond a single graph-convolution operation while limiting the
number of additional trainable parameters. The two-pass configuration was
retained for the experiments presented here.

\paragraph{State fusion}
The recurrent GRU component of T-GCN is replaced in HydroGCN by a lightweight
latent-state fusion mechanism. At each transition, the graph-convolutional
representation $\mathbf{Z}_{2,t}$ is concatenated with the latent state from
the preceding transition, $\mathbf{H}_{t-1}\in\mathbb{R}^{N\times h_d}$, and
transformed according to
\begin{equation}
    \mathbf{H}_{t} =
    \sigma
    \left(
        [\mathbf{Z}_{2,t} \| \mathbf{H}_{t-1}]
        \mathbf{W}_z + \mathbf{b}_z
    \right),
\end{equation}
where $\|$ denotes concatenation,
$\mathbf{W}_z \in \mathbb{R}^{2h_d \times h_d}$,
$\mathbf{b}_z \in \mathbb{R}^{1 \times h_d}$, and $\sigma$ is the
element-wise sigmoid activation function. The latent state is initialized as
$\mathbf{H}_0=\mathbf{0}$ at the beginning of each temporal sequence and is
propagated across the successive transitions within that sequence. During the
annual validation and evaluation rollouts, the latent state is reset between
successive windows of $T$ transitions, as described in
Section~\ref{sec:training_strategy}.

Unlike the GRU used in T-GCN, this mechanism does not use recurrent gates.
Temporal information is represented through two complementary pathways:
the propagated latent state $\mathbf{H}_{t}$ and the autoregressive propagation
of the reconstructed physical water-depth field between successive
transitions. The influence of the temporal training context is evaluated
separately in Section~\ref{sec:experimental_design}, where the model-specific
definition of $T$ is provided.

\paragraph{Decoder}
The updated latent state is finally mapped to one output value per graph node:
\begin{equation}
    \mathbf{O}_{t+1}
    =
    \tanh
    \left(
        \mathbf{H}_{t}\mathbf{W}_d+\mathbf{b}_d
    \right),
\end{equation}
where
$\mathbf{W}_d \in \mathbb{R}^{h_d \times 1}$ and
$\mathbf{b}_d \in \mathbb{R}^{1 \times 1}$ are trainable parameters.
The decoder therefore contains 51 trainable parameters. The output
$\mathbf{O}_{t+1}\in\mathbb{R}^{N\times1}$ represents the transformed
prediction of the water-depth increment. This increment is subsequently used
to reconstruct the water-depth field at the next time step through the
autoregressive update described in Section~\ref{sec:experimental_design}.

Table~\ref{tab:HydroGCN_params} summarizes the dimensions and number of unique
trainable parameters of the different components for $F=2$, $F'=1$, and
$h_d=50$. HydroGCN contains 7,801 unique trainable parameters. Because the
GCNConv module is reused in both graph-convolution operations, its 2,550
parameters are counted only once. The corresponding model pseudocode is
provided in Appendix~\nameref{appendix}.

\begin{table}[htbp]
\caption{Input and output dimensions and unique trainable parameters of the
HydroGCN architecture for $F=2$, $F'=1$, and $h_d=50$. The shared GCNConv
module is applied twice but its parameters are counted only once.}
\label{tab:HydroGCN_params}
\centering
\small
\setlength{\tabcolsep}{3pt}

\begin{tabular}{@{}lccc@{}}
\hline
\textbf{Layer} &
\makecell{\textbf{Input}\\\textbf{dimension}} &
\makecell{\textbf{Output}\\\textbf{dimension}} &
\makecell{\textbf{Trainable}\\\textbf{parameters}} \\
\hline

Encoder (Linear) &
2 & 50 &
$2\times50+50=150$ \\

GCNConv (shared) &
50 & 50 &
$50\times50+50=2{,}550$ \\

State fusion ($\mathrm{linear}_z$) &
$2\times50=100$ & 50 &
$100\times50+50=5{,}050$ \\

Decoder (Linear) &
50 & 1 &
$50\times1+1=51$ \\

\hline
\textbf{Total} & -- & -- & $\mathbf{7{,}801}$ \\
\hline
\end{tabular}
\end{table}

In summary, HydroGCN retains the graph-based spatial representation of T-GCN
while replacing its GRU-based recurrent component with a substantially simpler
state-fusion mechanism. Combined with autoregressive propagation of the
reconstructed hydraulic state, this provides a compact graph-based formulation
for emulating the distributed SW2D-DDP dynamics considered in this study.

\subsection{Study Area, Hydraulic Configuration, and Dataset}
\label{sec:study_area_dataset}

The Lower Severn floodplain in the United Kingdom was selected as the real-world case study. The domain combines an irregular floodplain geometry, the confluence of two major rivers, multiple upstream inflows, and time-varying hydraulic boundary conditions, providing a suitable setting for evaluating graph-based hydraulic surrogates on a realistic computational domain.

\subsubsection{Lower Severn Study Area}
\label{sec:study_area}

The River Severn, the longest river in Great Britain, flows from its source in the Welsh hills to the Bristol Channel. Its catchment is predominantly rural, interspersed with urban settlements such as Worcester, Tewkesbury, and Evesham. The river can be divided into four main sections: the Upper Severn in the Welsh Mountains, the Shropshire-Cheshire Plain between Welshpool and Ironbridge, the Middle Severn from Ironbridge to Worcester, and the Lower Severn in the Gloucester valley. The Cambrian Mountains, rising to approximately 1,000m, receive up to 2,500mm of annual precipitation. The Valley of Powis, oriented from southwest to northeast, features a narrow floodplain and a relatively steep channel characterised by gravel beds and frequent braided sections, and is subject to recurrent flooding~\citep{Newson_1978}.

\begin{figure}
\centering
\includegraphics[width=12.7cm]{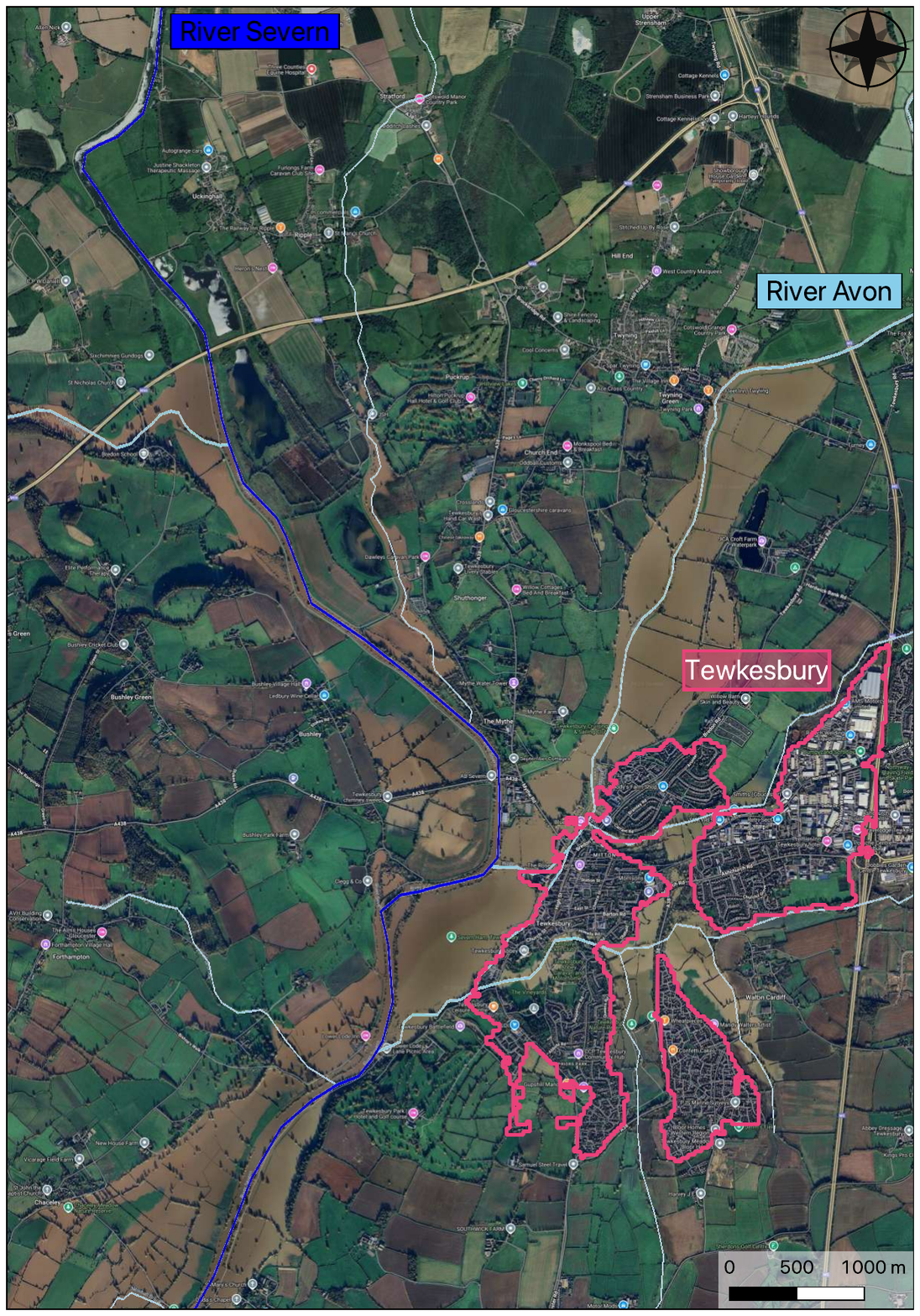}
\caption{Lower Severn floodplain study area. Basemap: Google Satellite Hybrid; map data and imagery © Google, © Maxar Technologies. Figure produced using QGIS.}
\label{fig:Severn}
\end{figure}

The present study focuses on the Lower Severn floodplain around the confluence of the River Severn and the River Avon near Tewkesbury (Figure~\ref{fig:Severn}). The hydraulic domain extends from the upstream boundaries at Saxons Lode on the River Severn and Bredon on the River Avon to the downstream boundary at Deerhurst. Mythe Bridge, located within the modelled domain, provides an independent gauging station used for observational evaluation.

\subsubsection{SW2D-DDP Configuration and Boundary Conditions}
\label{sec:sw2d_configuration}

\begin{figure}[H]
\centering
\includegraphics[width=\textwidth, height=0.85\textheight, keepaspectratio]{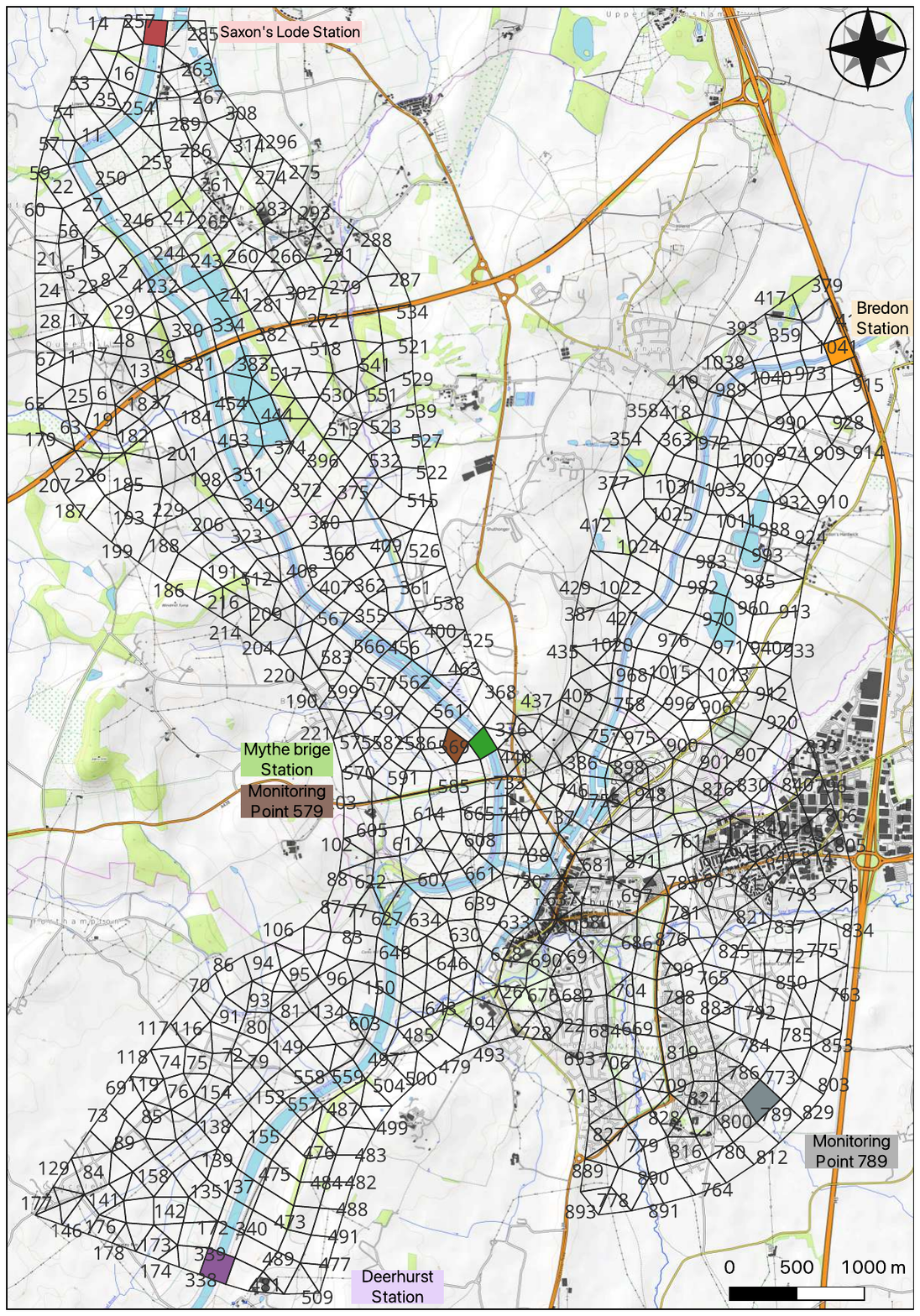}
\caption{Mesh of the \texttt{SW2D-DDP} model covering the confluence of the
Severn and Avon rivers. The domain is discretized into irregular polygonal
cells. Hydrometric stations associated with the boundary conditions and the
independent Mythe Bridge evaluation are highlighted in color, along with the
locations of measurement points.}
\label{fig:severn_mesh}
\end{figure}

The hydraulic simulations were performed using the established Lower Severn \texttt{SW2D-DDP} configuration based on the computational mesh developed by~\citet{Ayoub2022} (Figure~\ref{fig:severn_mesh}). The domain is discretised into irregular polygonal cells, allowing the river channels and surrounding floodplain to be represented using the depth-dependent porosity formulation described in Section~\ref{SW2D}. The established Lower Severn configuration was previously calibrated and evaluated for the 2007 and 2012 flood events~\citep{Ayoub2022}. The same hydraulic configuration and parameterisation were retained for the 2019--2023 simulation, without independent recalibration for the present surrogate study.

As a physics-based hydraulic model, SW2D-DDP remains subject to uncertainties associated with the representation of terrain and bathymetry, friction parameterisation, depth-dependent porosity functions, wetting--drying treatment, numerical discretisation, and prescribed hydraulic forcing. These limitations are relevant to the present surrogate-modelling framework because the spatially distributed target fields used to train the graph-based models are generated by SW2D-DDP and therefore inherit the assumptions and uncertainties of the reference hydraulic simulator.

In the established hydraulic configuration, the initial state was prescribed using a spatially uniform water condition within the river based on the downstream hydraulic condition at Deerhurst, without a separate warm-up or spin-up period. For the 2019--2023 simulation, measured discharges at Saxons Lode and Bredon were prescribed directly at the two upstream boundaries, while the measured water level at Deerhurst was prescribed directly at the downstream boundary. The original hydrometric records were available at 15-min intervals and were linearly interpolated to the temporal resolution required by the hydraulic simulation. SW2D-DDP output fields were recorded at 30-min intervals and subsequently used to construct the surrogate-model dataset. No missing values were present in the hydrometric records used in this study.

\begin{figure}[H]
\centering
\includegraphics[width=\textwidth]{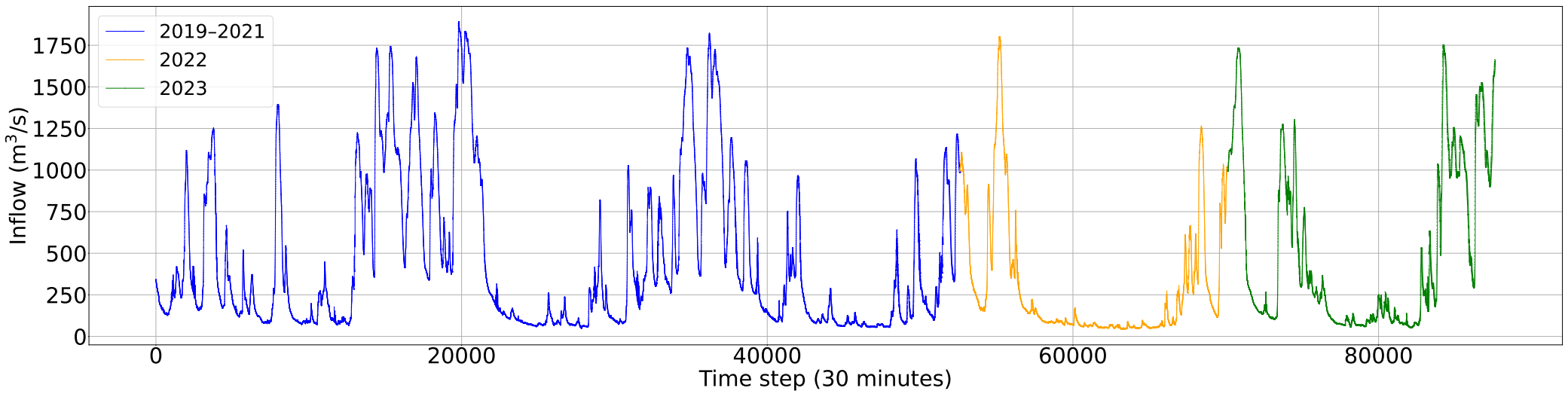}
\caption{Measured discharge at Saxons Lode on the River Severn used as the upstream boundary condition of \texttt{SW2D-DDP}.}
\label{fig:severn_train-val_Severn}
\end{figure}

\begin{figure}[H]
\centering
\includegraphics[width=\textwidth]{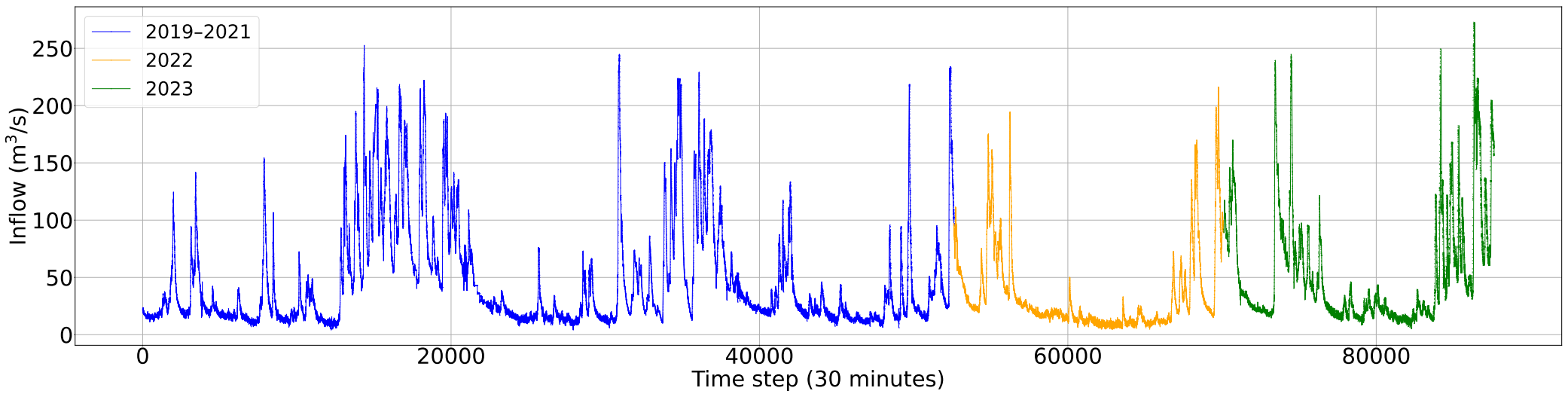}
\caption{Measured discharge at Bredon on the River Avon used as the upstream boundary condition of \texttt{SW2D-DDP}.}
\label{fig:severn_train-val_Avon}
\end{figure}

\begin{figure}[H]
\centering
\includegraphics[width=\textwidth]{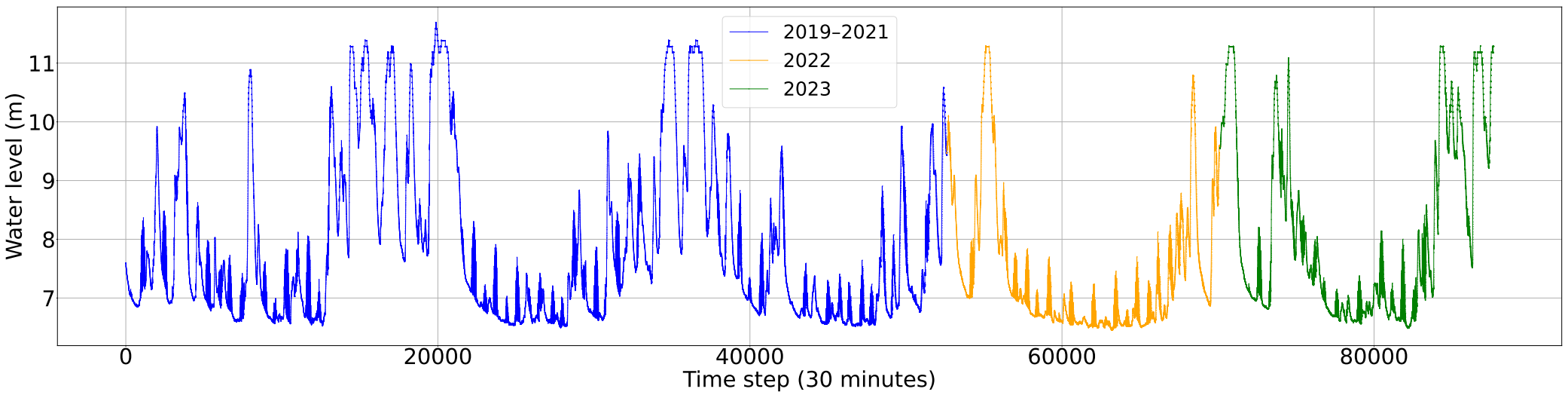}
\caption{Measured water level at Deerhurst used as the downstream boundary condition of \texttt{SW2D-DDP}.}
\label{fig:severn_train-val_Deerhurst}
\end{figure}

These hydrometric boundary conditions constitute prescribed hydraulic forcings rather than parameters estimated during surrogate training. In particular, the measured water level at Deerhurst is directly imposed as the downstream boundary condition of SW2D-DDP and therefore cannot be considered an independent observation for validation of the hydraulic model. Independent pointwise observational evaluation is instead performed at Mythe Bridge, as described in Section~\ref{sec:mythe_evaluation} (See \figurename s~\ref{fig:severn_train-val_Severn}--\ref{fig:severn_train-val_Deerhurst}).

\subsubsection{Dataset Description and Characteristics}
\label{sec:dataset_characteristics}

In the absence of continuous spatially distributed observations of water depth over the entire floodplain, SW2D-DDP was used to generate the reference hydraulic dataset. The processed dataset contains 87,648 half-hourly states spanning 1 January 2019 00:00 to 31 December 2023 23:30. For the subsequent experimental protocol, the dataset was divided chronologically into three consecutive periods: 2019--2021 (52,608 states), 2022 (17,520 states), and 2023 (17,520 states).

\begin{figure}[H]
\centering
\includegraphics[width=\textwidth, height=0.91\textheight, keepaspectratio]{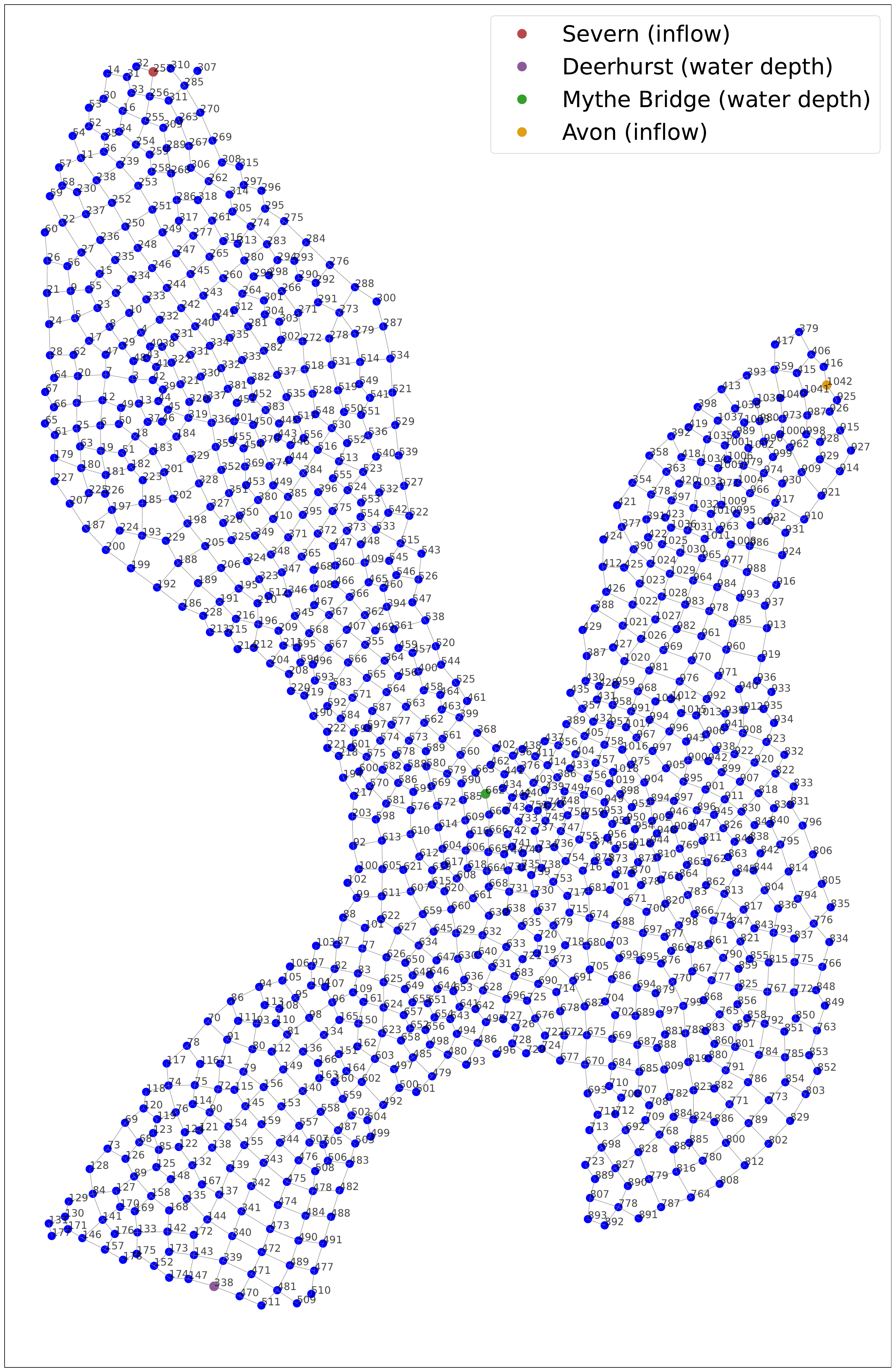}
\caption{Graph constructed from the SW2D-DDP computational mesh for the
graph-based surrogate models. Nodes correspond to hydraulic cells and edges
connect cells sharing a common interface. The two upstream forcing nodes,
the Deerhurst downstream-conditioning node, and the independent Mythe Bridge
evaluation location are highlighted.}
\label{fig:severn_graph}
\end{figure}

The graph was constructed directly from the SW2D-DDP computational mesh (Figure~\ref{fig:severn_graph}). Each hydraulic cell is represented by a graph node located at its barycentre, and edges connect nodes whose corresponding cells share a common interface. The resulting graph comprises 1,042 nodes and 3,562 directed edge entries representing symmetric cell adjacency. It therefore preserves the native irregular spatial connectivity of the hydraulic discretisation without requiring interpolation of the SW2D-DDP fields onto a regular grid.

Dynamic information comprises the spatially distributed SW2D-DDP water depth and the upstream discharge forcings at Saxons Lode and Bredon. Downstream conditioning is provided by the SW2D-DDP-derived water depth at Deerhurst node~337, obtained by subtracting the local bed elevation from the corresponding water-surface elevation. This quantity is therefore distinct from the measured water level prescribed directly as the downstream boundary condition of SW2D-DDP. Rather than predicting the absolute water depth directly, the graph-based models predict the change in water depth between two consecutive 30-min time steps.

Table~\ref{tab:dataset_statistics} summarises the descriptive statistics of the principal hydraulic variables over the complete 2019--2023 dataset.

\begin{table}[H]
\centering
\caption{Descriptive statistics of the principal hydraulic variables in the
2019--2023 dataset.}
\label{tab:dataset_statistics}

\small
\setlength{\tabcolsep}{1.6pt}

\begin{tabular}{@{}llrrrrrr@{}}
\toprule
Variable & Unit & Mean & SD & Min & Median & P95 & Max \\
\midrule

\makecell[l]{Saxons Lode\\discharge}
& m$^3$~s$^{-1}$
& 436.315 & 460.897 & 41.708 & 218.990 & 1453.297 & 1891.276 \\

\makecell[l]{Bredon\\discharge}
& m$^3$~s$^{-1}$
& 45.926 & 45.394 & 4.176 & 25.429 & 150.778 & 272.837 \\

\makecell[l]{Deerhurst\\water depth}
& m
& 4.957 & 1.420 & 3.551 & 4.333 & 8.281 & 8.794 \\

\makecell[l]{SW2D-DDP distributed\\water depth}
& m
& 0.561 & 1.368 & 0.000 & 0.000 & 4.035 & 8.794 \\

\bottomrule
\end{tabular}
\end{table}

The two upstream boundaries exhibit markedly different discharge regimes. Saxons Lode has a mean discharge of 436.315m$^3$s$^{-1}$ and a 95th percentile of 1453.297m$^3$s$^{-1}$, compared with 45.926 and 150.778m$^3$s$^{-1}$ at Bredon, respectively. The SW2D-DDP-derived Deerhurst graph-node depth ranges from 3.551 to 8.794m and must be distinguished from the absolute downstream water-surface elevation prescribed as the SW2D-DDP boundary condition. The distributed SW2D-DDP water depth is strongly right-skewed, with a median of 0m, a mean of 0.561m, and a 95th percentile of 4.035m, indicating that at least half of the node--time combinations are dry, while less frequent inundated states reach substantially greater depths.

Because the three chronological periods contain different hydraulic conditions, their high-flow characteristics were also examined separately. Table~\ref{tab:split_statistics} reports the 95th percentile and maximum values of the principal boundary-condition variables for each period.

\begin{table}[H]
\centering
\caption{Hydrological characteristics of the three chronological periods used in the experimental dataset.}
\label{tab:split_statistics}
\begin{tabular}{llrrr}
\toprule
Variable & Statistic & 2019--2021 & 2022 & 2023 \\
\midrule
Saxons Lode discharge
& P95 & 1513.021 & 1114.858 & 1483.159 \\
& Max & 1891.276 & 1801.690 & 1751.919 \\
\addlinespace
Bredon discharge
& P95 & 154.368 & 116.076 & 172.917 \\
& Max & 252.494 & 215.996 & 272.837 \\
\addlinespace
Deerhurst water depth
& P95 & 8.283 & 7.254 & 8.283 \\
& Max & 8.794 & 8.394 & 8.395 \\
\bottomrule
\end{tabular}
\end{table}

The 2022 period generally exhibits lower high-flow conditions than the 2019--2021 and 2023 periods, particularly in terms of the 95th-percentile discharges at both upstream boundaries. In contrast, 2023 contains substantial high-flow conditions comparable in magnitude to those represented during 2019--2021. The 95th-percentile discharge at Saxons Lode is 1483.159~m$^3$s$^{-1}$ in 2023, compared with 1513.021m$^3$s$^{-1}$ during 2019--2021, while Bredon reaches its highest discharge over the complete 2019--2023 dataset during 2023 (272.837m$^3$s$^{-1}$). The 95th-percentile Deerhurst graph-node water depth is 8.283m in both periods. Thus, the final chronological period includes substantial high-flow conditions rather than being restricted to hydrologically mild states.

\subsection{Experimental Design}
\label{sec:experimental_design}

\begin{figure}[H]
\centering
\includegraphics[width=\textwidth]{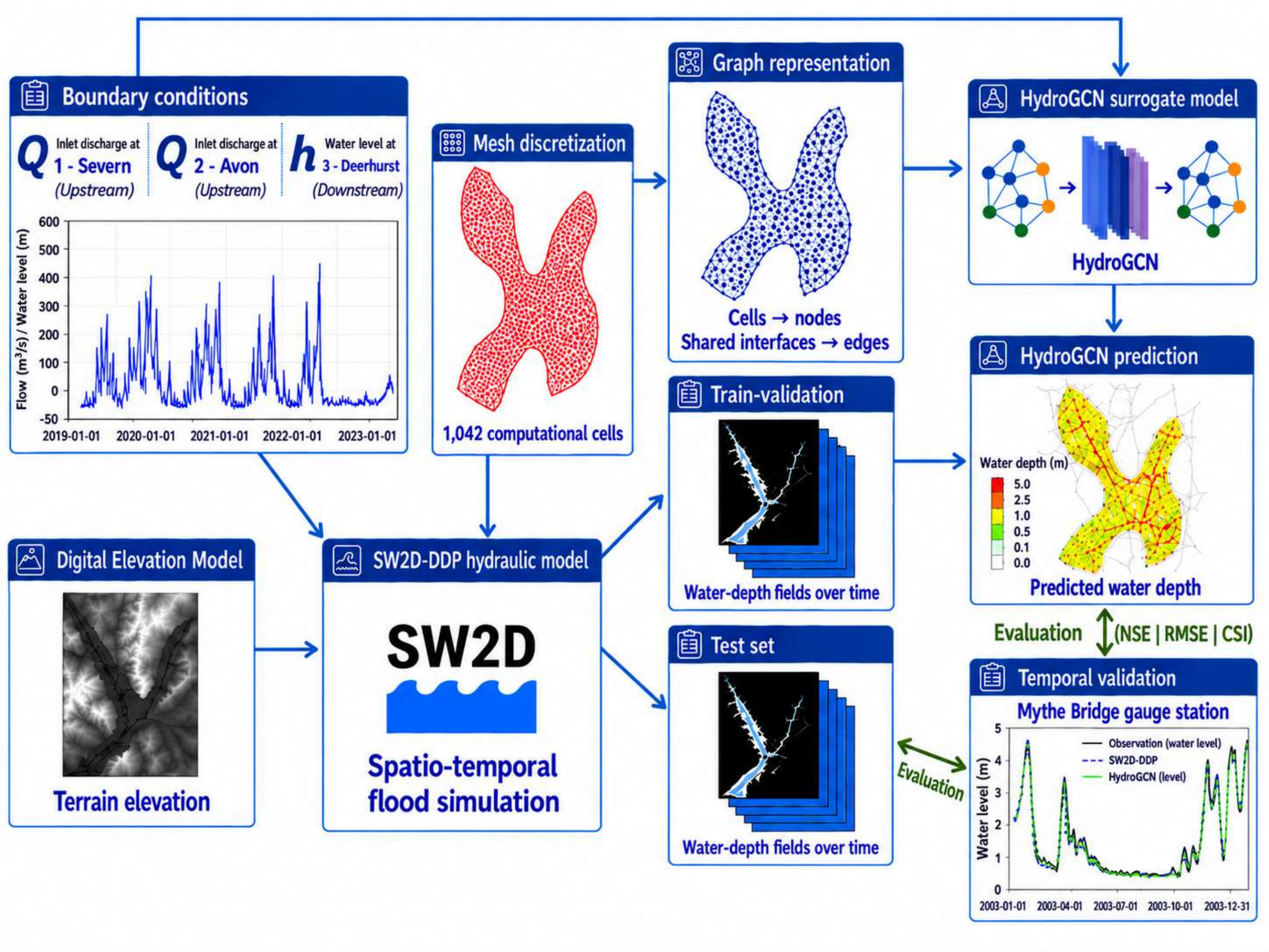}
\caption{Experimental workflow used to train and evaluate HydroGCN and T-GCN.}
\label{fig:workflow}
\end{figure}

The experimental protocol was designed to evaluate the ability of HydroGCN to reproduce the spatio-temporal dynamics generated by SW2D-DDP, while explicitly assessing the influence of temporal training context and stochastic variability. HydroGCN was also compared with the recurrent T-GCN architecture from which it was adapted. Figure~\ref{fig:workflow} summarises the complete workflow, from hydraulic forcing and SW2D-DDP simulation to graph-based surrogate training and independent evaluation.

\subsubsection{Input Features and Data Preparation}
\label{sec:input_features}

At each 30-min time step, the graph-based models predict the spatially
distributed change in water depth over the 1,042 hydraulic cells. No static
node features are supplied to the models; spatial information is represented
through the graph connectivity inherited directly from the SW2D-DDP
computational mesh.

Each graph node has two dynamic input features: water depth and discharge.
Water depth is defined at every node, whereas the discharge feature represents
the two upstream boundary forcings. The measured Saxons Lode discharge is
assigned only to the graph node corresponding to the Severn upstream boundary,
and the measured Bredon discharge only to the graph node corresponding to the
Avon upstream boundary. Before normalization, the discharge feature is set to
zero at all other nodes. At Deerhurst, the water-depth input is prescribed at
each time step using the SW2D-DDP-derived downstream water depth described in
Section~\ref{sec:dataset_characteristics}.

The dynamic input features were normalized using feature-wise min--max scaling,
with the scaling parameters computed exclusively from the 2019--2021 training
period. For each input variable $x$, the normalized value was computed as
\begin{equation}
x_{\mathrm{norm}}
=
\frac{x-x_{\min}^{\mathrm{train}}}
{x_{\max}^{\mathrm{train}}-x_{\min}^{\mathrm{train}}},
\label{eq:normalisation}
\end{equation}
where $x_{\min}^{\mathrm{train}}$ and $x_{\max}^{\mathrm{train}}$ denote the
minimum and maximum values of that variable over the training period. The same
training-derived scaling parameters were subsequently applied unchanged to the
2022 validation and 2023 evaluation periods, preventing information from these
periods from entering the preprocessing procedure.

The model output represents the change in water depth between two consecutive
30-min time steps. For each node $i$, the corresponding increment in physical
units is defined as
\begin{equation}
\Delta h_i^{t+1}
=
h_i^{t+1}-h_i^t,
\label{eq:depth_increment}
\end{equation}
where $h_i^t$ and $h_i^{t+1}$ denote the water depths at consecutive time
steps. Because both states are normalized using the same training-derived
scaling parameters, the corresponding increment in normalized space is
\begin{equation}
\Delta h_{i,\mathrm{norm}}^{t+1}
=
h_{i,\mathrm{norm}}^{t+1}
-
h_{i,\mathrm{norm}}^t
=
\frac{h_i^{t+1}-h_i^t}
{h_{\max}^{\mathrm{train}}-h_{\min}^{\mathrm{train}}},
\label{eq:normalized_depth_increment}
\end{equation}
where $h_{\min}^{\mathrm{train}}$ and $h_{\max}^{\mathrm{train}}$ are the
training-period scaling parameters for water depth.

The models therefore output the water-depth increment in normalized space.
The predicted increment is added to the current normalized water-depth state
to reconstruct the water depth at the next time step:
\begin{equation}
\hat{h}_{i,\mathrm{norm}}^{t+1}
=
h_{i,\mathrm{norm}}^t
+
\widehat{\Delta h}_{i,\mathrm{norm}}^{t+1}.
\label{eq:autoregressive_reconstruction}
\end{equation}
During training, this reconstructed normalized water-depth state is compared
with the corresponding normalized SW2D-DDP water-depth state at time
$t+1$ to compute the MSE loss.
Non-negative water depth is enforced after reconstruction before the resulting
state is reused as input for the subsequent autoregressive transition. At
Deerhurst, the prescribed downstream water depth is supplied at every time
step instead of the recursively predicted value. Predicted water depths are
converted back to physical units using the inverse of the training-derived
min--max transformation before performance metrics are calculated.

The models therefore learn an incremental one-step state-transition mapping
that is applied recursively to generate continuous water-depth predictions
over extended periods.

\subsubsection{Model Training and Autoregressive Evaluation}
\label{sec:training_strategy}

The three chronological periods introduced in
Section~\ref{sec:dataset_characteristics} were assigned distinct roles in the
experimental protocol. Data from 2019--2021 were used for model training,
while 2022 was used exclusively for validation during training, including
learning-rate scheduling, early stopping, and checkpoint selection. The
complete year 2023 was used as a temporally independent evaluation period.
No 2023 data were used for model training, learning-rate scheduling, early
stopping, or checkpoint selection. Performance over 2023 was subsequently
used to compare the temporal-context configurations and to retain $T=1$ for
the detailed analyses presented below.

Although the network output represents a water-depth increment, the training
loss was evaluated on the reconstructed water-depth state. At each training
transition, the predicted normalized increment was added to the current
normalized water depth to obtain the reconstructed next state, which was then
compared with the corresponding normalized SW2D-DDP water-depth field using
the mean squared error (MSE).

Model parameters were optimised using Adam with an initial learning rate of
$10^{-3}$ and no weight decay. The learning rate was adjusted using a
ReduceLROnPlateau scheduler based on the validation MSE loss, with a reduction
factor of 0.5 and a patience of 10 epochs. Training was limited to a maximum
of 200 epochs.

Early stopping was based on the NSE obtained over the continuous 2022 validation rollout, with a patience of 20 epochs and a minimum improvement threshold of zero. The checkpoint yielding the best validation NSE was retained for subsequent evaluation. Thus, the criterion used for early stopping and checkpoint selection was distinct from the differentiable MSE objective used to optimise the model parameters and from the validation MSE used to control the learning-rate scheduler.

Validation and evaluation were performed as continuous autoregressive rollouts over the complete corresponding year. At the beginning of each annual rollout, the distributed water-depth state was initialised once using the corresponding SW2D-DDP water-depth field. Thereafter, the model recursively reused its own reconstructed distributed water-depth predictions as input for the following time step. No distributed SW2D-DDP water-depth field was reintroduced during the rollout. The prescribed upstream discharges at Saxons Lode and Bredon and the SW2D-DDP-derived downstream water depth at Deerhurst node~337 remained available at every time step as external hydraulic forcing.

For computational processing, each annual rollout was organised into
successive windows of $T$ transitions. Within each window, the latent state
was propagated across the $T$ successive transitions. At the beginning of
the next window, HydroGCN's fusion hidden state or T-GCN's recurrent hidden
state was reset, whereas the predicted distributed water-depth field from the
preceding window was retained as the initial physical state. Consequently,
the predicted water-depth trajectory remained autoregressive and continuous
throughout the annual rollout, even though the latent state was reset between
windows. For $T=1$, the latent state was therefore reinitialised at every
transition.

\subsubsection{Downstream Boundary-Condition Ablation}
\label{sec:downstream_ablation}

To assess the dependence of HydroGCN on downstream hydraulic information, an additional ablation experiment was performed in which the model was trained and evaluated with and without the prescribed water depth at Deerhurst. In the standard configuration, the SW2D-DDP-derived water depth at Deerhurst was supplied at every time step as downstream conditioning. In the ablated configuration, this downstream conditioning was removed, while the remaining model inputs and upstream discharge forcings were retained.

The ablation was performed for the $T=1$ HydroGCN configuration and repeated over the same five matched random seeds used in the main experiments. This experiment was designed to quantify the contribution of the downstream boundary condition to HydroGCN predictive performance and to assess its ability to propagate the hydraulic state without prescribed downstream hydraulic forcing. Both configurations were evaluated using the same chronological data partition and continuous autoregressive evaluation protocol described above.

\subsubsection{Temporal-Context Experiments}
\label{sec:temporal_context_experiments}

To investigate the influence of temporal context during training, both HydroGCN and T-GCN were evaluated using $T=1,3,6,$ and $9$. Because the two architectures handle temporal information differently, the meaning of $T$ is model-specific.

For HydroGCN, $T$ denotes the number of consecutive autoregressive state transitions contributing to the training loss. Starting from an input state, the model is recursively advanced for $T$ transitions, with its prediction at each transition used to construct the input for the next one. The training objective is therefore computed over the resulting sequence of $T$ predictions.

For T-GCN, $T$ denotes the sequence length used for Backpropagation Through Time (BPTT). The recurrent hidden state is propagated across the corresponding sequence, and gradients are backpropagated through these $T$ recurrent steps.

Accordingly, $T$ controls the temporal training procedure and should not be interpreted as the prediction horizon used for evaluation. Regardless of the value of $T$ used during training, validation and evaluation performance were assessed through the continuous year-long autoregressive rollouts described in Section~\ref{sec:training_strategy}.

\subsubsection{Baseline Comparison and Repeated Training}
\label{sec:baseline_comparison}

The recurrent T-GCN architecture was used as the learned baseline to assess whether the simplified temporal formulation adopted in HydroGCN could reproduce the hydraulic dynamics without the recurrent GRU component of the original T-GCN formulation. Both architectures were trained and evaluated under the same chronological data partition, preprocessing procedure, hydraulic forcing conditions, and temporal configurations.

For each architecture and each temporal configuration ($T=1,3,6,9$), five independent training runs were performed using matched random seeds. Matching the seeds across HydroGCN and T-GCN provided paired experimental replicates for subsequent statistical comparison while also quantifying variability arising from stochastic model initialisation and optimisation.

All reported comparisons between HydroGCN and T-GCN therefore account for both temporal-training configuration and repeated training. Predictive performance was evaluated using the metrics described in Section~\ref{sec:evaluation_framework}, and paired statistical comparisons across the five matched runs were performed as described in Section~\ref{sec:statistical_comparison}.

\subsection{Evaluation Framework}
\label{sec:evaluation_framework}

The predictive performance of the graph-based surrogate models was evaluated using complementary continuous and categorical metrics, statistical comparisons across repeated training runs, and independent observational data. Model fidelity to the SW2D-DDP reference simulations was assessed over the spatial and temporal domain, while additional evaluations against gauge observations at Mythe Bridge and Sentinel-1-derived flood extent were used to assess the ability of the models to reproduce observed hydraulic conditions.

\subsubsection{Performance Metrics}
\label{sec:performance_metrics}

The agreement between model predictions and reference values was quantified using the Nash--Sutcliffe Efficiency (NSE), Root Mean Square Error (RMSE), Mean Absolute Error (MAE), and Critical Success Index (CSI). Depending on the analysis, these metrics were applied to evaluate temporal, spatial, or combined spatio-temporal performance.

The Nash--Sutcliffe Efficiency (NSE) is defined as
\begin{equation}
\mathrm{NSE}
=
1 -
\frac{\sum_{i=1}^{n}(O_i-P_i)^2}
{\sum_{i=1}^{n}(O_i-\bar{O})^2},
\end{equation}
where $O_i$ denotes the observed or reference value, $P_i$ the corresponding model prediction, $\bar{O}$ the mean of the reference values, and $n$ the number of values considered. An NSE value close to 1 indicates strong agreement between predictions and reference values, whereas an NSE close to 0 indicates performance comparable to using the mean reference value as a predictor. Negative values indicate poorer performance.

The Root Mean Square Error (RMSE) is defined as
\begin{equation}
\mathrm{RMSE}
=
\sqrt{
\frac{1}{n}
\sum_{i=1}^{n}(O_i-P_i)^2
}.
\end{equation}
RMSE measures the magnitude of prediction errors while giving greater weight to larger deviations. Lower values indicate better agreement, with a value of zero corresponding to perfect predictions.

The Mean Absolute Error (MAE) is defined as
\begin{equation}
\mathrm{MAE}
=
\frac{1}{n}
\sum_{i=1}^{n}
\left|O_i-P_i\right|.
\end{equation}
MAE provides the average absolute magnitude of the prediction errors in the same physical units as the evaluated variable and is less sensitive to large individual errors than RMSE.

The ability of the models to reproduce flood extent was evaluated using the Critical Success Index (CSI), also known as the Threat Score. Hydraulic cells were classified as inundated when their water depth reached or exceeded 0.10~m. The CSI is defined as
\begin{equation}
\mathrm{CSI}
=
\frac{\mathrm{TP}}
{\mathrm{TP}+\mathrm{FP}+\mathrm{FN}},
\end{equation}
where TP denotes true positives, corresponding to cells classified as inundated in both the prediction and reference; FP denotes false positives, corresponding to cells classified as inundated in the prediction but not in the reference; and FN denotes false negatives, corresponding to cells classified as inundated in the reference but not in the prediction.

The CSI focuses on the agreement between inundated areas while excluding true negatives, which can dominate floodplain domains. Values range from 0 to 1, with higher values indicating greater agreement between predicted and reference inundation extents.

\subsubsection{Statistical Comparison}
\label{sec:statistical_comparison}

To account for variability associated with model initialisation and training, HydroGCN and T-GCN were each trained using five matched random seeds for every temporal configuration ($T=1,3,6,$ and $9$). Statistical comparisons between the two architectures were performed separately for each value of $T$.

Because of the small number of paired runs and without assuming normally distributed performance differences, the two models were compared using the paired Wilcoxon signed-rank test. Tests were performed independently for NSE, RMSE, MAE, and CSI, using the five matched-seed performance values for each temporal configuration. Statistical significance was assessed at the 5\% level ($\alpha=0.05$).

Given the limited sample size of five matched pairs, the statistical analysis was used as a complementary assessment of the consistency of the observed differences across repeated training runs. In particular, a non-significant result was not interpreted as evidence of equivalence between the two architectures.

\subsubsection{Evaluation against Mythe Bridge Gauge Observations}
\label{sec:mythe_evaluation}

In addition to evaluating surrogate fidelity against SW2D-DDP, an independent pointwise evaluation was performed using observed water levels at the Mythe Bridge gauging station during the 2023 evaluation period. These observations were not used for model training, validation, early stopping, or checkpoint selection.

The SW2D-DDP water-level time series at Mythe Bridge and the corresponding HydroGCN predictions were aligned with the available gauge observations over 2023. HydroGCN was not trained or calibrated using the Mythe Bridge observations. Predictions from the five independently trained models were first averaged at each time step to obtain a single mean HydroGCN time series before calculating the evaluation metrics.

Both SW2D-DDP and HydroGCN were evaluated against the gauge observations using NSE, RMSE, MAE, and bias. Bias was calculated as
\begin{equation}
\mathrm{Bias}
=
\frac{1}{n}
\sum_{i=1}^{n}
(P_i-O_i).
\end{equation}
where $P_i$ and $O_i$ denote the predicted and observed water levels, respectively. This evaluation assesses the ability of the surrogate to preserve the agreement of the underlying hydraulic model with observations at Mythe Bridge, rather than constituting a spatially distributed validation of HydroGCN against observations.

\subsubsection{Evaluation against Sentinel-1 Flood Extent}
\label{sec:sentinel_evaluation}

An additional spatial evaluation was performed using a processed Water Body Mask (WBM) derived from an ESA/Copernicus Sentinel-1 Ground Range Detected (GRD) acquisition on 14 January 2023 at 06:23:23. The closest available hydraulic model state corresponded to 06:30:00 on the same day, resulting in a temporal offset of 6min37~s between the satellite acquisition and the HydroGCN and SW2D-DDP predictions.

The water-depth fields predicted by the five independently trained HydroGCN models were first averaged cell by cell at 06:30:00 to obtain a single mean HydroGCN water-depth field for comparison with the satellite-derived flood extent.

The WBM provides a raster-based classification of water and non-water pixels. To account for the difference between this raster representation and the irregular polygonal discretisation used by SW2D-DDP and the graph-based surrogate models, the comparison was performed at the scale of complete hydraulic cells rather than using only the Sentinel-1 pixel located at each cell barycentre.

For each hydraulic cell $i$, the fraction of WBM pixels classified as water was calculated as
\begin{equation}
f_i
=
\frac{N_{\mathrm{water},i}}
{N_{\mathrm{pixels},i}},
\end{equation}
where $N_{\mathrm{water},i}$ is the number of WBM pixels classified as water within cell $i$, and $N_{\mathrm{pixels},i}$ is the total number of WBM pixels within the same cell. A hydraulic cell was classified as inundated in the satellite-derived reference when $f_i$ reached or exceeded a prescribed areal threshold.

A water-covered fraction of 10\% was retained as the reference threshold for the main comparison. To evaluate the sensitivity of the results to this classification criterion, additional thresholds of 1, 5, 20, 30, 40, and 50\% were also considered.

For HydroGCN and SW2D-DDP, a hydraulic cell was classified as inundated when its predicted or simulated water depth reached or exceeded 0.10~m. For HydroGCN, this threshold was applied to the mean water-depth field obtained from the five $T=1$ models. Agreement with the Sentinel-1-derived classification was quantified using the CSI together with precision and recall:
\begin{equation}
\mathrm{Precision}
=
\frac{\mathrm{TP}}
{\mathrm{TP}+\mathrm{FP}},
\end{equation}
and
\begin{equation}
\mathrm{Recall}
=
\frac{\mathrm{TP}}
{\mathrm{TP}+\mathrm{FN}}.
\end{equation}

The same cell-scale classification procedure was applied to HydroGCN and SW2D-DDP, allowing their predicted inundation extents to be compared against the same satellite-derived flood extent.

\subsection{Implementation and Reproducibility}
\label{sec:implementation_reproducibility}

All graph-based models and experimental procedures were implemented in Python 3.11.7~\citep{pythonDownloadx2014}. HydroGCN and T-GCN were developed using PyTorch 2.1.2~\citep{PyTorchDocumentation21} and PyTorch Geometric 2.7.0~\citep{pytorchgeometricDocumentationx2014}. Model training was performed on the Jean Zay supercomputer, whose GPU compute nodes are equipped with 2AMD EPYC CPUs, 8NVIDIA A100 GPUs with 40GB of memory each, and 1.5TB of RAM~\citep{JeanZay2025}. Numerical processing and data analysis were performed using NumPy~\citep{Van_der_Walt2011-hy} and Pandas~\citep{mckinney-proc-scipy-2010}. Matplotlib~\citep{4160265} and Seaborn~\citep{Waskom2021} were used for graphical analysis, while spatial data processing and mapping were performed using QGIS~\citep{qgis_software_2024}.

The computational performance comparison was conducted using the hardware environments employed in practice for the two modelling approaches. The SW2D-DDP simulation over the complete 2019--2023 period required approximately 4h on a MacBook Air equipped with an Apple M1 processor, whereas inference with the trained HydroGCN model required approximately 3min26s. These timings correspond to a speed-up of approximately $70\times$. Because SW2D-DDP and HydroGCN were executed on different hardware architectures, this value should be interpreted as an application-level computational comparison rather than as a hardware-controlled benchmark. HydroGCN training required approximately 20~min per $T=1$ model realization on the Jean Zay supercomputer and represents a one-time computational cost preceding subsequent inference.

To facilitate reproducibility, the experimental protocol was kept consistent across model comparisons. HydroGCN and T-GCN used the same chronological training, validation, and evaluation periods, the same hydraulic forcing data, and the same preprocessing procedure. Comparisons between the two architectures were conducted using matched random seeds, with five independent training runs for each temporal configuration ($T=1,3,6,$ and $9$), as described in Sections~\ref{sec:training_strategy}--\ref{sec:statistical_comparison}.

The input and output data used for training, validation, and testing, together with the graph connectivity and model implementation, can legally be redistributed and are publicly available in a Zenodo repository at \url{https://doi.org/10.5281/zenodo.22726553}. Hydrometric observations used for the evaluation at Mythe Bridge (station 2087) are publicly available from the UK Environment Agency at \url{https://environment.data.gov.uk/flood-monitoring/id/stations/2087}. The SW2D-DDP mesh and hydraulic model configuration used for the Lower Severn case study originate from the work of Ayoub et al.~\citep{Ayoub2022} and are not redistributed with this study.

\section{Results and Discussion}\label{sec:result and discussion}
The results are presented by first examining the influence of temporal context and comparing HydroGCN with the recurrent T-GCN baseline, thereby identifying the configuration retained for the subsequent analyses. We then assess the performance of the selected HydroGCN configuration as a surrogate of SW2D-DDP over the 2023 evaluation period and compare its predictions with independent observations. Finally, we analyse temporal and spatial error patterns, the influence of downstream hydraulic conditioning, and the computational performance and limitations of the proposed surrogate modelling approach.

\subsection{Temporal-Context Analysis and Comparison with T-GCN}
\label{sec:temporal_context}

\begin{figure}[H]
\centering
\includegraphics[width=0.75\textwidth]{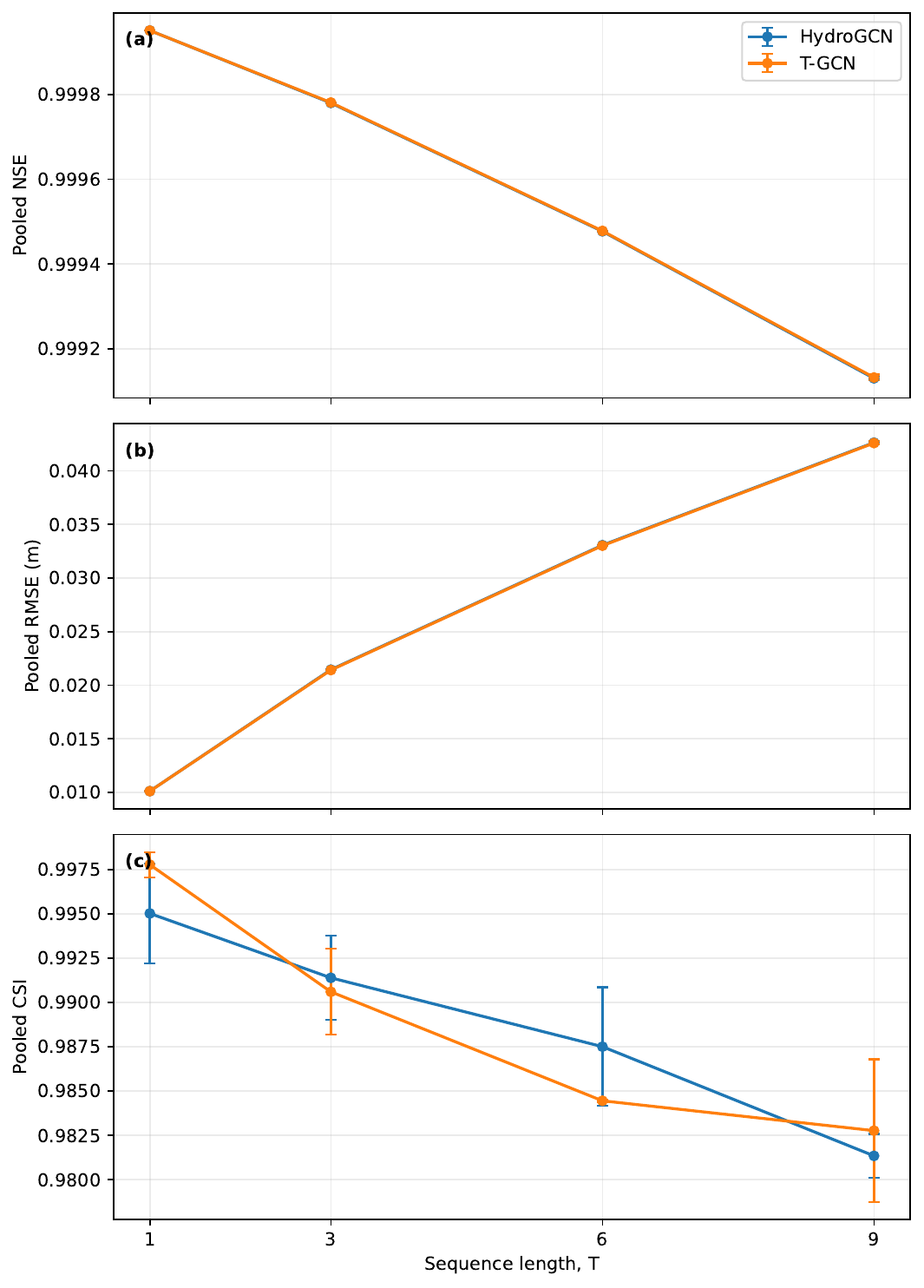}
\caption{Continuous 2023 evaluation-rollout metrics for HydroGCN and T-GCN as the configured temporal training context $T$ varies. Markers indicate five-seed means and error bars one standard deviation. In HydroGCN, $T$ is the number of autoregressive transitions contributing to the training loss; in T-GCN, it is the BPTT sequence length.}
\label{fig:temporal_ablation}
\end{figure}

To assess whether a longer temporal context during training improves surrogate performance, HydroGCN and T-GCN were trained with $T=1$, $3$, $6$, and $9$, using five matched random seeds for each model–$T$ combination. As defined in Section~\ref{sec:temporal_context_experiments}, $T$ has an architecture-specific interpretation: it represents the number of successive autoregressive transitions contributing to the training loss in HydroGCN and the backpropagation-through-time (BPTT) sequence length in T-GCN. The analysis therefore evaluates the influence of increasing temporal context during training rather than different final prediction horizons. The temporal discretisation, dataset partition, forcing, continuous 2023 evaluation period, and random seeds were otherwise matched between the two architectures. CSI was calculated using a 0.10~m water-depth threshold (see \figurename~\ref{fig:temporal_ablation}).

\begin{table}[H]
\centering
\caption{Continuous 2023 evaluation-rollout performance of HydroGCN and T-GCN
for different temporal training contexts. Values are reported as mean
$\pm$ standard deviation across five matched random seeds.}
\label{tab:temporal_ablation}

\resizebox{\columnwidth}{!}{%
\begin{tabular}{llcccc}
\toprule
Model & $T$ & NSE ($\uparrow$) & RMSE (m) ($\downarrow$) &
MAE (m) ($\downarrow$) & CSI ($\uparrow$) \\
\midrule
HydroGCN & 1 & $1.000\pm0.000$ & $0.010\pm0.000$ & $0.002\pm0.000$ & $0.995\pm0.003$ \\
T-GCN   & 1 & $1.000\pm0.000$ & $0.010\pm0.000$ & $0.002\pm0.000$ & $0.998\pm0.001$ \\
HydroGCN & 3 & $1.000\pm0.000$ & $0.021\pm0.000$ & $0.004\pm0.000$ & $0.991\pm0.002$ \\
T-GCN    & 3 & $1.000\pm0.000$ & $0.021\pm0.000$ & $0.004\pm0.000$ & $0.991\pm0.002$ \\
HydroGCN & 6 & $1.000\pm0.000$ & $0.033\pm0.000$ & $0.008\pm0.001$ & $0.988\pm0.003$ \\
T-GCN  & 6 & $1.000\pm0.000$ & $0.033\pm0.000$ & $0.008\pm0.000$ & $0.984\pm0.000$ \\
HydroGCN & 9 & $0.999\pm0.000$ & $0.043\pm0.000$ & $0.011\pm0.000$ & $0.981\pm0.001$ \\
T-GCN    & 9 & $0.999\pm0.000$ & $0.043\pm0.000$ & $0.011\pm0.001$ & $0.983\pm0.004$ \\
\bottomrule
\end{tabular}%
}
\end{table}

\begin{figure}[H]
\centering
\includegraphics[width=0.75\textwidth]{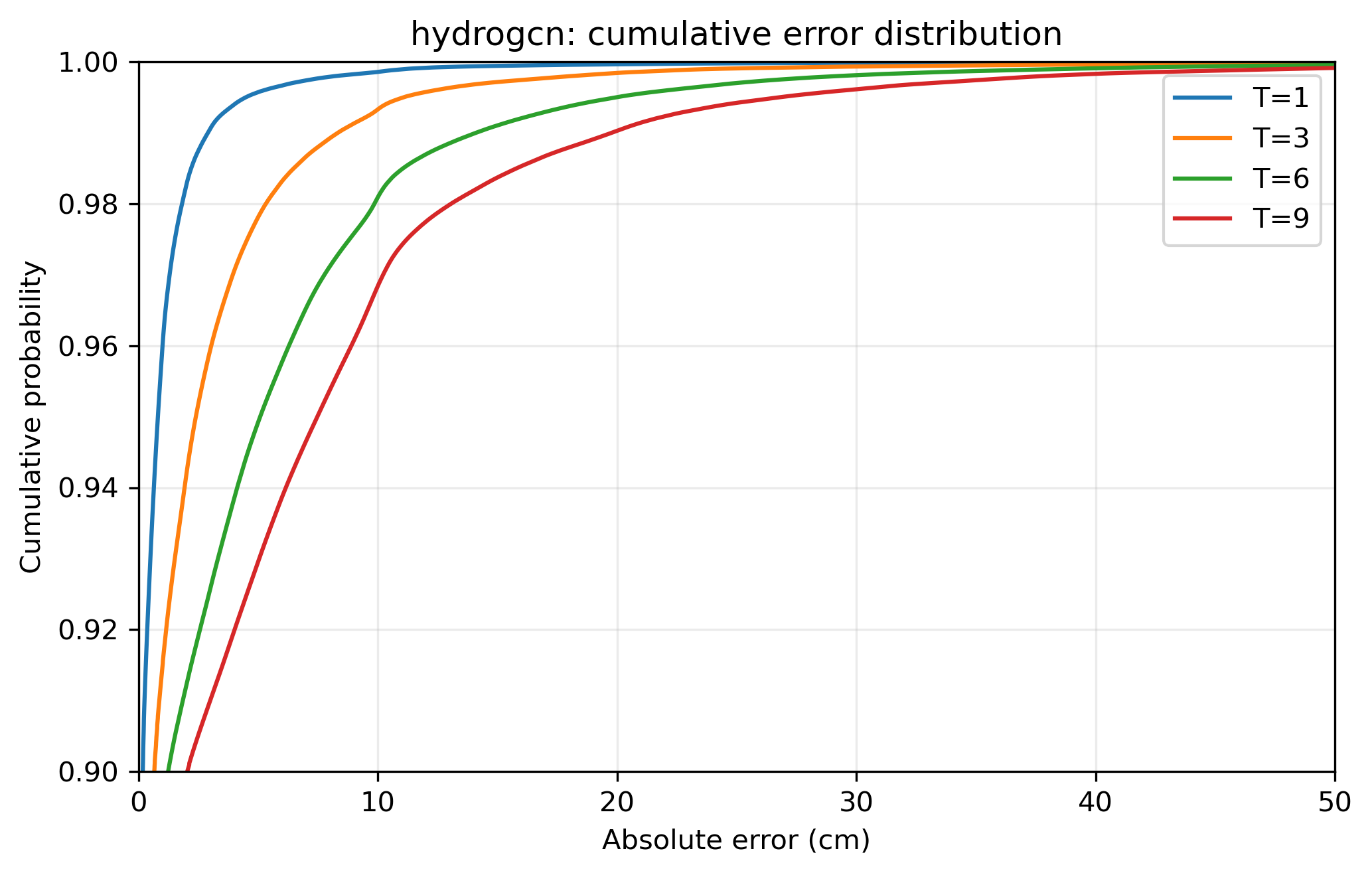}
\caption{Cumulative distributions of absolute HydroGCN water-depth errors over the continuous 2023 evaluation rollout for the $T=1$, $3$, $6$, and $9$ training configurations. Errors are pooled across graph nodes, evaluation times, and the five independently trained model realizations for each configuration. Dry nodes are included.}
\label{fig:temporal_context_error_cdf}
\end{figure}

For both architectures, $T=1$ provided the best overall performance on the continuous 2023 evaluation rollout. HydroGCN achieved a mean NSE of $1.000$, an RMSE of $0.010$~m, an MAE of $0.002$~m, and a CSI of $0.995$, while T-GCN produced very similar values of $1.000$, $0.010$~m, $0.002$~m, and $0.998$, respectively. Increasing the configured temporal context resulted in a progressive reduction in performance for both architectures. For HydroGCN, RMSE increased from $0.010$~m at $T=1$ to $0.021$, $0.033$, and $0.043$~m for $T=3$, $6$, and $9$, respectively. A nearly identical evolution was observed for T-GCN. NSE and CSI decreased correspondingly, while MAE increased.

The cumulative error distributions in Figure~\ref{fig:temporal_context_error_cdf} provide a complementary view of this behaviour for HydroGCN. As $T$ increases from 1 to 9, the distributions progressively shift towards larger absolute errors, consistently with the increase in RMSE and MAE reported in Table~\ref{tab:temporal_ablation}. The $T=1$ configuration exhibits the strongest concentration of errors at low absolute values, consistent with its selection among the investigated HydroGCN temporal-context configurations.

This behaviour reflects the influence of the temporal context used during training rather than an increase in error with final prediction horizon. All configurations were evaluated through the same continuous autoregressive 2023 rollout and therefore propagated the hydraulic state far beyond the value of $T$ used during training. The results instead show that, for the present surrogate-modelling problem, increasing the amount of temporal context explicitly included in the training procedure did not improve the subsequent continuous rollout.

The comparison between HydroGCN and T-GCN further shows that the recurrent formulation provided no systematic predictive advantage. At each value of $T$, the differences between the two architectures were small relative to the overall level of accuracy and did not consistently favour either model across all metrics. For example, T-GCN produced a slightly higher CSI at $T=1$, whereas HydroGCN yielded a slightly higher CSI at $T=6$. At $T=3$, the reported mean metrics were essentially identical, and at $T=9$ the two architectures again produced nearly identical NSE, RMSE, and MAE values. The similarity of these results suggests that, within the investigated configuration, explicitly maintaining the additional recurrent hidden state of T-GCN does not translate into a clear improvement in the reconstruction of the SW2D-DDP trajectory.

To assess whether the observed model-to-model differences were statistically distinguishable across repeated training runs, paired two-sided Wilcoxon signed-rank tests were applied separately for each value of $T$ using the five matched random seeds. The resulting $p$-values are reported in Table~\ref{tab:wilcoxon}.

\begin{table}[H]
\centering
\caption{Two-sided paired Wilcoxon signed-rank tests comparing HydroGCN and T-GCN across five matched random seeds for each temporal training configuration.}
\label{tab:wilcoxon}
\begin{tabular}{ccccc}
\toprule
$T$ & NSE & RMSE & MAE & CSI \\
\midrule
1 & 0.5000 & 0.3125 & 0.4375 & 0.1250 \\
3 & 0.1250 & 0.1250 & 0.3125 & 0.6250 \\
6 & 0.0625 & 0.0625 & 0.4375 & 0.1875 \\
9 & 0.6250 & 0.6250 & 1.0000 & 0.6250 \\
\bottomrule
\end{tabular}
\end{table}

None of the differences between HydroGCN and T-GCN was statistically significant at $\alpha=0.05$ for any of the investigated metrics or temporal configurations. The lowest $p$-values were obtained for NSE and RMSE at $T=6$ ($p=0.0625$), which remain above the selected significance threshold. Given the limited number of matched runs ($n=5$), these statistical comparisons have limited power and are therefore considered complementary to the descriptive performance metrics. Overall, the repeated experiments provide no evidence of a systematic performance advantage of T-GCN over HydroGCN for the investigated configurations.

These findings also clarify the role of temporal information in HydroGCN. The performance observed for the $T=1$ training configuration does not imply that flood dynamics can be represented independently at successive time steps. HydroGCN remains autoregressive during evaluation: the reconstructed water-depth field at each time step becomes the physical state used to predict the subsequent 30-min transition. Temporal information is therefore propagated through the evolving hydraulic state even when only one transition contributes to each training sequence.

What the experiments show is that, for this particular SW2D-DDP surrogate
task, increasing the explicit temporal training context or maintaining an
additional recurrent hidden state did not improve continuous-rollout accuracy.
HydroGCN with $T=1$ was consequently retained for the subsequent analyses.
Because this configuration was selected based on its performance over 2023,
this year is subsequently referred to as an evaluation period rather than a
strictly held-out test period. Importantly, 2023 data were not used for model
training, learning-rate scheduling, early stopping, or checkpoint selection.

\subsection{HydroGCN Performance against SW2D-DDP and Observations}
\label{sec:overall_performance}

The performance of HydroGCN was assessed at two complementary levels. First, its ability to reproduce the spatially distributed hydraulic response generated by SW2D-DDP was evaluated over the complete 2023 evaluation year. This comparison quantifies the fidelity of HydroGCN as a surrogate of the hydraulic model. Second, HydroGCN and SW2D-DDP were compared with independent observations at Mythe Bridge and with a Sentinel-1-derived flood-extent map. This distinction is particularly important because the distributed target fields used to train and evaluate HydroGCN originate from SW2D-DDP simulations.

\subsubsection{Fidelity to the SW2D-DDP hydraulic model}

For the selected HydroGCN training configuration ($T=1$), the five independently trained models were evaluated through the continuous autoregressive 2023 evaluation rollout described in Section~\ref{sec:training_strategy}. The annual rollout was initialised once from the distributed SW2D-DDP water-depth field. Thereafter, HydroGCN recursively propagated its own reconstructed distributed water-depth predictions, while the SW2D-DDP-derived water depth at Deerhurst node~337 remained prescribed at every time step as downstream conditioning.

Table~\ref{tab:HydroGCN_results} reports the resulting distributed performance against SW2D-DDP. Across the five independently trained models, HydroGCN achieved a mean NSE of $1.000$, an RMSE of $0.010$~m, an MAE of $0.002$~m, a CSI of $0.995$, and a bias of $0.000$~m.

\begin{table}[H]
\centering
\caption{Distributed performance of the selected HydroGCN $T=1$
configuration against SW2D-DDP over the continuous 2023
evaluation rollout. Values are reported as mean $\pm$ standard deviation
across five independently trained models.}
\label{tab:HydroGCN_results}

\begin{tabular}{lc}
\toprule
Metric & HydroGCN ($T=1$) \\
\midrule
NSE &
$1.000 \pm 0.000$ \\
RMSE (m) &
$0.010 \pm 0.000$ \\
MAE (m) &
$0.002 \pm 0.000$ \\
CSI &
$0.995 \pm 0.003$ \\
Bias (m) &
$0.000 \pm 0.000$ \\
\bottomrule
\end{tabular}

\end{table}

These results show that HydroGCN reproduces the SW2D-DDP trajectory with very high fidelity over the full 2023 evaluation year. In particular, the approximately 1-cm RMSE and near-unity NSE indicate that the discrepancy between HydroGCN and SW2D-DDP remains small over the continuous autoregressive rollout. The high CSI similarly indicates close agreement between the inundation extents produced by HydroGCN and SW2D-DDP using the 0.10~m hydraulic inundation threshold.

These scores primarily quantify the fidelity of HydroGCN to the SW2D-DDP simulations on the investigated configuration, since HydroGCN was trained to emulate the state transitions generated by this hydraulic model on the same fixed computational graph. The independent observational comparisons presented below complement this simulator-based assessment by evaluating both models against measurements of the actual hydraulic system.

\subsubsection{Evaluation against Mythe Bridge observations}

The spatially distributed SW2D-DDP comparison cannot constitute direct validation against the actual distributed state of the floodplain because continuous spatial observations are unavailable. An additional pointwise assessment was therefore performed using $n=8{,}759$ water-level observations aligned with the continuous 2023 evaluation rollout at Mythe Bridge.

\begin{figure}[H]
\centering
\includegraphics[width=0.95\textwidth]{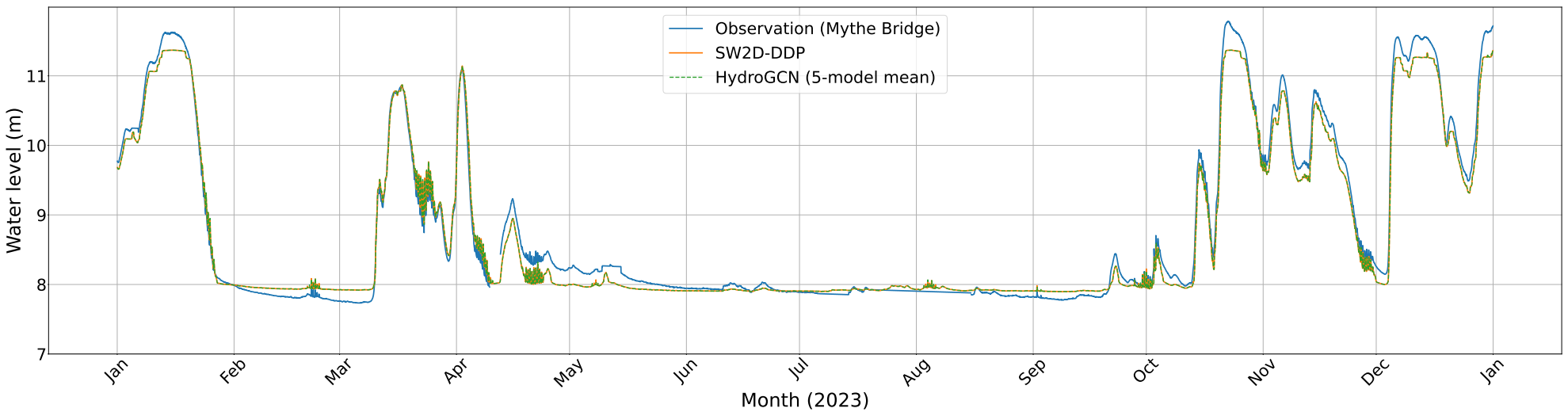}
\caption{Observed and simulated water levels at Mythe Bridge during the continuous 2023 evaluation rollout. SW2D-DDP is compared with gauge observations and with the mean prediction across five independently trained HydroGCN models using the selected $T=1$ training configuration. The displayed vertical range is restricted to water levels above 7~m for readability.}
\label{fig:mythe_observations}
\end{figure}

For HydroGCN, the predictions from the five independently trained $T=1$ models were first averaged at every timestamp according to

\begin{equation}
\overline{h}_{\mathrm{HydroGCN}}(t)
=
\frac{1}{5}
\sum_{s=1}^{5}
\widehat{h}_{s}(t),
\end{equation}

after which NSE, RMSE, MAE, and bias were calculated between the resulting mean HydroGCN time series and the aligned observations. The HydroGCN values reported in Table~\ref{tab:mythe_observations} are therefore metrics calculated from the ensemble-mean time series rather than arithmetic means of five independently calculated station metrics (see \figurename~\ref{fig:mythe_observations}).

\begin{table}[H]
\centering
\caption{Comparison of SW2D-DDP and the mean HydroGCN prediction across
five independently trained models against $n=8{,}759$ aligned Mythe Bridge
water-level observations during the continuous 2023 evaluation rollout.}
\label{tab:mythe_observations}

\begin{tabular}{lcc}
\toprule
Metric & SW2D-DDP & HydroGCN (5-model mean) \\
\midrule
NSE      & 0.755 & 0.755 \\
RMSE (m) & 0.723 & 0.723 \\
MAE (m)  & 0.184 & 0.185 \\
Bias (m) & 0.009 & 0.008 \\
\bottomrule
\end{tabular}
\end{table}

SW2D-DDP achieves an NSE of 0.755, an RMSE of 0.723m, and an MAE of 0.184m against the Mythe Bridge observations. The mean HydroGCN prediction yields almost identical values, with an NSE of 0.755, an RMSE of 0.723m, and an MAE of 0.185m. Bias is also similar, with values of 0.009m for SW2D-DDP and 0.008m for HydroGCN. This close correspondence indicates that replacing SW2D-DDP with its HydroGCN surrogate introduces only a small additional discrepancy relative to the observations at Mythe Bridge.

The contrast between the near-unity HydroGCN–SW2D-DDP NSE and the lower NSE obtained against gauge observations is also informative. The former demonstrates the high fidelity of HydroGCN to the distributed hydraulic simulations, while the latter reflects the agreement of the modelling framework with observed water levels. Importantly, HydroGCN closely reproduces the behaviour of SW2D-DDP while retaining almost the same level of agreement with the independent Mythe Bridge observations.

\subsubsection{Evaluation against Sentinel-1 flood extent}

A complementary spatial evaluation was performed using a Water Body Mask
derived from a Sentinel-1 GRD acquisition on 14January2023 at 06:23:23.
The closest model state corresponds to 06:30:00, giving a temporal offset of
6min37s. For HydroGCN, the five $T=1$ predicted water-depth fields were
first averaged cell by cell at this time. For both HydroGCN and SW2D-DDP,
hydraulic cells with a water depth greater than or equal to 0.10m were
classified as inundated.

To make the remotely sensed observation compatible with the irregular
hydraulic discretisation, the proportion of Sentinel-1 pixels classified as
water was calculated within each hydraulic cell. For the reference comparison,
a cell was considered inundated when at least 5
as water in the Sentinel-1 mask. Under this definition, 447 hydraulic cells
were classified as inundated from Sentinel-1. Both HydroGCN and SW2D-DDP
yielded identical binary inundation classifications for this acquisition, with
a CSI of 0.651, a precision of 0.660, and a recall of 0.980.

\begin{figure}[H]
\centering

\begin{minipage}[t]{0.48\textwidth}
    \centering
    \includegraphics[width=\textwidth]{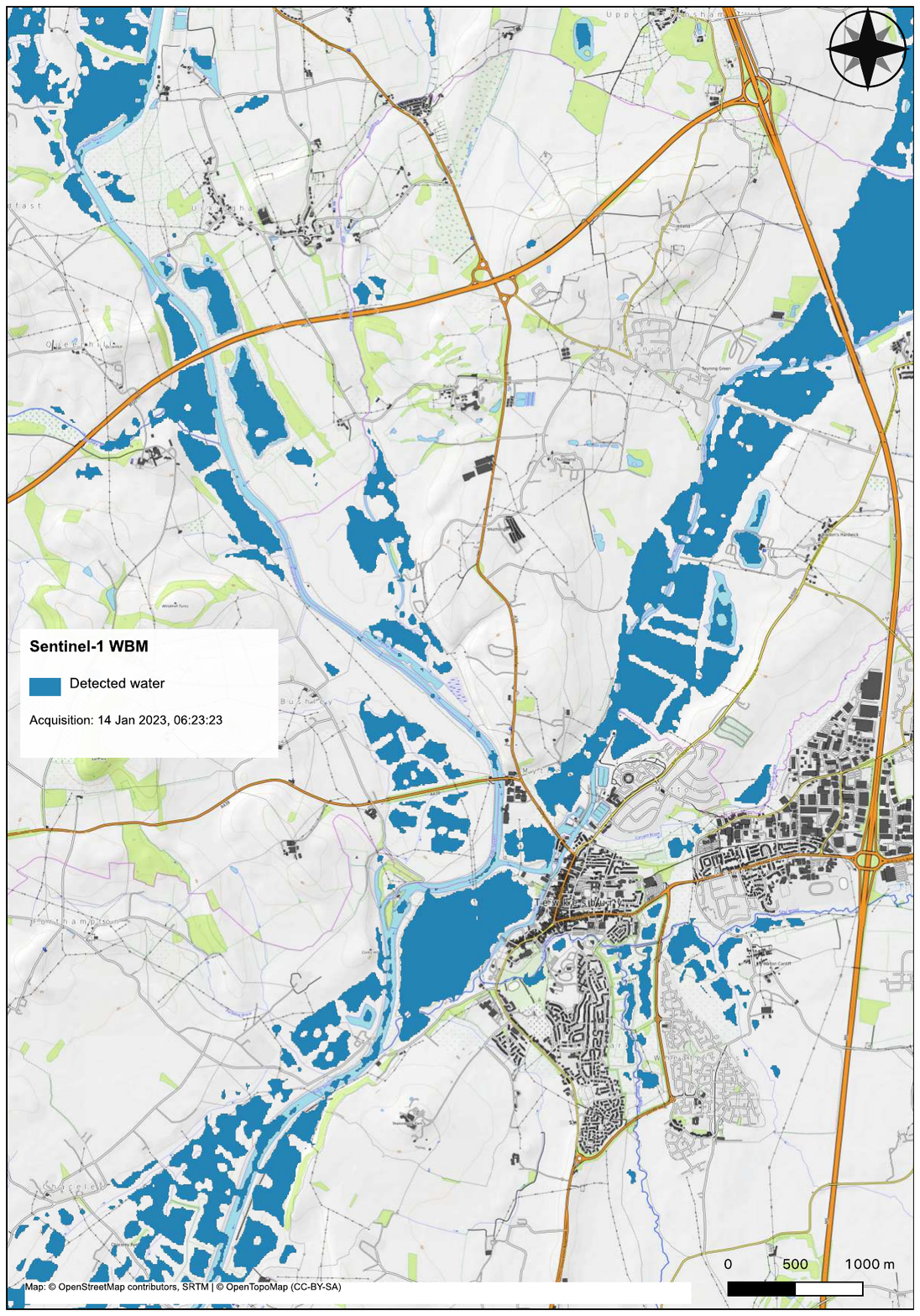}
    
    \small (a) Sentinel-1 Water Body Mask.
\end{minipage}
\hfill
\begin{minipage}[t]{0.48\textwidth}
    \centering
    \includegraphics[width=\textwidth]{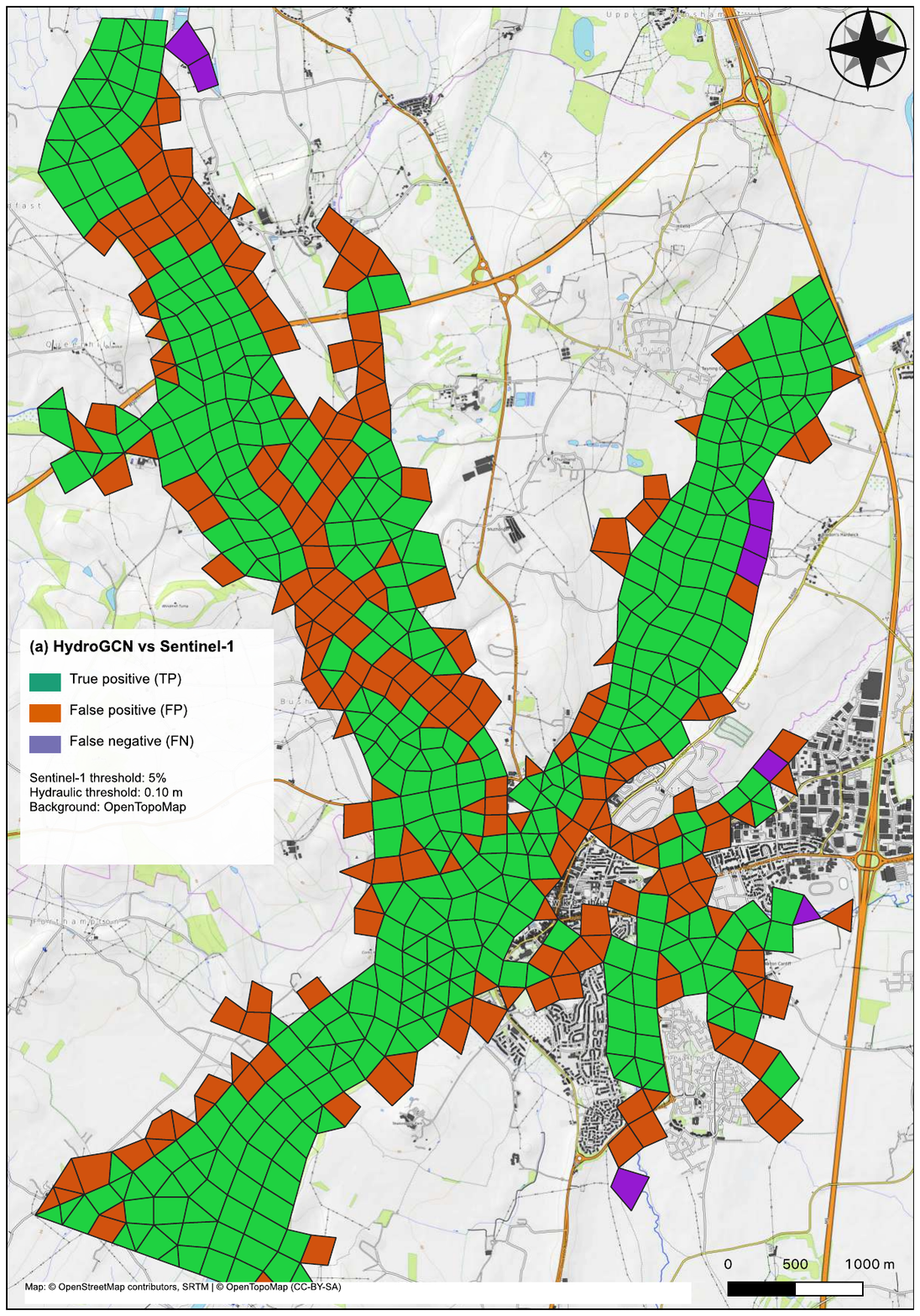}
    
    \small (b) Cell-scale comparison of the simulated and
    Sentinel-1-derived inundation extents.
\end{minipage}
\caption{Spatial comparison of the Sentinel-1-derived and simulated flood
extents on 14~January~2023. (a) Water Body Mask derived from the
Sentinel-1 acquisition at 06:23:23. (b) Cell-scale comparison with the
simulated inundation extent at 06:30:00, using a minimum Sentinel-1 water
coverage of 5\% per hydraulic cell and a simulated water-depth threshold
of 0.10~m. True positives (TP), false positives (FP), and false negatives
(FN) are defined using the Sentinel-1-derived classification as the
reference. HydroGCN and SW2D-DDP produced identical binary inundation
classifications for this acquisition.}
\label{fig:sentinel_comparison}

\end{figure}

Figure~\ref{fig:sentinel_comparison} provides a spatial representation of
this comparison. The Sentinel-1 Water Body Mask shows the remotely sensed
water classification at its native raster resolution
(Figure~\ref{fig:sentinel_comparison}a), while the cell-scale comparison
(Figure~\ref{fig:sentinel_comparison}b) distinguishes true positives, false
positives, and false negatives after aggregation to the hydraulic mesh. Most
of the Sentinel-1-inundated hydraulic cells are also classified as inundated
by the models, consistent with the high recall. The disagreements are
predominantly false positives, which are mainly distributed along the margins
of the simulated inundation extent, whereas relatively few false negatives
are observed.

Because the comparison depends on the areal threshold used to convert the
  raster water mask to cell-scale inundation, sensitivity was evaluated for
thresholds ranging from 1
(Table~\ref{tab:sentinel_threshold_sensitivity}). HydroGCN and SW2D-DDP
produced identical CSI, precision, and recall values at every investigated
Sentinel-1 threshold. The highest CSI, 0.718, was obtained at the 1%
threshold, whereas the CSI decreased progressively to 0.307 at the 50%
threshold. Recall remained at or above 0.966 for all investigated thresholds.
The 5
while the full sensitivity analysis is retained to quantify the influence of
this spatial aggregation choice.

\begin{table}[H]
\centering
\caption{Sensitivity of the HydroGCN and SW2D-DDP comparisons with the
Sentinel-1-derived flood extent to the minimum proportion of Sentinel-1 water
pixels required to classify a hydraulic cell as inundated.}
\label{tab:sentinel_threshold_sensitivity}

\begin{tabular}{ccccc}
\toprule
\textbf{Threshold} &
\textbf{Water cells} &
\textbf{Metric} &
\textbf{HydroGCN} &
\textbf{SW2D-DDP} \\
\midrule

1\%  & 506 & CSI       & 0.718 & 0.718 \\
&     & Precision & 0.736 & 0.736 \\
&     & Recall    & 0.966 & 0.966 \\
\addlinespace

5\%  & 447 & CSI       & 0.651 & 0.651 \\
&     & Precision & 0.660 & 0.660 \\
&     & Recall    & 0.980 & 0.980 \\
\addlinespace

10\% & 403 & CSI       & 0.588 & 0.588 \\
&     & Precision & 0.595 & 0.595 \\
&     & Recall    & 0.980 & 0.980 \\
\addlinespace

20\% & 334 & CSI       & 0.494 & 0.494 \\
&     & Precision & 0.497 & 0.497 \\
&     & Recall    & 0.988 & 0.988 \\
\addlinespace

30\% & 285 & CSI       & 0.427 & 0.427 \\
&     & Precision & 0.428 & 0.428 \\
&     & Recall    & 0.996 & 0.996 \\
\addlinespace

40\% & 239 & CSI       & 0.358 & 0.358 \\
&     & Precision & 0.358 & 0.358 \\
&     & Recall    & 0.996 & 0.996 \\
\addlinespace

50\% & 204 & CSI       & 0.307 & 0.307 \\
&     & Precision & 0.307 & 0.307 \\
&     & Recall    & 1.000 & 1.000 \\

\bottomrule
\end{tabular}
\end{table}

At the 5\% reference threshold, the recall of 0.980 indicates that both
models identify nearly all hydraulic cells classified as inundated from the
Sentinel-1-derived mask. The lower precision of 0.660 results from a larger
number of cells classified as inundated by the hydraulic models but not by
the remotely sensed reference. As illustrated in
Figure~\ref{fig:sentinel_comparison}, these false positives occur primarily
along the margins of the simulated inundation extent, while false negatives
are comparatively sparse. The Sentinel-1 Water Body Mask itself exhibits a
spatially fragmented water classification, including numerous water detections
outside the hydraulic model domain. Consequently, the level of agreement also reflects both the spatial structure of the remotely sensed product and the aggregation procedure used to translate raster water detections to the irregular hydraulic mesh.

The identical classification obtained for HydroGCN and SW2D-DDP is
particularly relevant to the assessment of surrogate fidelity. For this
acquisition and the 0.10~m hydraulic inundation threshold, replacing
SW2D-DDP with HydroGCN does not alter the resulting binary inundation map.
The disagreement with the Sentinel-1-derived extent therefore does not arise
from differences introduced by the HydroGCN surrogate under this binary
classification. The sensitivity analysis nevertheless shows that the absolute
level of agreement with Sentinel-1 depends on the areal threshold used to
translate remotely sensed water coverage to hydraulic-cell inundation, with
CSI varying from 0.718 to 0.307 over the investigated 1–50\% range.

Taken together, these evaluations address complementary aspects of model
performance. The continuous distributed comparison against SW2D-DDP
demonstrates that HydroGCN is a high-fidelity surrogate of the hydraulic model
for the investigated Lower Severn configuration. The Mythe Bridge comparison
shows that this approximation introduces little additional discrepancy
relative to the observational performance of SW2D-DDP at an independent
gauging location. The Sentinel-1 analysis provides a complementary spatial
assessment and shows that HydroGCN preserves the SW2D-DDP inundation
classification for the investigated satellite acquisition. These results
support the use of HydroGCN as a surrogate of SW2D-DDP while maintaining
a clear distinction between fidelity to the hydraulic simulator and agreement
with independent observations.

\subsection{Temporal, Spatial, and Spatio-Temporal Performance}
\label{sec:spatiotemporal_performance}

Having established the overall performance of the selected HydroGCN $T=1$ configuration, we further examined how the discrepancies between HydroGCN and SW2D-DDP are distributed in time and space over the continuous 2023 evaluation rollout. This analysis complements the global metrics reported in Section~\ref{sec:overall_performance} by examining whether the low overall errors are uniformly distributed or whether larger discrepancies occur locally under particular hydraulic conditions.

For the temporal and spatial visualisations presented in this section, the reconstructed water-depth predictions from the five independently trained HydroGCN models were averaged at each graph node and time step before comparison with SW2D-DDP.

The resulting mean HydroGCN field is used in the node-scale trajectories and spatial error maps below. In contrast, the pooled error-distribution analysis retains the errors from all five individual model realizations in order to characterise their combined variability.

\subsubsection{Temporal behaviour at selected floodplain nodes}

\begin{figure}[H]
\centering
\includegraphics[width=\textwidth]{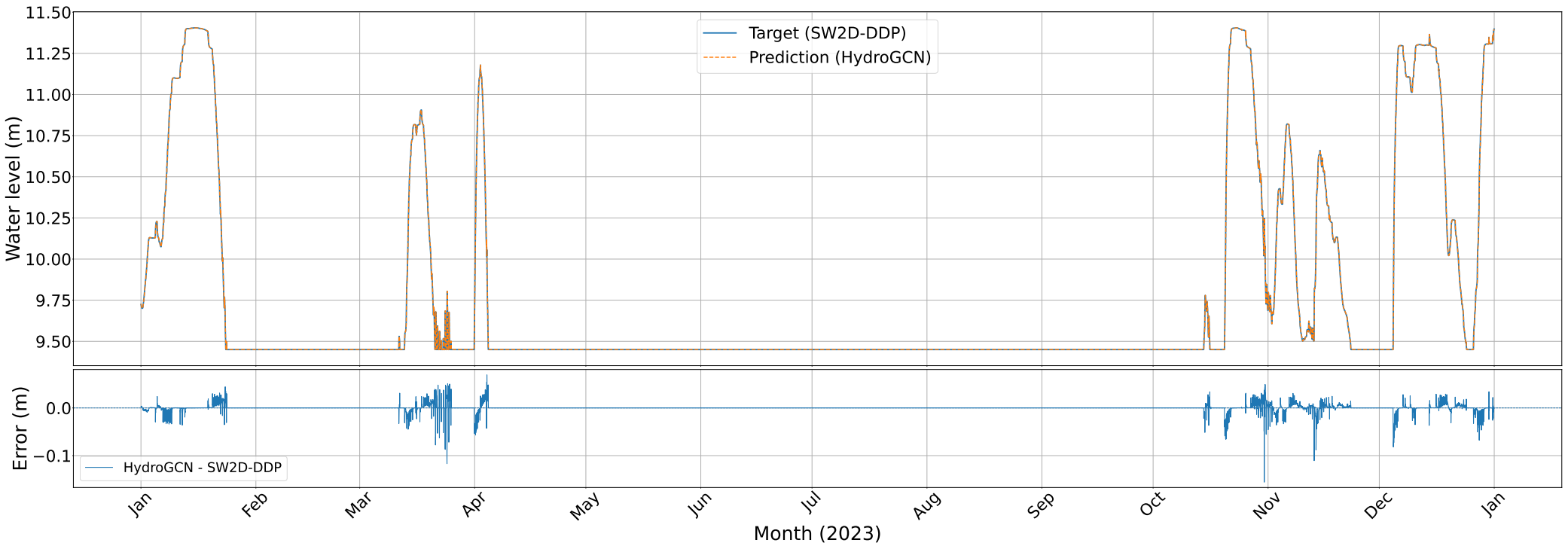}
\caption{Comparison of SW2D-DDP water level and the water level reconstructed
from the mean HydroGCN water-depth prediction across five independently
trained $T=1$ models at floodplain node 579 during the continuous 2023
evaluation rollout. Water levels were obtained by adding the local bed
elevation to the corresponding water depths and are reported at 30-min
intervals.}
\label{fig:severn_pred_tar_node=579}
\end{figure}

\begin{figure}[H]
\centering
\includegraphics[width=\textwidth]{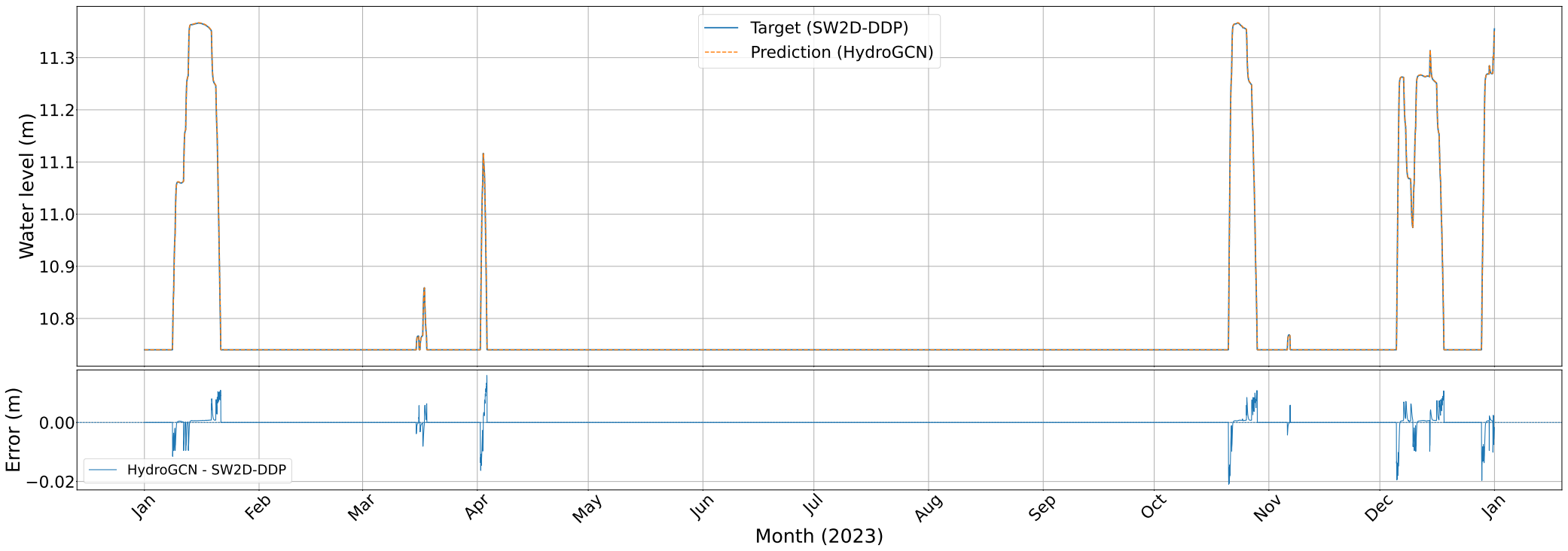}
\caption{Comparison of SW2D-DDP water level and the water level reconstructed
from the mean HydroGCN water-depth prediction across five independently
trained $T=1$ models at floodplain node 789 during the continuous 2023
evaluation rollout. Water levels were obtained by adding the local bed
elevation to the corresponding water depths and are reported at 30-min
intervals.}
\label{fig:severn_pred_tar_node=789}
\end{figure}

The temporal evolution of HydroGCN predictions was first examined at selected locations within the floodplain. Figures~\ref{fig:severn_pred_tar_node=579} and~\ref{fig:severn_pred_tar_node=789} compare the water levels obtained by adding the local bed elevation to the mean reconstructed HydroGCN water-depth predictions across the five independently trained models with the corresponding SW2D-DDP water levels at nodes 579 and 789, respectively. Their locations within the computational domain are shown in Figure~\ref{fig:severn_mesh}.

At both locations, the mean HydroGCN prediction closely follows the
temporal evolution simulated by SW2D-DDP, including transitions between
low-water and inundated conditions and the timing of the main hydraulic
variations. Local discrepancies are nevertheless visible during some periods,
with their magnitude varying between the two locations. These examples
illustrate that the low global errors reported above are also reflected in the
temporal trajectories at individual floodplain locations, while highlighting
some spatial variability in the prediction error.

\subsubsection{Distribution and spatial variability of errors}

To characterise the spatial and temporal variability of the prediction errors beyond the global RMSE and MAE, the absolute water-depth errors were pooled across graph nodes, evaluation times, and the five independently trained HydroGCN realizations evaluated on the same continuous 2023 hydraulic trajectory. This produced $n=91{,}279{,}200$ node–time–realization error values. Because the same hydraulic situations are represented repeatedly across model realizations and neighbouring nodes and times are not statistically independent, these values provide a descriptive distribution of model errors rather than $91{,}279{,}200$ independent physical observations.

The complete pooled population includes locations and times with SW2D-DDP water depths below 0.10m. To determine the influence of these low-water conditions on the frequency of large errors, the exceedance analysis was repeated considering only inundated conditions, defined here as locations and times for which the SW2D-DDP water depth was greater than or equal to 0.10m. The resulting exceedance frequencies are reported in Table~\ref{tab:error_exceedance}.

\begin{table}[H]
\centering
\caption{Frequency of absolute water-depth errors exceeding selected thresholds over the continuous 2023 evaluation rollout. Results are reported over all node–time–realization combinations and over inundated conditions only ($h_{\mathrm{SW2D-DDP}} \geq 0.10$~m).}
\label{tab:error_exceedance}
\begin{tabular}{lccc}
\toprule
Evaluation population & $>10$~cm (\%) & $>20$~cm (\%) & $>50$~cm (\%) \\
\midrule
All conditions       & 0.143 & 0.035 & 0.005 \\
Inundated conditions & 0.494 & 0.121 & 0.017 \\
\bottomrule
\end{tabular}
\end{table}

Large discrepancies constitute a small fraction of the HydroGCN predictions. When all node–time–realization combinations are considered, 0.143\% of the absolute errors exceed 10cm, 0.035\% exceed 20cm, and 0.005\% exceed 50cm. Restricting the analysis to inundated conditions increases these frequencies to 0.494\%, 0.121\%, and 0.017\%, respectively. Conditions with SW2D-DDP water depths below 0.10m therefore contribute to the lower exceedance frequencies obtained over the complete dataset. Nevertheless, large errors remain uncommon when the analysis is restricted to inundated conditions, with fewer than 0.5\% of the pooled errors exceeding 10cm and approximately 0.12\% exceeding 20cm. For comparison with the other temporal-context configurations, the corresponding cumulative error distributions are presented in Figure~\ref{fig:temporal_context_error_cdf}.

\begin{figure}[H]
\centering
\includegraphics[width=\textwidth, height=0.87\textheight, keepaspectratio]{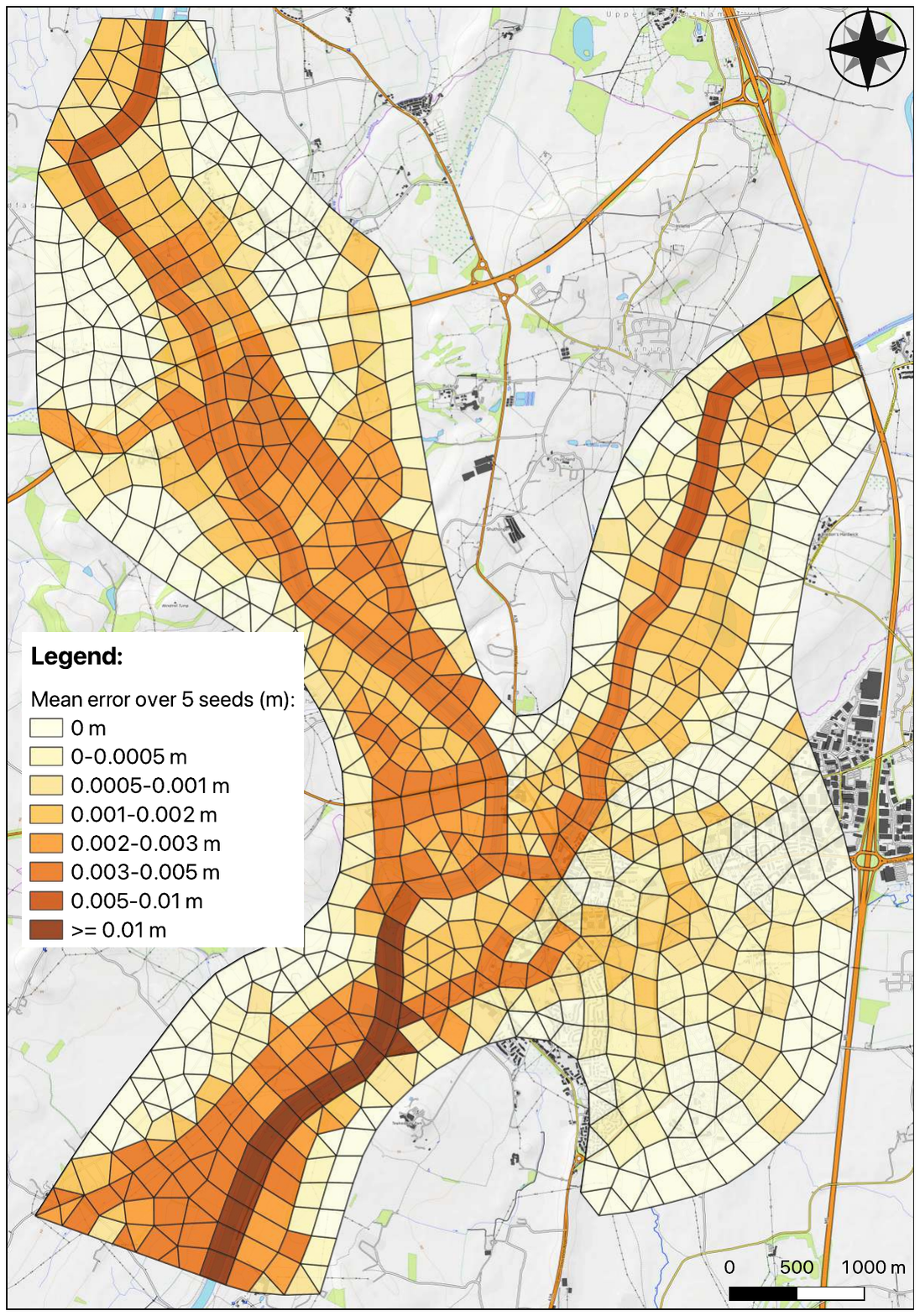}
\caption{Spatial distribution of the time-averaged absolute water-depth error between SW2D-DDP and the mean prediction across five independently trained HydroGCN $T=1$ models over the continuous 2023 evaluation rollout. The five HydroGCN predictions were first averaged at each graph node and time step before calculating the absolute error relative to SW2D-DDP.}
\label{fig:severn_heatmap_abs_error}
\end{figure}

The spatial distribution of the time-averaged absolute error is shown in Figure~\ref{fig:severn_heatmap_abs_error}. For each graph node and time step, the reconstructed water-depth predictions from the five independently trained HydroGCN models were first averaged, and the absolute difference between this mean prediction and the corresponding SW2D-DDP value was then calculated. These absolute errors were subsequently averaged over the complete 2023 evaluation rollout. Most of the computational domain exhibits small mean discrepancies between HydroGCN and SW2D-DDP, while the largest time-averaged errors are concentrated in specific parts of the domain. The map therefore complements the pooled error statistics by showing that the prediction errors are spatially heterogeneous rather than uniformly distributed throughout the graph.

The pooled statistics and the spatial mean-error map address complementary aspects of the prediction errors. The pooled analysis retains all five model realizations and quantifies the frequency of errors over the complete 2023 evaluation trajectory, whereas the spatial map represents the performance of the mean HydroGCN prediction and identifies where the time-averaged discrepancies are concentrated. Together, these analyses show that large local discrepancies are infrequent, including under inundated conditions, but that the prediction errors are spatially non-uniform. They do not, however, establish the hydraulic mechanisms responsible for these local differences or determine how individual errors evolve or propagate spatially through time.

\subsubsection{Spatio-temporal behaviour under contrasting hydraulic conditions}

\begin{figure}[H]
\centering
\includegraphics[width=\textwidth]{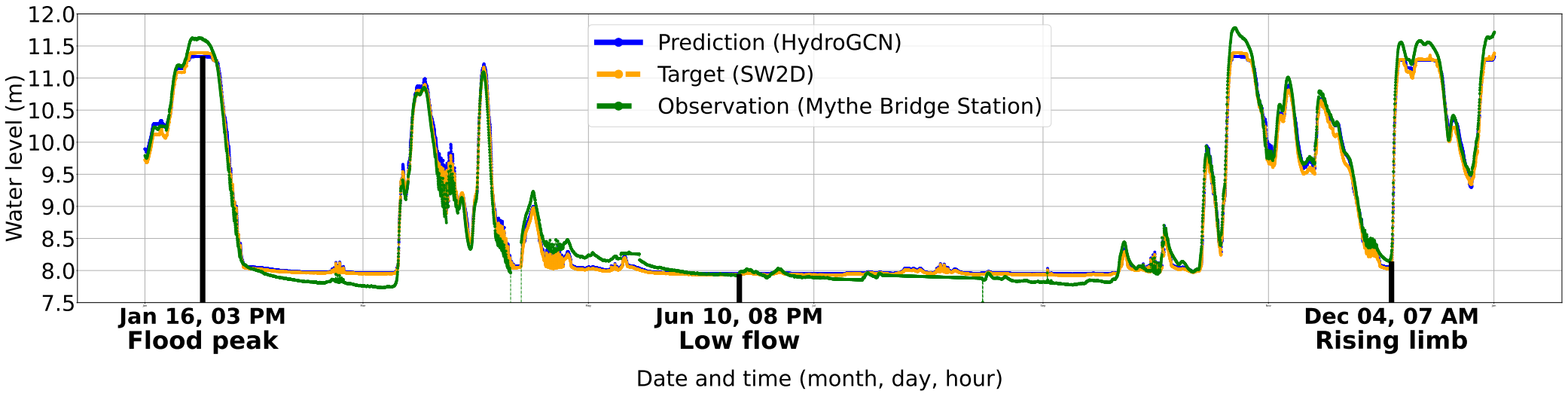}
\caption{SW2D-DDP, mean HydroGCN prediction across five independently trained $T=1$ models, and observed water levels at Mythe Bridge during the 2023 evaluation period, with the selected low-flow (10 June 2023, 20:00), rising-flow (4 December 2023, 07:00), and flood-peak (16 January 2023, 15:00) states used for the spatial error analysis indicated on the hydrograph.}
\label{fig:severn_pred_tar_obs_mythbridge_customticks}
\end{figure}

\begin{figure}[H]
\centering
\includegraphics[width=\textwidth, height=0.87\textheight, keepaspectratio]{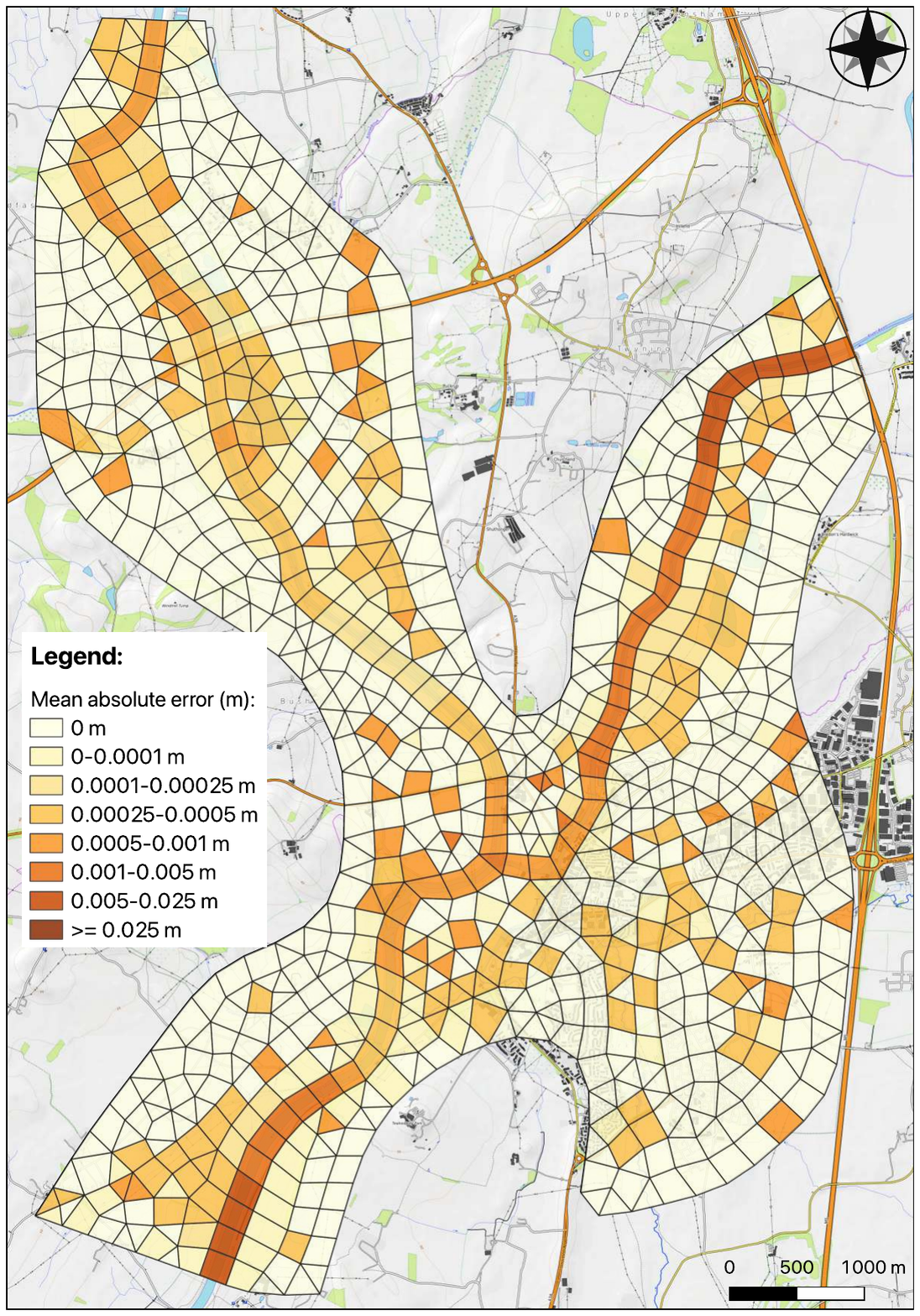}
\caption{Spatial distribution of the absolute water-depth error between SW2D-DDP and the mean prediction across five independently trained HydroGCN $T=1$ models under the selected low-flow condition on 10 June 2023 at 20:00.}
\label{fig:severn_heatmap_dt=7720}
\end{figure}

\begin{figure}[H]
\centering
\includegraphics[width=\textwidth, height=0.87\textheight, keepaspectratio]{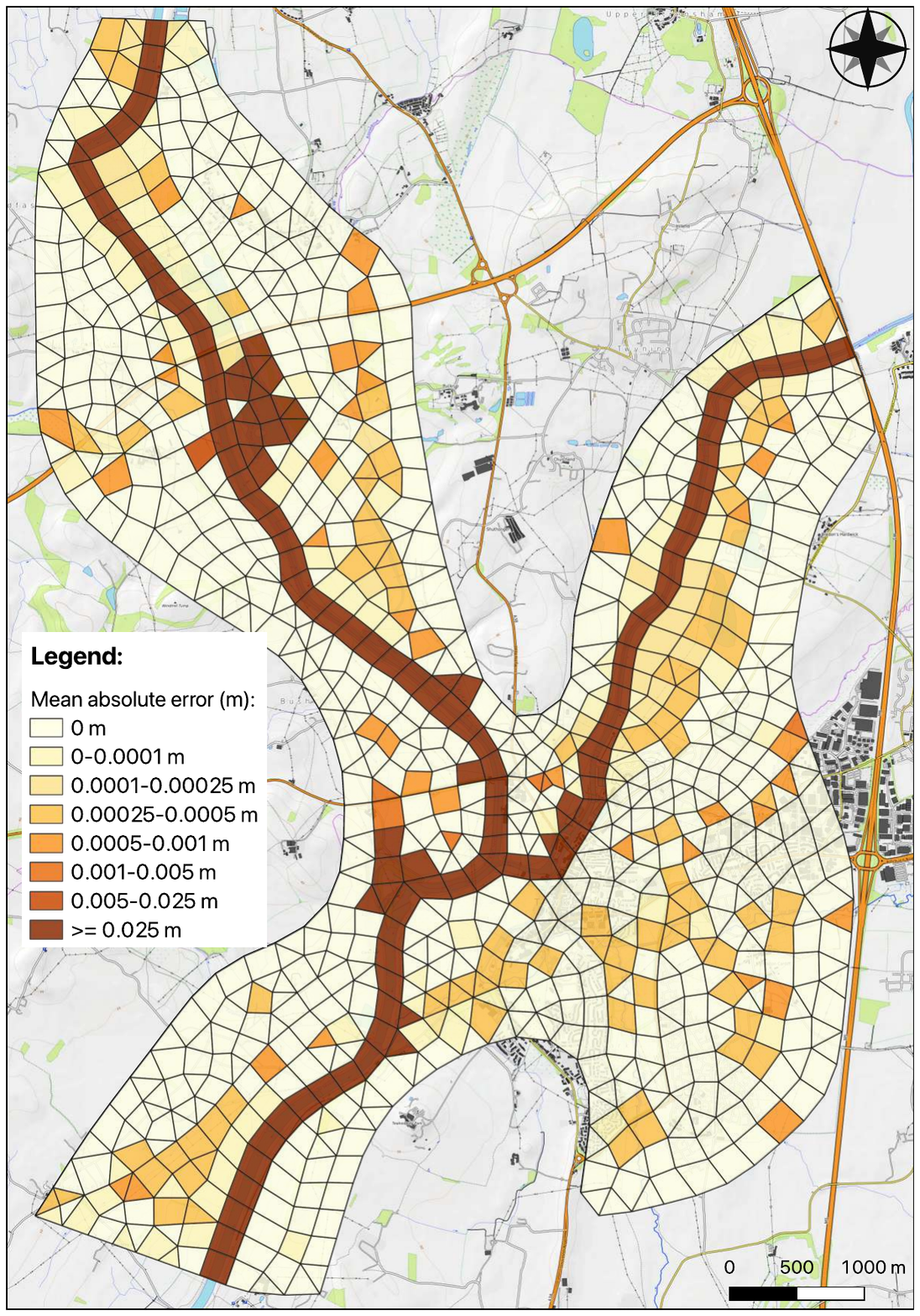}
\caption{Spatial distribution of the absolute water-depth error between SW2D-DDP and the mean prediction across five independently trained HydroGCN $T=1$ models during the selected rising-flow condition on 4 December 2023 at 07:00.}
\label{fig:severn_heatmap_dt=16190}
\end{figure}

\begin{figure}[H]
\centering
\includegraphics[width=\textwidth, height=0.87\textheight, keepaspectratio]{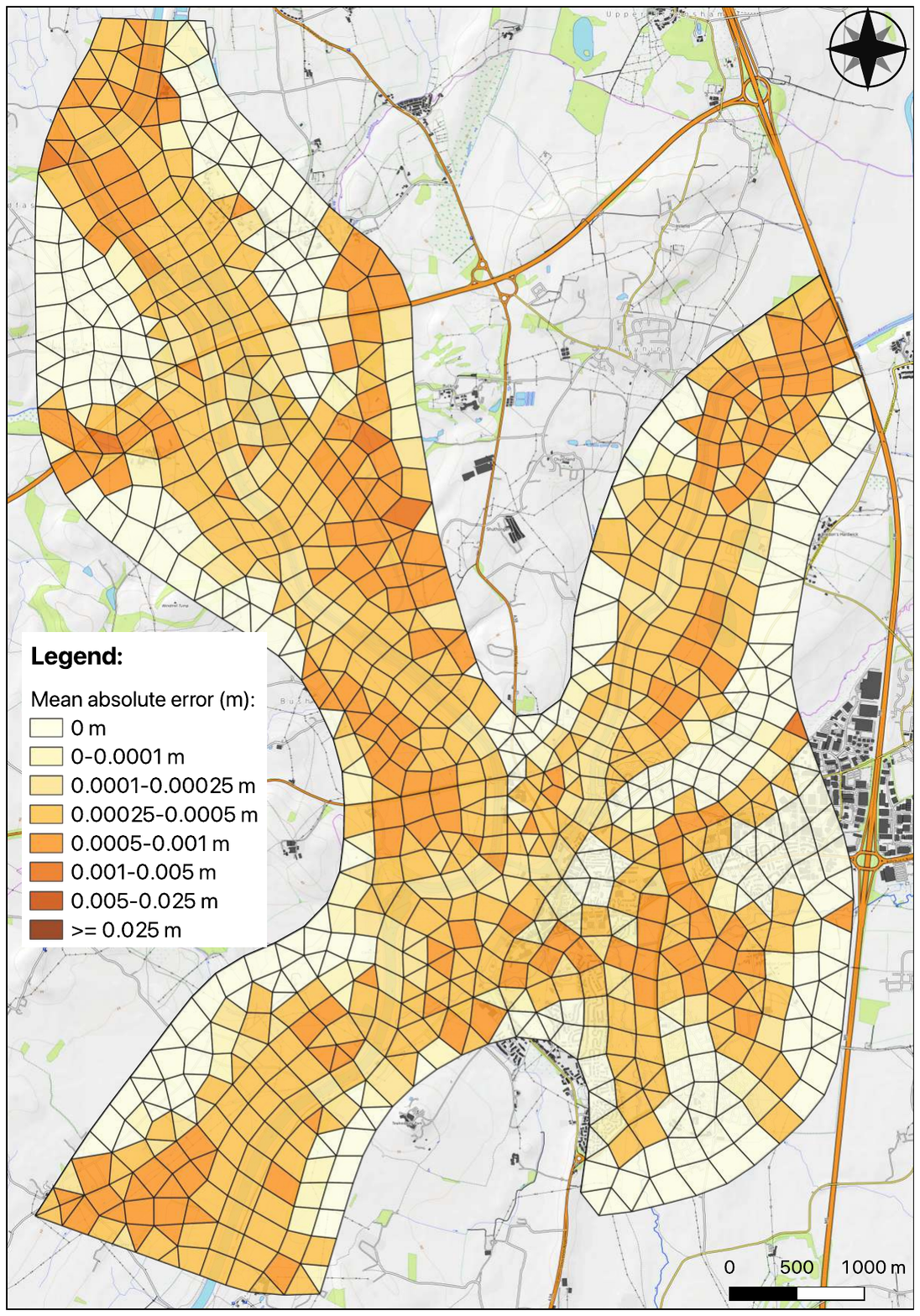}
\caption{Spatial distribution of the absolute water-depth error between SW2D-DDP and the mean prediction across five independently trained HydroGCN $T=1$ models during the selected flood-peak condition on 16 January 2023 at 15:00.}
\label{fig:severn_heatmap_dt=750}
\end{figure}

To further examine how the spatial error structure varies through time, three illustrative states of the 2023 evaluation period were selected: a low-flow condition on 10 June 2023 at 20:00, a rising-flow condition on 4 December 2023 at 07:00, and a flood-peak condition on 16 January 2023 at 15:00. Their positions within the annual hydrograph are indicated in Figure~\ref{fig:severn_pred_tar_obs_mythbridge_customticks}. The corresponding spatial distributions of absolute water-depth error are shown in Figures~\ref{fig:severn_heatmap_dt=7720}–\ref{fig:severn_heatmap_dt=750}. For each snapshot, the five HydroGCN water-depth predictions were first averaged at each graph node before calculating the absolute difference relative to SW2D-DDP.

The spatial error statistics for these three states are reported in Table~\ref{tab:snapshot_errors}. These values were calculated from the mean HydroGCN prediction across the five independently trained models, consistently with the spatial maps shown above.

\begin{table}[H]
\centering
\caption{Spatial error statistics for the three illustrative hydraulic states. The five HydroGCN predictions were first averaged at each graph node, and the reported statistics were then calculated relative to SW2D-DDP.}
\label{tab:snapshot_errors}
\begin{tabular}{lcccc}
\toprule
Hydraulic state & RMSE (m) & MAE (m) & Max. error (m) &
Cells $>2$~cm (\%) \\
\midrule
Low flow    & 0.001 & 0.000 & 0.008 & 0.000 \\
Rising flow & 0.013 & 0.004 & 0.053 & 11.612 \\
Flood peak  & 0.000 & 0.000 & 0.002 & 0.000 \\
\bottomrule
\end{tabular}
\end{table}

The three snapshots reveal clear differences in error magnitude among the selected hydraulic states, with the largest discrepancies occurring during the selected rising-flow state. The spatial RMSE reaches 0.013m, the MAE 0.004m, and the maximum absolute error 0.053m under this condition. In addition, 11.612\% of the graph cells exhibit an absolute error greater than 2cm at this time. In comparison, the selected low-flow state yields an RMSE of 0.001m and a maximum absolute error of 0.008m, while the selected flood-peak state exhibits an RMSE of 0.000m and a maximum absolute error of only 0.002m. No cells exceed the 2~cm threshold in either of these two states.

The comparison therefore does not indicate a simple increase in HydroGCN error with water-depth magnitude or with the occurrence of a flood peak. Among the three illustrative states, the selected rising-flow state exhibits substantially larger errors than either the selected low-flow or flood-peak state. For these three examples, error magnitude is therefore not simply related to the magnitude of the simulated water depth.

The spatial maps further show that the magnitude of the discrepancies is not uniformly distributed throughout the computational domain, particularly during the selected rising-flow state. This spatial contrast is consistent with the heterogeneity observed in the time-averaged error map. The present analysis does not isolate the physical mechanisms responsible for these local differences. In particular, attributing them to specific processes such as overtopping, backwater effects, or channel–floodplain exchanges would require additional hydraulic diagnostics beyond the scope of the present surrogate evaluation. Likewise, the three snapshots do not provide sufficient evidence to determine whether individual local errors propagate or remain spatially confined through time.

Overall, the temporal trajectories, pooled error distribution, and spatial analyses provide a consistent picture of HydroGCN performance. Large errors are uncommon over the complete 2023 evaluation trajectory and remain rare when the analysis is restricted to inundated conditions. At the same time, the prediction errors are spatially and temporally heterogeneous, as illustrated by the larger and more spatially extensive discrepancies observed for the selected rising-flow state. These analyses complement the global performance metrics by showing that the high overall fidelity of HydroGCN to SW2D-DDP does not imply uniformly small errors at every location and time.

\subsection{Downstream Boundary-Condition Ablation}
\label{sec:downstream_ablation_results}

To quantify the dependence of HydroGCN on downstream hydraulic information, the standard $T=1$ configuration was compared with an ablated configuration in which the SW2D-DDP-derived water depth at Deerhurst node~337 was no longer supplied at each time step. The upstream discharge forcings, model architecture, chronological data partition, and continuous autoregressive evaluation protocol were otherwise unchanged. Both configurations were evaluated using the same five matched random seeds.

Table~\ref{tab:downstream_ablation} reports the performance of the two configurations over the continuous 2023 evaluation rollout. With the Deerhurst downstream conditioning, HydroGCN achieved a mean NSE of 1.000, RMSE of 0.010m, MAE of 0.002m, and CSI of 0.995. Removing this information reduced the mean NSE to 0.996 and CSI to 0.897, while increasing the RMSE to 0.085m and the MAE to 0.042m.

\begin{table}[H]
\centering
\caption{Performance of HydroGCN ($T=1$) over the continuous
2023 evaluation rollout with and without the SW2D-DDP-derived water depth
prescribed at Deerhurst node~337. Values are reported as mean $\pm$
standard deviation over five matched random seeds.}
\label{tab:downstream_ablation}

\begin{tabular}{lcc}
\toprule
Metric &
\makecell{With Deerhurst\\conditioning} &
\makecell{Without Deerhurst\\conditioning} \\
\midrule

NSE &
$1.000 \pm 0.000$ &
$0.996 \pm 0.002$ \\

RMSE (m) &
$0.010 \pm 0.000$ &
$0.085 \pm 0.020$ \\

MAE (m) &
$0.002 \pm 0.000$ &
$0.042 \pm 0.014$ \\

CSI &
$0.995 \pm 0.003$ &
$0.897 \pm 0.054$ \\

\bottomrule
\end{tabular}
\end{table}

The ablation produces a clear deterioration in predictive performance. In particular, the mean RMSE increases from 0.010m to 0.085m and the MAE from 0.002m to 0.042m, while the CSI decreases from 0.995 to 0.897. The substantially larger standard deviations obtained without the downstream conditioning also indicate greater variability in performance across the five independently trained models. Although the NSE remains high in the ablated configuration, the error-based and inundation metrics show that this high NSE alone does not capture the full effect of removing the downstream hydraulic information.

\begin{figure}[H]
\centering
\includegraphics[width=\textwidth, height=0.87\textheight, keepaspectratio]
{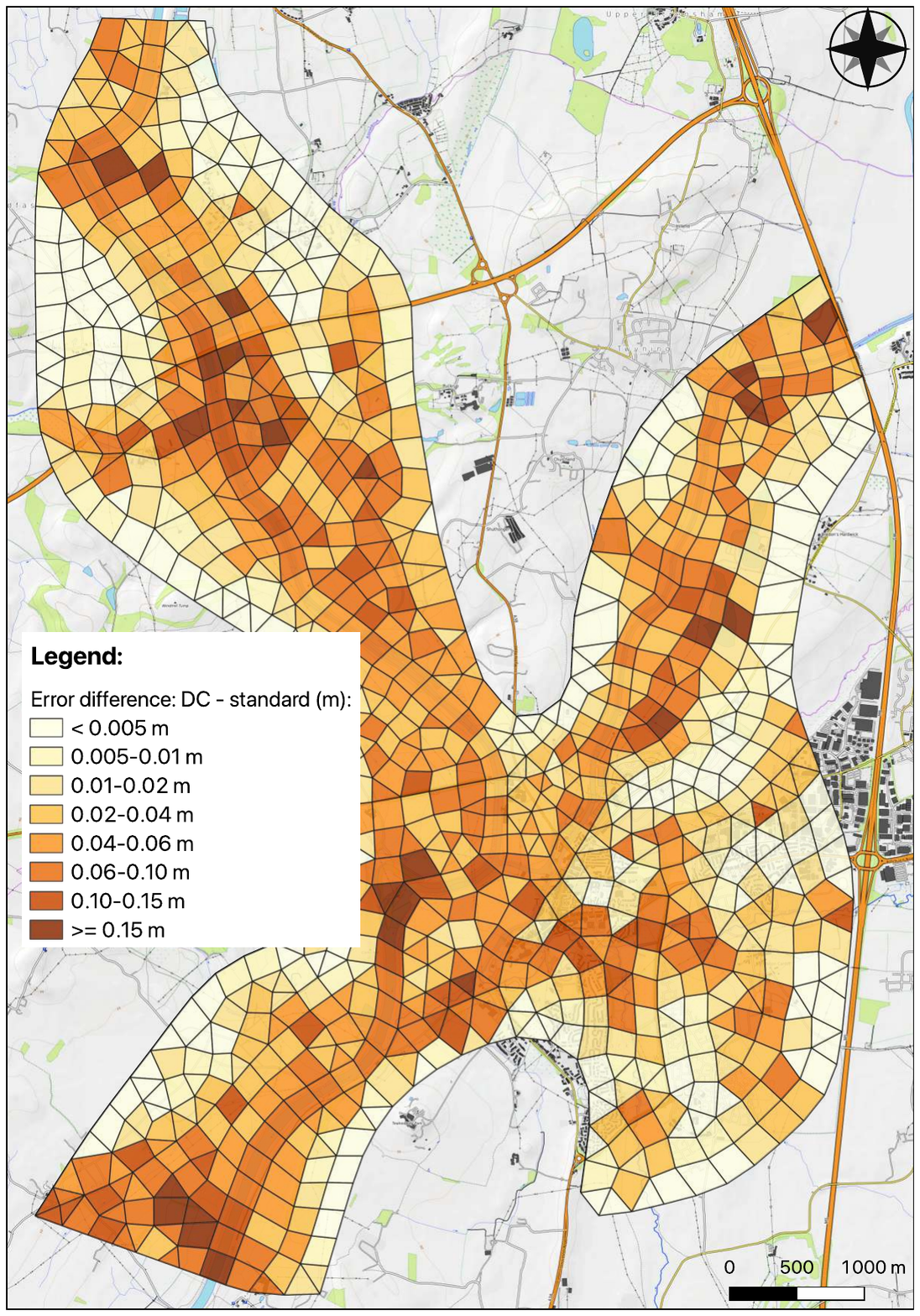}
\caption{Spatial distribution of the change in time-averaged absolute water-depth error resulting from the removal of the downstream conditioning at Deerhurst node~337 over the continuous 2023 evaluation rollout. For each configuration, predictions from the five independently trained HydroGCN $T=1$ models were first averaged at each graph node and time step before calculating the absolute error relative to SW2D-DDP. The mapped quantity corresponds to the error without Deerhurst conditioning minus that of the standard configuration, such that positive values indicate increased error when the downstream conditioning is removed.}
\label{fig:deerhurst_ablation_spatial}
\end{figure}

To examine where this deterioration occurs within the computational domain, Figure~\ref{fig:deerhurst_ablation_spatial} shows the spatial distribution of the increase in time-averaged absolute water-depth error resulting from the removal of the Deerhurst conditioning.

The degradation is spatially heterogeneous. While some parts of the domain exhibit only small increases in error, substantially larger differences occur in specific areas, with local increases exceeding 0.10m and reaching more than 0.15m at some graph cells. A slight spatial clustering of the larger error increases can also be observed toward downstream parts of the domain, although this pattern is not sufficiently regular to establish a systematic downstream spatial gradient. The effect of removing the downstream conditioning is therefore not spatially uniform and cannot be fully characterised by the domain-averaged performance metrics alone.

These results demonstrate that the prescribed downstream water depth at Deerhurst provides useful information for improving HydroGCN performance for the investigated Lower Severn configuration. Through the graph convolutions, information is exchanged between neighbouring cells, while the reconstructed distributed water-depth field is propagated autoregressively through time. Removing the Deerhurst conditioning eliminates the explicit representation of the evolving downstream hydraulic state and leads to larger and spatially heterogeneous prediction errors. However, the resulting degradation does not prevent HydroGCN from reproducing the overall distributed hydraulic dynamics.

Despite the increase in prediction errors relative to the standard configuration, the model retains a high level of agreement with SW2D-DDP over the continuous 2023 rollout without downstream conditioning, with an NSE of 0.996 and a CSI of 0.897. This result shows that HydroGCN retains substantial ability to reconstruct the distributed hydraulic response from the upstream discharge forcings, the evolving autoregressive floodplain state, and the spatial information exchanged through the graph, even when the evolving downstream water depth is not explicitly supplied. The ablation therefore highlights a degree of robustness to incomplete downstream hydraulic information.

This property is potentially relevant for practical applications, where continuous downstream water-level observations or forecasts may not always be available. Whereas SW2D-DDP requires a downstream boundary condition to define the hydraulic simulation, the learned HydroGCN surrogate can continue its autoregressive reconstruction when the explicit Deerhurst conditioning is omitted, although with reduced accuracy. At the same time, the increases in RMSE and MAE and the decrease in CSI show that downstream hydraulic information remains valuable for achieving the very high surrogate fidelity of the standard configuration. The standard HydroGCN configuration therefore combines upstream discharge forcings with downstream hydraulic information to achieve the highest surrogate fidelity, while the ablation demonstrates that the model can still reconstruct the distributed hydraulic response when the downstream conditioning is unavailable, albeit with reduced accuracy.

\subsection{Computational Performance, Limitations, and Practical Implications}
\label{sec:computational_performance}

Beyond predictive accuracy, a primary motivation for developing HydroGCN is to reduce the computational cost associated with repeated hydraulic simulations. For the investigated Lower Severn configuration, the complete 2019–2023 SW2D-DDP simulation required approximately 4h on a MacBook Air equipped with an Apple M1 processor, whereas HydroGCN reproduced the same temporal period in approximately 3min26s once trained. The ratio between these measured wall-clock times corresponds to an indicative speed-up of approximately 70-fold under the reported benchmark.

This comparison provides an application-level estimate of the computational advantage of the surrogate rather than a hardware-independent benchmark. It is also worth noting that, for the same Lower Severn application, SW2D-DDP was previously shown to be approximately 350 times faster than the standard SW2D model~\citep{Ayoub2022}. The approximately 70-fold speed-up achieved by HydroGCN is therefore obtained relative to an already computationally efficient hydraulic model.

The inference-time comparison also excludes the computational cost required to construct and train the surrogate. HydroGCN relies on hydraulic simulations to generate the reference distributed water-depth fields used for supervised learning. Training the selected $T=1$ configuration required approximately 20~min per model realization on the Jean Zay high-performance computing infrastructure. This represents an upfront computational cost that must be considered when evaluating the overall efficiency of the surrogate. Its computational advantage is therefore particularly relevant when a trained model is reused for repeated simulations, sensitivity analyses, scenario exploration, or other applications requiring rapid evaluation of distributed hydraulic states.

The temporal-context experiments further show that, for the investigated configuration, high surrogate fidelity was achieved with the lightweight $T=1$ configuration, while increasing $T$ did not improve predictive performance for either HydroGCN or the recurrent T-GCN baseline. Temporal information nevertheless remains embedded in the autoregressive evolution of the hydraulic state. Thus, for the present case study, extending the explicit temporal context used during training beyond a single transition provided no additional performance benefit.

Several limitations and opportunities for further development remain. First, HydroGCN was developed and evaluated on a fixed graph derived from the Lower Severn SW2D-DDP discretisation. The present experiments therefore demonstrate surrogate performance for this specific river system and spatial configuration and do not establish direct transferability to different river reaches, computational meshes, or hydraulic configurations. Application to another domain would currently require a corresponding graph representation and suitable hydraulic data for training or adaptation.

Second, HydroGCN is designed to reproduce the hydraulic response generated by SW2D-DDP, and the near-unity NSE obtained against SW2D-DDP demonstrates its high fidelity as a surrogate of the hydraulic model. Importantly, this simulator-based evaluation is complemented by independent observations: the comparison at Mythe Bridge shows that HydroGCN retains a level of agreement with observed water levels very similar to that of SW2D-DDP, while the Sentinel-1 comparison provides an additional spatial assessment of the simulated inundation extent. Although these observational evaluations are currently limited to one gauging location and one satellite acquisition, they show that replacing SW2D-DDP with HydroGCN introduces little additional discrepancy in the available observation-based assessments.

Third, the downstream boundary-condition ablation presented in Section~\ref{sec:downstream_ablation_results} shows that explicit downstream hydraulic information substantially improves surrogate fidelity, while also demonstrating that HydroGCN retains substantial ability to reconstruct the SW2D-DDP response when this information is removed. This result indicates a degree of robustness to incomplete downstream boundary information while highlighting the benefit of providing such information when available. In a forecasting context, observed or forecast downstream water levels could provide the corresponding forcing.

Taken together, these results demonstrate that HydroGCN can reproduce the distributed spatio-temporal response of SW2D-DDP at substantially reduced inference time once trained. This reduction in computational time could be particularly valuable for applications requiring repeated model evaluations, sensitivity analyses, rapid scenario exploration, or other situations in which the computational cost of repeated hydraulic simulations becomes limiting.

Several directions could extend the present framework. The current implementation predicts changes in water depth only; additional hydraulic variables, such as flow velocity, could be considered to provide a more complete representation of the simulated hydraulic state. Available observations could also be incorporated directly into the learning process rather than using SW2D-DDP outputs as the sole training targets. A partially supervised or hybrid training strategy combining hydraulic-model outputs with in situ or remotely sensed observations could allow the surrogate to exploit the spatially distributed information provided by the hydraulic simulations while also constraining its predictions with measurements of the real system. Such an approach could potentially reduce biases or discrepancies inherited from the hydraulic model.

A broader direction for future work concerns the transferability of the surrogate beyond the Lower Severn. Applying the framework to additional sites would make it possible to investigate whether new hydraulic configurations require complete retraining or whether adaptation through partial retraining or fine-tuning is sufficient. More general strategies could also be explored, including pre-training graph-based surrogate models across multiple hydraulic systems followed by adaptation to site-specific data. Such developments would help determine whether HydroGCN should remain a surrogate tailored to specific hydraulic configurations or whether the framework can be extended towards more transferable flood-modelling applications.

\section{Conclusion}\label{sec:conclusion}
This study evaluated HydroGCN as a compact graph-based surrogate of the SW2D-DDP hydraulic model for distributed floodplain water-depth prediction over the Lower Severn, UK. The main contribution of the study lies in developing and systematically evaluating a compact T-GCN-derived formulation for fast hydraulic surrogate modelling directly on the native irregular graph of the SW2D-DDP discretisation. HydroGCN recursively reconstructs the distributed water-depth state from upstream discharge forcings and, in its standard configuration, downstream hydraulic information. Using a chronological partition with 2019–2021 for training, 2022 for validation, and 2023 for evaluation, the selected $T=1$ configuration reproduced the continuous SW2D-DDP response with a five-seed mean NSE of 1.000, RMSE of 0.010~m, MAE of 0.002~m, and CSI of 0.995.

The temporal-context experiments further clarified the role of the simplified temporal architecture adopted in HydroGCN. Across $T=1$, $3$, $6$, and $9$, increasing the temporal training context did not improve the performance of either HydroGCN or the recurrent T-GCN baseline, and no statistically significant differences between the two architectures were identified for NSE, RMSE, MAE, or CSI across the five matched model realizations. Given the limited number of paired realizations, the absence of statistical significance should not be interpreted as evidence of equivalence between the architectures. Nevertheless, no systematic performance advantage of the additional recurrent component of T-GCN was observed under the investigated conditions. These results do not imply that temporal information is unnecessary, since HydroGCN continuously propagates its reconstructed distributed state autoregressively. Rather, they show that, for the investigated configuration, longer temporal training contexts did not provide an additional performance benefit over the compact $T=1$ HydroGCN configuration.

The near-unity scores against SW2D-DDP quantify surrogate fidelity and should not be interpreted as equivalent distributed accuracy relative to the real hydraulic system. Independent observational comparisons nevertheless showed that the surrogate introduced almost no additional discrepancy relative to SW2D-DDP at Mythe Bridge during 2023, with NSE values of 0.755 and 0.755 and RMSE values of 0.723~m and 0.723~m for HydroGCN and SW2D-DDP, respectively. A complementary comparison with Sentinel-1-derived inundation extent yielded a CSI of 0.651, precision of 0.660, and recall of 0.980 for the selected acquisition using the 5\% reference threshold. These observational evaluations remain limited to one gauging location and one satellite acquisition, but they provide complementary evidence beyond the direct comparison with the hydraulic simulator.

The downstream boundary-condition ablation further showed that the high fidelity of the standard configuration benefits substantially from the SW2D-DDP-derived water depth prescribed at Deerhurst. Removing this information increased the mean RMSE from 0.010~m to 0.085~m and reduced the CSI from 0.995 to 0.897. However, the ablated model retained an NSE of 0.996, showing that substantial predictive skill was preserved even without explicit evolving downstream hydraulic information. The standard configuration should therefore be interpreted as a surrogate conditioned on upstream discharge forcings and downstream hydraulic information, while the ablation indicates a degree of robustness when the latter is unavailable.

The main practical advantage of HydroGCN is the reduction in computational time once the surrogate has been trained. Under the reported benchmark, approximately 4~h were required for the complete 2019–2023 SW2D-DDP simulation, compared with approximately 3~min~26~s for HydroGCN, corresponding to an indicative wall-clock speed-up of approximately 70-fold. This comparison is hardware- and implementation-dependent and excludes the upfront cost of generating the hydraulic training data and training the surrogate, which required approximately 20~min per $T=1$ model realization on the Jean Zay high-performance computing infrastructure. The computational benefit is therefore particularly relevant when the trained surrogate is reused for repeated simulations, sensitivity analyses, or rapid scenario exploration.

For similar case studies, the proposed approach could be implemented where an existing hydraulic model and sufficient simulated data are available by constructing the graph from the hydraulic discretisation and training the surrogate on representative hydraulic conditions. The resulting surrogate could then complement, rather than replace, the process-based model in applications requiring a large number of rapid distributed simulations. In practical flood-management contexts, such computational efficiency could support rapid scenario exploration, sensitivity analyses, or repeated evaluation of potential flood states, provided that the required upstream and downstream forcing information is available. The present study does not, however, demonstrate an operational forecasting system, and implementation in such a context would require further evaluation with real-time observations and forecast boundary conditions.

Overall, the present results establish HydroGCN as a fast and accurate surrogate of SW2D-DDP for the investigated Lower Severn configuration, while also defining the current limits of this approach. The model remains tied to a fixed hydraulic graph, learns from simulator-generated targets, predicts changes in water depth only, and has been evaluated on a single river system. Future work should investigate the integration of in situ and remotely sensed observations directly into the learning process, the prediction of additional hydraulic variables such as flow velocity, and transfer to other hydraulic configurations through retraining, fine-tuning, or multi-site pre-training. These developments will help determine the extent to which graph-based surrogates such as HydroGCN can be transferred beyond site-specific applications while retaining their computational advantages for rapid distributed flood modelling.

\appendix
\section{HydroGCN Model Code}
\label{appendix}

\lstdefinestyle{mystyle}{
    backgroundcolor=\color{CadetBlue!15!white},   
    commentstyle=\color{Red3},
    numberstyle=\tiny\color{gray},
    stringstyle=\color{Blue3},
    basicstyle=\small\ttfamily,
    breakatwhitespace=false,         
    breaklines=true,                 
    numbers=left,                    
    numbersep=5pt,                  
    showspaces=false,                
    showstringspaces=false,
    showtabs=false,                  
    tabsize=2
}%
\lstset{language=[5.3]Lua,style={mystyle}}%

\begin{lstlisting}
Class HydroNet-GCN:
    Input:
        in_channels, out_channels, hidden_size
        improved, cached, add_self_loops, dev (optional flags)

    Method __init__():
        Store input parameters
        Call _create_parameters_and_layers()

    Method _create_parameters_and_layers():
        Initialize encoder: Linear(in_channels to hidden_size)
        Initialize graph convolution:
            - GCNConv(hidden_size to hidden_size)
        Initialize state-fusion layer:
            - Linear(2 * hidden_size to hidden_size)
        Initialize decoder: Linear(hidden_size to out_channels)

    Method _set_hidden_state(X, H):
        If H is None:
            Initialize H as zero tensor with shape
            (batch_size, num_nodes, hidden_size)
        Return H

    Method _calculate_encoder_output(X):
        Apply encoder Linear layer
        Apply ReLU
        Return result

    Method _calculate_state_fusion(X, edge_index, edge_weight, H):
        Apply GCNConv to X
        Apply ReLU
        Apply the same GCNConv again
        Concatenate result with H along hidden-size dimension
        Apply Linear layer and Sigmoid
        Return updated hidden state H

    Method _calculate_decoder_output(H):
        Apply decoder Linear layer
        Apply Tanh
        Return result

    Method forward(X_seq, edge_index, edge_weight=None, H=None):
        For each timestep t in sequence X_seq:
            Extract X at timestep t
            Set H to zero if not previously initialized
            Encode X to hidden features
            Update H using graph convolution and state fusion

        Decode final H to normalized water-depth increment delta_h
        Return delta_h and hidden state H

    Method predict(in_flows, water_depth, deerhurst_depth,
                   edge_index, edge_weight=None):
        Initialize H = None
        current_water_depth = water_depth

        For each timestep t:
            Prescribe Deerhurst water depth at node 337
            using deerhurst_depth at timestep t

            Concatenate current_water_depth and inflow at timestep t
            to form input features

            Run forward pass and update H
            to obtain predicted normalized water-depth increment delta_h

            Reconstruct next water depth:
                next_water_depth = current_water_depth + delta_h

            Enforce non-negative water depth

            Store next_water_depth
            current_water_depth = next_water_depth

        Concatenate predictions across time to final result
        Return result
\end{lstlisting}

\section*{CRediT authorship contribution statement}
\textbf{Fadil Boodoo:} Conceptualization, Methodology, Software, Formal analysis, Writing – original draft.
\textbf{Carole Delenne:} Conceptualization, Data curation, Methodology, Supervision, Writing – review and editing.
\textbf{Franco Alberto Cardillo:} Conceptualization, Software,  Writing – review and editing.
\textbf{Joris Guérin:} Conceptualization, Supervision, Writing – review and editing.
\textbf{Renaud Hostache:} Conceptualization, Supervision, Writing – review and editing.

\section*{Declaration of competing interest}
The authors declare that they have no known competing financial interests or personal relationships
that could have appeared to influence the work reported in this paper.

\section*{Acknowledgements}\label{sec:acknowledgements}
This research has received support from the European Union's Horizon research and innovation program under the MSCA-SE (Marie Sk\l{}odowska-Curie Actions Staff Exchange) grant agreement 101086252; Call: HORIZON-MSCA-2021-SE-01; Project title: STARWARS (STormwAteR and WastewAteR networkS heterogeneous data AI-driven management). 
The authors gratefully acknowledge the support of the AXIAUM project, funded by the French National Research Agency (ANR)(ANR-20-THIA-0005).
This project was provided with computing HPC and storage resources by GENCI at IDRIS thanks to the grant 2025-AD010116731 on the supercomputer Jean Zay's A100 partition.

\section*{Data and code availability}
The input and output data used for training, validation, and testing, together with the graph connectivity and model implementation, can legally be redistributed and are publicly available in a Zenodo repository at \url{https://doi.org/10.5281/zenodo.22726553}. Hydrometric observations used for evaluation at Mythe Bridge (station 2087) are available from the UK Environment Agency at \url{https://environment.data.gov.uk/flood-monitoring/id/stations/2087}. The SW2D-DDP mesh and hydraulic model configuration used for the Lower Severn case study originate from the work of Ayoub et al.~\citep{Ayoub2022} and are not redistributed with this study.


\begin{thebibliography}{62}
\expandafter\ifx\csname natexlab\endcsname\relax\def\natexlab#1{#1}\fi
\providecommand{\url}[1]{\texttt{#1}}
\providecommand{\href}[2]{#2}
\providecommand{\path}[1]{#1}
\providecommand{\DOIprefix}{doi:}
\providecommand{\ArXivprefix}{arXiv:}
\providecommand{\URLprefix}{URL: }
\providecommand{\Pubmedprefix}{pmid:}
\providecommand{\doi}[1]{\href{http://dx.doi.org/#1}{\path{#1}}}
\providecommand{\Pubmed}[1]{\href{pmid:#1}{\path{#1}}}
\providecommand{\bibinfo}[2]{#2}
\ifx\xfnm\relax \def\xfnm[#1]{\unskip,\space#1}\fi

\bibitem[{Beven(2001)}]{Beven2001}
\bibinfo{author}{Beven, K.}, \bibinfo{year}{2001}.
\newblock \bibinfo{title}{Rainfall-Runoff Modelling: The Primer}.
\newblock \bibinfo{publisher}{Wiley}.

\bibitem[{Ahmadi et~al.(2024)Ahmadi, Balahang and Abolfathi}]{Ahmadi2024}
\bibinfo{author}{Ahmadi, S.M.}, \bibinfo{author}{Balahang, S.}, \bibinfo{author}{Abolfathi, S.}, \bibinfo{year}{2024}.
\newblock \bibinfo{title}{Predicting the hydraulic response of critical transport infrastructures during extreme flood events}.
\newblock \bibinfo{journal}{Engineering Applications of Artificial Intelligence} \bibinfo{volume}{133}, \bibinfo{pages}{108573}.
\newblock \DOIprefix\doi{10.1016/j.engappai.2024.108573}

\bibitem[{Riazi et~al.(2025)Riazi, Bateni, Jun, Farooque, Khosravi and Abolfathi}]{Riazi2025}
\bibinfo{author}{Riazi, M.}, \bibinfo{author}{Bateni, S.M.}, \bibinfo{author}{Jun, C.}, \bibinfo{author}{Farooque, A.A.}, \bibinfo{author}{Khosravi, K.}, \bibinfo{author}{Abolfathi, S.}, \bibinfo{year}{2025}.
\newblock \bibinfo{title}{Enhancing Rainfall-Runoff Simulation in Data-Poor Watersheds: Integrating Remote Sensing and Hybrid Decomposition for Hydrologic Modelling}.
\newblock \bibinfo{journal}{Water Resources Management} \bibinfo{volume}{39}, \bibinfo{pages}{5529--5554}.
\newblock \DOIprefix\doi{10.1007/s11269-025-04215-5}

\bibitem[{Donnelly et~al.(2022)Donnelly, Abolfathi, Pearson, Chatrabgoun and Daneshkhah}]{Donnelly2022}
\bibinfo{author}{Donnelly, J.}, \bibinfo{author}{Abolfathi, S.}, \bibinfo{author}{Pearson, J.}, \bibinfo{author}{Chatrabgoun, O.}, \bibinfo{author}{Daneshkhah, A.}, \bibinfo{year}{2022}.
\newblock \bibinfo{title}{Gaussian process emulation of spatio-temporal outputs of a 2D inland flood model}.
\newblock \bibinfo{journal}{Water Research} \bibinfo{volume}{225}, \bibinfo{pages}{119100}.
\newblock \DOIprefix\doi{10.1016/j.watres.2022.119100}

\bibitem[{Hamilton et~al.(2017)Hamilton, Ying and Leskovec}]{Hamilton2017}
\bibinfo{author}{Hamilton, W.L.}, \bibinfo{author}{Ying, R.}, \bibinfo{author}{Leskovec, J.}, \bibinfo{year}{2017}.
\newblock \bibinfo{title}{Representation Learning on Graphs: Methods and Applications}.
\newblock \bibinfo{journal}{IEEE Data Engineering Bulletin} \bibinfo{volume}{40}, \bibinfo{pages}{52--74}.

\bibitem[{Donnelly et~al.(2024)Donnelly, Daneshkhah and Abolfathi}]{Donnelly2024}
\bibinfo{author}{Donnelly, J.}, \bibinfo{author}{Daneshkhah, A.}, \bibinfo{author}{Abolfathi, S.}, \bibinfo{year}{2024}.
\newblock \bibinfo{title}{Physics-informed neural networks as surrogate models of hydrodynamic simulators}.
\newblock \bibinfo{journal}{Science of the Total Environment} \bibinfo{volume}{912}, \bibinfo{pages}{168814}.
\newblock \DOIprefix\doi{10.1016/j.scitotenv.2023.168814}

\bibitem[{Liu et~al.(2026)Liu, Feng and Abolfathi}]{Liu2026}
\bibinfo{author}{Liu, Q.}, \bibinfo{author}{Feng, X.}, \bibinfo{author}{Abolfathi, S.}, \bibinfo{year}{2026}.
\newblock \bibinfo{title}{A surrogate-assisted numerical framework for predicting wave interaction with porous marine structures}.
\newblock \bibinfo{journal}{Engineering Applications of Computational Fluid Mechanics} \bibinfo{volume}{20}, \bibinfo{pages}{2682123}.
\newblock \DOIprefix\doi{10.1080/19942060.2026.2682123}

\bibitem[{Guinot et~al.(2018)Guinot, Delenne, Rousseau and Boutron}]{Guinot.etal2018_AWR}
\bibinfo{author}{Guinot, V.}, \bibinfo{author}{Delenne, C.}, \bibinfo{author}{Rousseau, A.}, \bibinfo{author}{Boutron, O.}, \bibinfo{year}{2018}.
\newblock \bibinfo{title}{Flux closures and source term models for shallow water models with depth-dependent integral porosity}.
\newblock \bibinfo{journal}{Advances in Water Resources} \bibinfo{volume}{109}, \bibinfo{pages}{133--157}.
\newblock \DOIprefix\doi{10.1016/j.advwatres.2017.09.002}

\bibitem[{Bates(2022)}]{Bates2022}
\bibinfo{author}{Bates, P.D.}, \bibinfo{year}{2022}.
\newblock \bibinfo{title}{Flood Inundation Prediction}.
\newblock \bibinfo{journal}{Annual Review of Fluid Mechanics} \bibinfo{volume}{54}, \bibinfo{pages}{287--315}.
\newblock \DOIprefix\doi{10.1146/annurev-fluid-030121-113138}

\bibitem[{Jafarzadegan et~al.(2023)}]{Jafarzadegan2023}
\bibinfo{author}{Jafarzadegan, K. et~al.}, \bibinfo{year}{2023}.
\newblock \bibinfo{title}{Recent Advances and New Frontiers in Riverine and Coastal Flood Modeling}.
\newblock \bibinfo{journal}{Reviews of Geophysics}.
\newblock \DOIprefix\doi{10.1029/2022RG000788}

\bibitem[{Fraehr et~al.(2024)Fraehr, Wang, Wu and Nathan}]{Fraehr2024}
\bibinfo{author}{Fraehr, N.}, \bibinfo{author}{Wang, Q.J.}, \bibinfo{author}{Wu, W.}, \bibinfo{author}{Nathan, R.}, \bibinfo{year}{2024}.
\newblock \bibinfo{title}{Assessment of surrogate models for flood inundation: The physics-guided LSG model vs. state-of-the-art machine learning models}.
\newblock \bibinfo{journal}{Water Research} \bibinfo{volume}{252}, \bibinfo{pages}{121202}.
\newblock \DOIprefix\doi{10.1016/j.watres.2024.121202}

\bibitem[{Teng et~al.(2017)Teng, Jakeman, Vaze, Croke, Dutta and Kim}]{Teng2017}
\bibinfo{author}{Teng, J.}, \bibinfo{author}{Jakeman, A.J.}, \bibinfo{author}{Vaze, J.}, \bibinfo{author}{Croke, B.F.W.}, \bibinfo{author}{Dutta, D.}, \bibinfo{author}{Kim, S.}, \bibinfo{year}{2017}.
\newblock \bibinfo{title}{Flood inundation modelling: A review of methods, recent advances and uncertainty analysis}.
\newblock \bibinfo{journal}{Environmental Modelling \& Software} \bibinfo{volume}{90}, \bibinfo{pages}{201--216}.
\newblock \DOIprefix\doi{10.1016/j.envsoft.2017.01.006}

\bibitem[{Batchelor(2000)}]{Batchelor_2000}
\bibinfo{author}{Batchelor, G.K.}, \bibinfo{year}{2000}.
\newblock \bibinfo{title}{Equations Governing the Motion of a Fluid}.
\newblock In: \bibinfo{booktitle}{An Introduction to Fluid Dynamics}, \bibinfo{publisher}{Cambridge University Press}, Cambridge, pp. \bibinfo{pages}{131--173}.

\bibitem[{de Saint-Venant(1871)}]{de1871théorie}
\bibinfo{author}{de Saint-Venant, A.J.C.B.}, \bibinfo{year}{1871}.
\newblock \bibinfo{title}{Th{\'e}orie du mouvement non permanent des eaux, avec application aux crues des rivi{\`e}res et {\`a} l'introduction des mar{\'e}es dans leur lit}.
\newblock \bibinfo{publisher}{Gauthier-Villars}.

\bibitem[{Rasmussen and Williams(2006)}]{Rasmussen2006}
\bibinfo{author}{Rasmussen, C.E.}, \bibinfo{author}{Williams, C.K.I.}, \bibinfo{year}{2006}.
\newblock \bibinfo{title}{Gaussian Processes for Machine Learning}.
\newblock \bibinfo{publisher}{MIT Press}, Cambridge, MA.

\bibitem[{Tayefi et~al.(2007)Tayefi, Lane, Hardy and Yu}]{Tayefi2007}
\bibinfo{author}{Tayefi, V.}, \bibinfo{author}{Lane, S.N.}, \bibinfo{author}{Hardy, R.J.}, \bibinfo{author}{Yu, D.}, \bibinfo{year}{2007}.
\newblock \bibinfo{title}{A comparison of one- and two-dimensional approaches to modelling flood inundation over complex upland floodplains}.
\newblock \bibinfo{journal}{Hydrological Processes} \bibinfo{volume}{21}, \bibinfo{pages}{3190--3202}.
\newblock \DOIprefix\doi{10.1002/hyp.6523}

\bibitem[{Mosavi et~al.(2018)Mosavi, Ozturk and Chau}]{Mosavi2018}
\bibinfo{author}{Mosavi, A.}, \bibinfo{author}{Ozturk, P.}, \bibinfo{author}{Chau, K.-w.}, \bibinfo{year}{2018}.
\newblock \bibinfo{title}{Flood Prediction Using Machine Learning Models: Literature Review}.
\newblock \bibinfo{journal}{Water} \bibinfo{volume}{10}, \bibinfo{pages}{1536}.
\newblock \DOIprefix\doi{10.3390/w10111536}

\bibitem[{Bentivoglio et~al.(2022)Bentivoglio, Isufi, Jonkman and Taormina}]{Bentivoglio2022}
\bibinfo{author}{Bentivoglio, R.}, \bibinfo{author}{Isufi, E.}, \bibinfo{author}{Jonkman, S.N.}, \bibinfo{author}{Taormina, R.}, \bibinfo{year}{2022}.
\newblock \bibinfo{title}{Deep learning methods for flood mapping: a review of existing applications and future research directions}.
\newblock \bibinfo{journal}{Hydrology and Earth System Sciences} \bibinfo{volume}{26}, \bibinfo{pages}{4345--4378}.
\newblock \DOIprefix\doi{10.5194/hess-26-4345-2022}

\bibitem[{Kabir et~al.(2020)Kabir, Patidar, Xia, Liang, Neal and Pender}]{Kabir2020}
\bibinfo{author}{Kabir, S.}, \bibinfo{author}{Patidar, S.}, \bibinfo{author}{Xia, X.}, \bibinfo{author}{Liang, Q.}, \bibinfo{author}{Neal, J.}, \bibinfo{author}{Pender, G.}, \bibinfo{year}{2020}.
\newblock \bibinfo{title}{A deep convolutional neural network model for rapid prediction of fluvial flood inundation}.
\newblock \bibinfo{journal}{Journal of Hydrology} \bibinfo{volume}{590}, \bibinfo{pages}{125481}.
\newblock \DOIprefix\doi{10.1016/j.jhydrol.2020.125481}

\bibitem[{Bentivoglio et~al.(2023)Bentivoglio, Isufi, Jonkman and Taormina}]{Bentivoglio2023}
\bibinfo{author}{Bentivoglio, R.}, \bibinfo{author}{Isufi, E.}, \bibinfo{author}{Jonkman, S.N.}, \bibinfo{author}{Taormina, R.}, \bibinfo{year}{2023}.
\newblock \bibinfo{title}{Rapid spatio-temporal flood modelling via hydraulics-based graph neural networks}.
\newblock \bibinfo{journal}{Hydrology and Earth System Sciences} \bibinfo{volume}{27}, \bibinfo{pages}{4227--4246}.
\newblock \DOIprefix\doi{10.5194/hess-27-4227-2023}

\bibitem[{Sperduti and Starita(1997)}]{Sperduti1997}
\bibinfo{author}{Sperduti, A.}, \bibinfo{author}{Starita, A.}, \bibinfo{year}{1997}.
\newblock \bibinfo{title}{Supervised neural networks for the classification of structures}.
\newblock \bibinfo{journal}{IEEE Transactions on Neural Networks} \bibinfo{volume}{8}, \bibinfo{pages}{714--735}.
\newblock \DOIprefix\doi{10.1109/72.572108}

\bibitem[{Frasconi et~al.(1998)Frasconi, Gori and Sperduti}]{Frasconi1998}
\bibinfo{author}{Frasconi, P.}, \bibinfo{author}{Gori, M.}, \bibinfo{author}{Sperduti, A.}, \bibinfo{year}{1998}.
\newblock \bibinfo{title}{A general framework for adaptive processing of data structures}.
\newblock \bibinfo{journal}{IEEE Transactions on Neural Networks} \bibinfo{volume}{9}, \bibinfo{pages}{768--786}.
\newblock \DOIprefix\doi{10.1109/72.712151}

\bibitem[{Scarselli et~al.(2009)Scarselli, Gori, Tsoi, Hagenbuchner and Monfardini}]{Scarselli2009}
\bibinfo{author}{Scarselli, F.}, \bibinfo{author}{Gori, M.}, \bibinfo{author}{Tsoi, A.C.}, \bibinfo{author}{Hagenbuchner, M.}, \bibinfo{author}{Monfardini, G.}, \bibinfo{year}{2009}.
\newblock \bibinfo{title}{The Graph Neural Network Model}.
\newblock \bibinfo{journal}{IEEE Transactions on Neural Networks} \bibinfo{volume}{20}, \bibinfo{pages}{61--80}.
\newblock \DOIprefix\doi{10.1109/TNN.2008.2005605}

\bibitem[{Micheli(2009)}]{Micheli2009}
\bibinfo{author}{Micheli, A.}, \bibinfo{year}{2009}.
\newblock \bibinfo{title}{Neural Network for Graphs: A Contextual Constructive Approach}.
\newblock \bibinfo{journal}{IEEE Transactions on Neural Networks} \bibinfo{volume}{20}, \bibinfo{pages}{498--511}.
\newblock \DOIprefix\doi{10.1109/TNN.2008.2010350}

\bibitem[{LeCun et~al.(1998)LeCun, Bottou, Bengio and Haffner}]{lecun1998gradient}
\bibinfo{author}{LeCun, Y.}, \bibinfo{author}{Bottou, L.}, \bibinfo{author}{Bengio, Y.}, \bibinfo{author}{Haffner, P.}, \bibinfo{year}{1998}.
\newblock \bibinfo{title}{Gradient-based learning applied to document recognition}.
\newblock \bibinfo{journal}{Proceedings of the IEEE} \bibinfo{volume}{86}, \bibinfo{pages}{2278--2324}.

\bibitem[{LeCun et~al.(2015)LeCun, Bengio and Hinton}]{LeCun2015}
\bibinfo{author}{LeCun, Y.}, \bibinfo{author}{Bengio, Y.}, \bibinfo{author}{Hinton, G.}, \bibinfo{year}{2015}.
\newblock \bibinfo{title}{Deep learning}.
\newblock \bibinfo{journal}{Nature} \bibinfo{volume}{521}, \bibinfo{pages}{436--444}.
\newblock \DOIprefix\doi{10.1038/nature14539}

\bibitem[{Bronstein et~al.(2016)Bronstein, Bruna, LeCun, Szlam and Vandergheynst}]{BronsteinBLSV16}
\bibinfo{author}{Bronstein, M.M.}, \bibinfo{author}{Bruna, J.}, \bibinfo{author}{LeCun, Y.}, \bibinfo{author}{Szlam, A.}, \bibinfo{author}{Vandergheynst, P.}, \bibinfo{year}{2016}.
\newblock \bibinfo{title}{Geometric deep learning: going beyond Euclidean data}.
\newblock \bibinfo{journal}{CoRR} \bibinfo{volume}{abs/1611.08097}.

\bibitem[{Cai et~al.(2018)Cai, Zheng and Chang}]{Cai2018}
\bibinfo{author}{Cai, H.}, \bibinfo{author}{Zheng, V.W.}, \bibinfo{author}{Chang, K.C.-C.}, \bibinfo{year}{2018}.
\newblock \bibinfo{title}{A Comprehensive Survey of Graph Embedding: Problems, Techniques, and Applications}.
\newblock \bibinfo{journal}{IEEE Transactions on Knowledge and Data Engineering} \bibinfo{volume}{30}, \bibinfo{pages}{1616--1637}.
\newblock \DOIprefix\doi{10.1109/TKDE.2018.2807452}

\bibitem[{Perozzi et~al.(2014)Perozzi, Al-Rfou and Skiena}]{Perozzi2014}
\bibinfo{author}{Perozzi, B.}, \bibinfo{author}{Al-Rfou, R.}, \bibinfo{author}{Skiena, S.}, \bibinfo{year}{2014}.
\newblock \bibinfo{title}{DeepWalk: online learning of social representations}.
\newblock In: \bibinfo{booktitle}{Proceedings of the 20th ACM SIGKDD International Conference on Knowledge Discovery and Data Mining}, pp. \bibinfo{pages}{701--710}.
\newblock \DOIprefix\doi{10.1145/2623330.2623732}

\bibitem[{Grover and Leskovec(2016)}]{Grover2016}
\bibinfo{author}{Grover, A.}, \bibinfo{author}{Leskovec, J.}, \bibinfo{year}{2016}.
\newblock \bibinfo{title}{node2vec: Scalable Feature Learning for Networks}.
\newblock In: \bibinfo{booktitle}{Proceedings of the 22nd ACM SIGKDD International Conference on Knowledge Discovery and Data Mining}, pp. \bibinfo{pages}{855--864}.
\newblock \DOIprefix\doi{10.1145/2939672.2939754}

\bibitem[{Tang et~al.(2015)Tang, Qu, Wang, Zhang, Yan and Mei}]{Tang2015}
\bibinfo{author}{Tang, J.}, \bibinfo{author}{Qu, M.}, \bibinfo{author}{Wang, M.}, \bibinfo{author}{Zhang, M.}, \bibinfo{author}{Yan, J.}, \bibinfo{author}{Mei, Q.}, \bibinfo{year}{2015}.
\newblock \bibinfo{title}{LINE: Large-scale Information Network Embedding}.
\newblock In: \bibinfo{booktitle}{Proceedings of the 24th International Conference on World Wide Web}, pp. \bibinfo{pages}{1067--1077}.
\newblock \DOIprefix\doi{10.1145/2736277.2741093}

\bibitem[{Wu et~al.(2020)Wu, Pan, Chen, Long, Zhang and Yu}]{wu2020comprehensive}
\bibinfo{author}{Wu, Z.}, \bibinfo{author}{Pan, S.}, \bibinfo{author}{Chen, F.}, \bibinfo{author}{Long, G.}, \bibinfo{author}{Zhang, C.}, \bibinfo{author}{Yu, P.S.}, \bibinfo{year}{2020}.
\newblock \bibinfo{title}{A comprehensive survey on graph neural networks}.
\newblock \bibinfo{journal}{IEEE Transactions on Neural Networks and Learning Systems} \bibinfo{volume}{32}, \bibinfo{pages}{4--24}.

\bibitem[{Zhao et~al.(2020)Zhao, Song, Zhang, Liu, Wang, Lin, Deng and Li}]{Zhao2020}
\bibinfo{author}{Zhao, L.}, \bibinfo{author}{Song, Y.}, \bibinfo{author}{Zhang, C.}, \bibinfo{author}{Liu, Y.}, \bibinfo{author}{Wang, P.}, \bibinfo{author}{Lin, T.}, \bibinfo{author}{Deng, M.}, \bibinfo{author}{Li, H.}, \bibinfo{year}{2020}.
\newblock \bibinfo{title}{T-GCN: A Temporal Graph Convolutional Network for Traffic Prediction}.
\newblock \bibinfo{journal}{IEEE Transactions on Intelligent Transportation Systems} \bibinfo{volume}{21}, \bibinfo{pages}{3848--3858}.
\newblock \DOIprefix\doi{10.1109/TITS.2019.2935152}

\bibitem[{Ayoub et~al.(2022)Ayoub, Delenne, Chini, Finaud-Guyot, Mason, Matgen, Maria-Pelich and Hostache}]{Ayoub2022}
\bibinfo{author}{Ayoub, V.}, \bibinfo{author}{Delenne, C.}, \bibinfo{author}{Chini, M.}, \bibinfo{author}{Finaud-Guyot, P.}, \bibinfo{author}{Mason, D.}, \bibinfo{author}{Matgen, P.}, \bibinfo{author}{Maria-Pelich, R.}, \bibinfo{author}{Hostache, R.}, \bibinfo{year}{2022}.
\newblock \bibinfo{title}{A porosity-based flood inundation modelling approach for enabling faster large scale simulations}.
\newblock \bibinfo{journal}{Advances in Water Resources} \bibinfo{volume}{162}, \bibinfo{pages}{104141}.
\newblock \DOIprefix\doi{10.1016/j.advwatres.2022.104141}

\bibitem[{{Python 3.11.7 documentation}(2025)}]{pythonDownloadx2014}
\bibinfo{year}{2025}.
\newblock \bibinfo{title}{Python 3.11.7 documentation}.
\newblock \url{https://docs.python.org/release/3.11.7/download.html}. Accessed 24 April 2025.

\bibitem[{{PyTorch 2.1 documentation}(2025)}]{PyTorchDocumentation21}
\bibinfo{year}{2025}.
\newblock \bibinfo{title}{PyTorch 2.1 documentation}.
\newblock \url{https://pytorch.org/docs/2.1/}. Accessed 24 April 2025.

\bibitem[{{PyTorch Geometric documentation}(2025)}]{pytorchgeometricDocumentationx2014}
\bibinfo{year}{2025}.
\newblock \bibinfo{title}{PyTorch Geometric documentation}.
\newblock \url{https://pytorch-geometric.readthedocs.io/en/latest/}. Accessed 24 April 2025.

\bibitem[{{QGIS Development Team}(2024)}]{qgis_software_2024}
\bibinfo{author}{{QGIS Development Team}}, \bibinfo{year}{2024}.
\newblock \bibinfo{title}{QGIS Geographic Information System}.
\newblock \bibinfo{organization}{Open Source Geospatial Foundation}.
\newblock \url{https://qgis.org}.

\bibitem[{{Intergovernmental Panel on Climate Change}(2021)}]{IPCC2021}
\bibinfo{author}{{Intergovernmental Panel on Climate Change}}, \bibinfo{year}{2021}.
\newblock \bibinfo{title}{Climate Change 2021: The Physical Science Basis. Summary for Policymakers}.
\newblock Contribution of Working Group I to the Sixth Assessment Report of the Intergovernmental Panel on Climate Change.
\newblock \url{https://www.ipcc.ch/report/ar6/wg1/}.

\bibitem[{Raissi et~al.(2019)Raissi, Perdikaris and Karniadakis}]{Raissi2019}
\bibinfo{author}{Raissi, M.}, \bibinfo{author}{Perdikaris, P.}, \bibinfo{author}{Karniadakis, G.E.}, \bibinfo{year}{2019}.
\newblock \bibinfo{title}{Physics-informed neural networks: A deep learning framework for solving forward and inverse problems involving nonlinear partial differential equations}.
\newblock \bibinfo{journal}{Journal of Computational Physics} \bibinfo{volume}{378}, \bibinfo{pages}{686--707}.

\bibitem[{Karniadakis et~al.(2021)Karniadakis, Kevrekidis, Lu, Perdikaris, Wang and Yang}]{Karniadakis2021}
\bibinfo{author}{Karniadakis, G.E.}, \bibinfo{author}{Kevrekidis, I.G.}, \bibinfo{author}{Lu, L.}, \bibinfo{author}{Perdikaris, P.}, \bibinfo{author}{Wang, S.}, \bibinfo{author}{Yang, L.}, \bibinfo{year}{2021}.
\newblock \bibinfo{title}{Physics-informed machine learning}.
\newblock \bibinfo{journal}{Nature Reviews Physics} \bibinfo{volume}{3}, \bibinfo{pages}{422--440}.

\bibitem[{Chu et~al.(2020)Chu, Wu, Wang, Nathan and Wei}]{Chu2020}
\bibinfo{author}{Chu, H.}, \bibinfo{author}{Wu, W.}, \bibinfo{author}{Wang, Q.J.}, \bibinfo{author}{Nathan, R.}, \bibinfo{author}{Wei, J.}, \bibinfo{year}{2020}.
\newblock \bibinfo{title}{An ANN-based emulation modelling framework for flood inundation modelling: Application, challenges and future directions}.
\newblock \bibinfo{journal}{Environmental Modelling \& Software} \bibinfo{volume}{124}, \bibinfo{pages}{104587}.
\newblock \DOIprefix\doi{10.1016/j.envsoft.2019.104587}

\bibitem[{Kipf and Welling(2017)}]{kipf2016semi}
\bibinfo{author}{Kipf, T.N.}, \bibinfo{author}{Welling, M.}, \bibinfo{year}{2017}.
\newblock \bibinfo{title}{Semi-Supervised Classification with Graph Convolutional Networks}.
\newblock \bibinfo{journal}{arXiv preprint arXiv:1609.02907}.

\bibitem[{Kingma and Ba(2014)}]{kingma2014adam}
\bibinfo{author}{Kingma, D.P.}, \bibinfo{author}{Ba, J.}, \bibinfo{year}{2014}.
\newblock \bibinfo{title}{Adam: A Method for Stochastic Optimization}.
\newblock \bibinfo{journal}{arXiv preprint arXiv:1412.6980}.

\bibitem[{Werbos(1990)}]{Werbos1990}
\bibinfo{author}{Werbos, P.J.}, \bibinfo{year}{1990}.
\newblock \bibinfo{title}{Backpropagation through time: what it does and how to do it}.
\newblock \bibinfo{journal}{Proceedings of the IEEE} \bibinfo{volume}{78}, \bibinfo{pages}{1550--1560}.
\newblock \DOIprefix\doi{10.1109/5.58337}

\bibitem[{Cho et~al.(2014)Cho, van Merrienboer, G{\"u}l{\c{c}}ehre, Bougares, Schwenk and Bengio}]{Kyunghyun2014}
\bibinfo{author}{Cho, K.}, \bibinfo{author}{van Merrienboer, B.}, \bibinfo{author}{G{\"u}l{\c{c}}ehre, {\c{C}}.}, \bibinfo{author}{Bougares, F.}, \bibinfo{author}{Schwenk, H.}, \bibinfo{author}{Bengio, Y.}, \bibinfo{year}{2014}.
\newblock \bibinfo{title}{Learning Phrase Representations using RNN Encoder-Decoder for Statistical Machine Translation}.
\newblock \bibinfo{journal}{CoRR} \bibinfo{volume}{abs/1406.1078}.

\bibitem[{Elman(1990)}]{ELMAN1990179}
\bibinfo{author}{Elman, J.L.}, \bibinfo{year}{1990}.
\newblock \bibinfo{title}{Finding structure in time}.
\newblock \bibinfo{journal}{Cognitive Science} \bibinfo{volume}{14}, \bibinfo{pages}{179--211}.
\newblock \DOIprefix\doi{10.1016/0364-0213(90)90002-E}

\bibitem[{Hochreiter and Schmidhuber(1997)}]{Hochreiter1997}
\bibinfo{author}{Hochreiter, S.}, \bibinfo{author}{Schmidhuber, J.}, \bibinfo{year}{1997}.
\newblock \bibinfo{title}{Long Short-Term Memory}.
\newblock \bibinfo{journal}{Neural Computation} \bibinfo{volume}{9}, \bibinfo{pages}{1735--1780}.
\newblock \DOIprefix\doi{10.1162/neco.1997.9.8.1735}

\bibitem[{Newson et~al.(1978)Newson, Newson, Newson and Harrison}]{Newson_1978}
\bibinfo{author}{Newson, M.D.}, \bibinfo{author}{Newson, M.}, \bibinfo{author}{Newson, M.D.}, \bibinfo{author}{Harrison, J.G.}, \bibinfo{year}{1978}.
\newblock \bibinfo{title}{Channel studies in the Plynlimon experimental catchments}.

\bibitem[{van der Walt et~al.(2011)van der Walt, Colbert and Varoquaux}]{Van_der_Walt2011-hy}
\bibinfo{author}{van der Walt, S.}, \bibinfo{author}{Colbert, S.C.}, \bibinfo{author}{Varoquaux, G.}, \bibinfo{year}{2011}.
\newblock \bibinfo{title}{The NumPy array: A structure for efficient numerical computation}.
\newblock \bibinfo{journal}{Computing in Science \& Engineering} \bibinfo{volume}{13}, \bibinfo{pages}{22--30}.

\bibitem[{McKinney(2010)}]{mckinney-proc-scipy-2010}
\bibinfo{author}{McKinney, W.}, \bibinfo{year}{2010}.
\newblock \bibinfo{title}{Data Structures for Statistical Computing in Python}.
\newblock In: \bibinfo{booktitle}{Proceedings of the 9th Python in Science Conference}, pp. \bibinfo{pages}{56--61}.
\newblock \DOIprefix\doi{10.25080/Majora-92bf1922-00a}

\bibitem[{Waskom(2021)}]{Waskom2021}
\bibinfo{author}{Waskom, M.L.}, \bibinfo{year}{2021}.
\newblock \bibinfo{title}{seaborn: statistical data visualization}.
\newblock \bibinfo{journal}{Journal of Open Source Software} \bibinfo{volume}{6}, \bibinfo{pages}{3021}.
\newblock \DOIprefix\doi{10.21105/joss.03021}

\bibitem[{Hunter(2007)}]{4160265}
\bibinfo{author}{Hunter, J.D.}, \bibinfo{year}{2007}.
\newblock \bibinfo{title}{Matplotlib: A 2D Graphics Environment}.
\newblock \bibinfo{journal}{Computing in Science \& Engineering} \bibinfo{volume}{9}, \bibinfo{pages}{90--95}.
\newblock \DOIprefix\doi{10.1109/MCSE.2007.55}

\bibitem[{{Jean Zay supercomputer}(2025)}]{JeanZay2025}
\bibinfo{year}{2025}.
\newblock \bibinfo{title}{Jean Zay supercomputer, GENCI / IDRIS}.
\newblock Access via GENCI allocation. \url{https://www.idris.fr/eng/jean-zay/}.

\bibitem[{Song et~al.(2025)Song, Guan and Yu}]{songSwinFloodHybridCNNSwin2025a}
\bibinfo{author}{Song, W.}, \bibinfo{author}{Guan, M.}, \bibinfo{author}{Yu, D.}, \bibinfo{year}{2025}.
\newblock \bibinfo{title}{SwinFlood: A Hybrid CNN-Swin Transformer Model for Rapid Spatiotemporal Flood Simulation}.
\newblock \bibinfo{journal}{Journal of Hydrology} \bibinfo{volume}{660}, \bibinfo{pages}{133280}.
\newblock \DOIprefix\doi{10.1016/j.jhydrol.2025.133280}

\bibitem[{Pang et~al.(2026)Pang, He, Canlas, Ju, Fei and Zhang}]{pangSkillfulSelfevolvingDeeplearning2026}
\bibinfo{author}{Pang, Y.}, \bibinfo{author}{He, J.}, \bibinfo{author}{Canlas, A.}, \bibinfo{author}{Ju, L.}, \bibinfo{author}{Fei, K.}, \bibinfo{author}{Zhang, L.}, \bibinfo{year}{2026}.
\newblock \bibinfo{title}{A Skillful Self-Evolving Deep-Learning Framework for Pluvial Flood Process Forecasting in Urban Areas}.
\newblock \bibinfo{journal}{Journal of Hydrology} \bibinfo{volume}{664}, \bibinfo{pages}{134593}.
\newblock \DOIprefix\doi{10.1016/j.jhydrol.2025.134593}

\bibitem[{Taghizadeh et~al.(2026)Taghizadeh, Zandsalimi, Nabian, Goodall and Alemazkoor}]{taghizadehFloodForecasterDomainadaptiveGeometryinformed2026a}
\bibinfo{author}{Taghizadeh, M.}, \bibinfo{author}{Zandsalimi, Z.}, \bibinfo{author}{Nabian, M.A.}, \bibinfo{author}{Goodall, J.L.}, \bibinfo{author}{Alemazkoor, N.}, \bibinfo{year}{2026}.
\newblock \bibinfo{title}{FloodForecaster: A Domain-Adaptive Geometry-Informed Neural Operator Framework for Rapid Flood Forecasting}.
\newblock \bibinfo{journal}{Journal of Hydrology} \bibinfo{volume}{664}, \bibinfo{pages}{134512}.
\newblock \DOIprefix\doi{10.1016/j.jhydrol.2025.134512}

\bibitem[{Liu et~al.(2026)Liu, Wu, Liu, Zheng, Liu and Gao}]{liuPINNFrameworkUrban2026a}
\bibinfo{author}{Liu, W.}, \bibinfo{author}{Wu, Q.}, \bibinfo{author}{Liu, Z.}, \bibinfo{author}{Zheng, X.}, \bibinfo{author}{Liu, T.}, \bibinfo{author}{Gao, H.}, \bibinfo{year}{2026}.
\newblock \bibinfo{title}{PINN Framework for Urban Flood Depth Prediction: Integrating Data-Driven Insights with Physical Constraints}.
\newblock \bibinfo{journal}{Journal of Hydrology} \bibinfo{volume}{665}, \bibinfo{pages}{134693}.
\newblock \DOIprefix\doi{10.1016/j.jhydrol.2025.134693}

\bibitem[{Roudbari et~al.(2024)Roudbari, Punekar, Patterson, Eicker and Poullis}]{roudbariDataActionFlood2024}
\bibinfo{author}{Roudbari, N.S.}, \bibinfo{author}{Punekar, S.R.}, \bibinfo{author}{Patterson, Z.}, \bibinfo{author}{Eicker, U.}, \bibinfo{author}{Poullis, C.}, \bibinfo{year}{2024}.
\newblock \bibinfo{title}{From Data to Action in Flood Forecasting Leveraging Graph Neural Networks and Digital Twin Visualization}.
\newblock \bibinfo{journal}{Scientific Reports} \bibinfo{volume}{14}, \bibinfo{pages}{18571}.
\newblock \DOIprefix\doi{10.1038/s41598-024-68857-y}

\bibitem[{Kazadi et~al.(2024)Kazadi, Doss-Gollin, Sebastian and Silva}]{kazadiFloodGNNGRUSpatiotemporalGraph2024}
\bibinfo{author}{Kazadi, A.}, \bibinfo{author}{Doss-Gollin, J.}, \bibinfo{author}{Sebastian, A.}, \bibinfo{author}{Silva, A.}, \bibinfo{year}{2024}.
\newblock \bibinfo{title}{FloodGNN-GRU: A Spatio-Temporal Graph Neural Network for Flood Prediction}.
\newblock \bibinfo{journal}{Environmental Data Science} \bibinfo{volume}{3}, \bibinfo{pages}{e21}.
\newblock \DOIprefix\doi{10.1017/eds.2024.19}

\bibitem[{Taghizadeh et~al.(2025)Taghizadeh, Zandsalimi, Nabian, Shafiee-Jood and Alemazkoor}]{taghizadehInterpretablePhysicsinformedGraph2025}
\bibinfo{author}{Taghizadeh, M.}, \bibinfo{author}{Zandsalimi, Z.}, \bibinfo{author}{Nabian, M.A.}, \bibinfo{author}{Shafiee-Jood, M.}, \bibinfo{author}{Alemazkoor, N.}, \bibinfo{year}{2025}.
\newblock \bibinfo{title}{Interpretable Physics-informed Graph Neural Networks for Flood Forecasting}.
\newblock \bibinfo{journal}{Computer-Aided Civil and Infrastructure Engineering} \bibinfo{volume}{40}, \bibinfo{pages}{2629--2649}.
\newblock \DOIprefix\doi{10.1111/mice.13484}

\bibitem[{Neal et~al.(2012)Neal, Schumann and Bates}]{Neal2012}
\bibinfo{author}{Neal, J.}, \bibinfo{author}{Schumann, G.}, \bibinfo{author}{Bates, P.}, \bibinfo{year}{2012}.
\newblock \bibinfo{title}{A subgrid channel model for simulating river hydraulics and floodplain inundation over large and data sparse areas}.
\newblock \bibinfo{journal}{Water Resources Research} \bibinfo{volume}{48}.
\newblock \DOIprefix\doi{10.1029/2012WR012514}

\end{thebibliography}
\end{document}